\documentclass[11pt,a4paper]{article}
\usepackage{jcappub}

\usepackage[british]{babel}
\usepackage{rotating}
\usepackage{array}
\usepackage{amsmath}
\usepackage[normalem]{ulem}
\usepackage{slashed}
\usepackage{booktabs}
\usepackage[pdftex,table]{xcolor}
\usepackage{xspace}
\usepackage{makecell}
\usepackage{dcolumn}
\usepackage{mathtools}
\usepackage{siunitx}
\usepackage{placeins}
\usepackage{utfsym}

\allowdisplaybreaks

\DeclareMathOperator{\Hessian}{Hess}
\DeclareMathOperator{\diag}{diag}
\DeclareSIUnit\h{\ensuremath{\mathit{h}}}
\DeclareSIUnit\parsec{pc}
\DeclareSIUnit\angstrom{\text {Å}}
\newcolumntype{d}[1]{D{.}{.}{#1}}
\newcolumntype{C}[1]{>{\centering\let\newline\\\arraybackslash\hspace{0pt}}m{#1}}

\newcommand{\bea}{\begin{eqnarray}}
\newcommand{\eea}{\end{eqnarray}}
\newcommand{\be}{\begin{equation}}
\newcommand{\ee}{\end{equation}}
\newcommand{\nn}{\nonumber}
\newcommand{\s}{\mathrm{s}}

\usepackage{multirow}
\usepackage{caption}
\usepackage{subcaption}

\title{%
\texorpdfstring{\vspace*{-1cm}}{}%
What would it take to robustly identify deviations from cold dark matter in the Lyman-\texorpdfstring{$\boldsymbol{\alpha}$}{α} forest?
}

\author[a]{Tim-Leon Klocke,}
\author[a,b]{Torsten Bringmann,}
\author[c]{and Mathias Garny}

\affiliation[a]{Department of Physics, University of Oslo, Box 1048, N-0316 Oslo, Norway}
\affiliation[b]{School of Physical and Chemical Sciences, University of Canterbury,\\ Private Bag 4800, Christchurch 8140, New Zealand}
\affiliation[c]{Physik Department T31, School of Natural Sciences, Technische Universit\"at M\"unchen
James-Franck-Straße 1, D-85748 Garching, Germany}
  
\emailAdd{t.l.klocke@fys.uio.no, torsten.bringmann@fys.uio.no, mathias.garny@tum.de}

\abstract{
The 1D Lyman-$\alpha$ forest flux power spectrum is a sensitive probe of deviations from the cosmological
concordance model ($\Lambda$CDM) that new physics may imprint on the spectrum of matter density perturbations.
Here we focus on  mildly non-linear scales tested by surveys like eBOSS and DESI, 
specifically $k\sim \qtyrange{0.1}{2}{\h\per\mega\parsec}$ at $z\sim \numrange{2}{4}$, for which the perturbative effective field theory (EFT) approach is applicable.
We discuss in particular the impact of astrophysical contaminants, and their interplay with  deviations from $\Lambda$CDM 
as well as with EFT parameters encapsulating the properties of the intergalactic medium.
The EFT approach allows us to efficiently marginalize over those astrophysical uncertainties and largely reduces 
the need for running full hydrodynamical simulations for a multitude of beyond-$\Lambda$CDM models.
Our main focus is non-cold dark matter models that lead to a step-like suppression of the matter power spectrum.
We forecast that suppressions at the level of \qtyrange[range-units=single]{10}{20}{\percent} can be probed already with current DESI 1D Lyman-$\alpha$ data under very conservative assumptions. 
This number could be improved by at least a factor of two when adding simulation-based priors
on EFT parameters. In this case,  parameter reconstruction of location and shape of the step in the power spectrum
is reachable with future DESI data. 
We also discuss bias renormalization in real and redshift space for the complete line-of-sight dependent operator basis 
within the EFT up to third order in perturbation theory, and compare approaches based on a compressed likelihood 
with our full-shape analysis for non-cold dark matter models as well as for primordial spectral running and running-of-running.
}


\hypersetup{
  pdftitle = {What would it take to robustly identify deviations from cold dark matter in the Lyman-α forest?},
  pdfauthor = {Tim-Leon Klocke, Torsten Bringmann, and Mathias Garny},
  pdfsubject = {Cosmology and Nongalactic Astrophysics (astro-ph.CO)},
  pdfkeywords = {dark matter theory, Lyman-α forest, non-cold dark matter, effective field theory of large-scale structure}
}

\makeatletter
\gdef\@fpheader{Prepared for submission to JCAP \hfill TUM-HEP-1623/26}
\makeatother

\begin{document}
\maketitle
\flushbottom

\section{Introduction}
\label{sec:introduction}
Cosmological probes of large-scale structure (LSS) provide the foundations of our understanding of structure formation 
and could be a decisive component in the ongoing endeavour of discovering the fundamental nature of Dark Matter 
(DM). Besides the statistical properties of the Cosmic Microwave Background (CMB) 
anisotropies~\cite{Planck:2018vyg,Planck:2018jri,SPT-3G:2025bzu,AtacamaCosmologyTelescope:2025blo}, baryonic 
acoustic oscillations (BAOs)~\cite{eBOSS:2020yzd,DESI:2024mwx,DESI:2025zgx} and the galaxy 
distribution~\cite{DESI:2024jxi}, 
the Lyman-$\alpha$ forest provides a complementary probe of BAOs~\cite{eBOSS:2020tmo,DESI:2024lzq,DESI:2025zpo} and 
full-shape structure formation~\cite{Cuceu:2025nvl}.

Here we focus on the 1D Lyman-$\alpha$ forest, which traces 
the absorption of background radiation from quasars within the 
diffuse intergalactic medium (IGM)~\cite{McQuinn:2015icp} along the line-of-sight directions. 
The corresponding 1D power spectrum of density perturbations is a particularly sensitive probe of matter clustering in the 
mildly non-linear regime, on scales smaller than those of the 
BAO~\cite{Viel:2005ha,Viel:2005qj}. On these scales DM can leave imprints on the matter distribution, 
for example due to its non-trivial phase-space 
distribution~\cite{Blumenthal:1982mv,Bode:2000gq,Vogelsberger:2015gpr,Bringmann:2016ilk,Bringmann:2018jpr,Dienes:2020bmn,Du:2021jcj,Kahlhoefer:2026fpf}, residual interactions with 
baryons~\cite{Boehm:2001hm,Loeb:2005pm,Bertschinger:2006nq} 
or -- possibly even stronger -- interactions exclusively within a dark sector~\cite{Cyr-Racine:2015ihg}. 
The  Lyman-$\alpha$ forest has proven to be a remarkably powerful probe of such microscopic interactions, and thus
of the particle nature of 
DM~\cite{Viel:2005ha,Viel:2005qj,Viel:2013fqw,Heeck:2017xbu,Bose:2018juc,Rogers:2020ltq,Capozzi:2023xie,Ivanov:2025pbu,Yuan:2026zlr,Mosbech:2026xcc,
Boyarsky:2008xj,Murgia:2017lwo,Murgia:2018now,Garny:2018byk,Archidiacono:2019wdp,Decant:2021mhj,Hooper:2022byl,Fuss:2022zyt,Bagherian:2024obh,Garcia-Gallego:2025kiw,Garny:2025kqj}.

There are two classes of datasets for the 1D power spectrum, covering small scales ($\qty{0.5}{\h\per\mega\parsec} \lesssim k \lesssim \qty{10}{\h\per\mega\parsec}$) 
and large scales ($\qty{0.1}{\h\per\mega\parsec}\lesssim k \lesssim \qtyrange{2}{5}{\h\per\mega\parsec}$, where the 
upper limit depends on the specific survey, redshift and additional data cuts applied), respectively.
The small-scale data sets, such as the commonly used MIKE/HIRES quasars~\cite{Becker:2010cu,Viel:2013fqw}, are 
overlapping with the IGM Jeans scale
and are thus strongly affected by pressure smoothing,  being sensitive to the detailed non-linear properties of the IGM.
On the other hand, data sets covering larger scales -- BOSS~\cite{BOSS:2013rpr}, eBOSS~\cite{eBOSS:2018qyj}, and the recent DESI 
DR1~\cite{DESI:2025fxa,Karacayli:2025svi,Ravoux:2025uik,Karacayli:2025hqc} -- are complementary probes with high statistics, but 
comparably somewhat lower resolution. They are thus a highly sensitive probe of mildly non-linear scales, above the IGM Jeans scale.
Given that a full suppression of power 
on even smaller scales is strongly excluded by the MIKE/HIRES data~\cite{Viel:2013fqw}, the larger-scale observations are particularly sensitive to a 
gradual suppression of the power spectrum on such weakly non-linear scales, such as from a running spectral 
index~\cite{Chaves-Montero:2026hqd} or neutrino masses~\cite{Palanque-Delabrouille:2015pga}.
Interestingly, as already pointed out, 
also a variety of DM models is expected to produce step-like power suppressions of exactly this kind,
including DM candidates that might not leave any other experimentally accessible traces.
Our goal here is to assess in detail the potential of current and future observations to identify the location and 
shape of such features, and thus to help narrow in on the microscopic properties of DM in these scenarios.

Very roughly speaking, there are three different avenues that can be taken when analysing Lyman-$\alpha$ data
for beyond-$\Lambda$CDM cosmologies. The first is to rely on hydrodynamical simulations~\cite{Viel:2005ha,Palanque-Delabrouille:2014jca,Bird:2018efe}, varying both cosmological
and hydrodynamical parameters. While this often leads to insurmountable computational costs, despite 
ever faster and more efficient simulation codes such as Nyx~\cite{Almgren:2013sz} or 
(MP)-GADGET(-3)~\cite{Springel:2005mi,Bird:2022ulj}, training emulators for a 
given model class can be a viable option~\cite{Bird:2018efe,Rogers:2018smb,Bird:2023evb,Walther:2024tcj} (for an overview of 
available simulation suites, see ref.~\cite{Walther:2024tcj}). The second avenue comprises so-called compressed
approaches, where the entire available data is mapped onto a small number of effective
parameters (typically just two)~\cite{Pedersen:2020kaw}; this is possible without loss of information for simple 
$\Lambda$CDM extensions
like non-vanishing neutrino masses or a primordial power spectrum with running spectral index~\cite{Pedersen:2022anu},
but cannot be expected to hold for arbitrary modifications of the cosmology.
This method has been applied to eBOSS data~\cite{Rogers:2023upm}, and, more recently, to the DESI DR1 1D flux power 
spectrum~\cite{Chaves-Montero:2026hqd}.
The third avenue, and the one we are adopting here, is to rely on the effective field theory (EFT) description of 
large-scale structure~\cite{Baumann:2010tm,Carrasco:2013sva}, relating the observed flux absorption to the underlying 
DM distribution within a systematic perturbative approach~\cite{Bernardeau:2001qr}.
While being restricted to the mildly non-linear regime covered by (e)BOSS and DESI, it allows for a robust full-shape 
analysis alleviating some of the challenges associated with the other two approaches.

Building on earlier work~\cite{Gnedin:1997td}, a perturbative EFT  model of the 1D flux power spectrum has  
previously been used to constrain dark 
sectors~\cite{Garny:2018byk}, massive neutrino cosmologies~\cite{Garny:2020rom}, and decaying 
DM~\cite{Fuss:2022zyt}.
More recently the full EFT description applicable to both the 3D and 1D flux power spectrum, based on the bias 
expansion for line-of-sight dependent tracers~\cite{Desjacques:2018pfv,Chen:2021rnb,Ivanov:2023yla,Chudaykin:2025gsh}, has been 
applied to models with neutrinos~\cite{Ivanov:2024jtl}, self-interacting neutrinos~\cite{He:2025jwp}, 
and primordial black holes \cite{Ivanov:2025pbu}.
The large amount of parameters introduced by the bias expansion has led to considerations
of combining it with the parameter compression approach~\cite{Karacayli:2026wtw}, or deriving priors based on a 
restricted set of 
simulations~\cite{deBelsunce:2025bqc,deBelsunce:2025gci,deBelsunce:2026tks,Sharma:2026wib,deBelsunce:2026lnd,Autieri:2026akm}. 
For applications to actual observational data, a crucial ingredient that has so far not been considered within the EFT 
approach are astrophysical contaminants from metal absorption lines and high column density (HCD) systems, which are 
well known to play an important role in deriving cosmological constraints from Lyman-$\alpha$ 
observations~\cite{Walther:2024tcj,Fernandez:2023grg}. 

Our main goal here is to demonstrate how one can use the 1D Lyman-$\alpha$ flux power spectrum 
along with perturbative methods to robustly probe various beyond-$\Lambda$CDM cosmologies in general,
and in particular the properties of the underlying DM distribution.
We connect the full EFT of ref.~\cite{Ivanov:2023yla} to the 1D model of 
refs.~\cite{Garny:2018byk,Garny:2020rom,Fuss:2022zyt},
and use the latter as the leading-order contribution in the spirit of ref.~\cite{Karacayli:2026wtw} to perform forecasts on a wide class of models, adopting in particular the general approach for probing a step-like 
suppression of the matter power spectrum with a variable scale, amount and shape known as 
`$\alpha\beta\gamma\delta$' parametrisation~\cite{Hooper:2022byl}, based on the earlier proposed 
`$\alpha\beta\gamma$' parametrisation~\cite{Murgia:2018now}.
To this end, we construct mock datasets using the public DESI DR1 covariance matrix~\cite{Karacayli:2025svi}, 
and also consider a forecast illustrating the potential reach of the full DESI survey.

We pay special attention to the modelling of astrophysical contaminations, following 
refs.~\cite{Karacayli:2025svi,Chaves-Montero:2026hqd}, in the form of metal absorption
lines and high-column density systems, and discuss in detail the intrinsic degeneracies between these
contaminants and potential beyond-$\Lambda$CDM features in large-scale Lyman-$\alpha$ forest data.
We demonstrate that even when taking into account the large uncertainties in 
the nuisance parameters associated with EFT and astrophysical contaminants, it is possible to derive 
 {\it robust constraints}
on step-like suppressions of the power spectrum. In fact, we show that near-future Lyman-$\alpha$ forest data may even allow
to {\it discriminate} between different microscopic DM models. These findings confirm the usefulness of a perturbative model for the 1D flux power spectrum.

This article is organized as follows. We start by introducing the new physics models that we consider
in section~\ref{sec:models}, namely modifications of the primordial power spectrum and step-like suppressions
of the matter-power spectrum induced by a variety of DM models, the latter being the main focus of
our analysis. We then discuss the EFT of structure formation in section~\ref{sec:eft}, demonstrating in detail
how the reduced EFT for the 1D Lyman-$\alpha$ forest is constructed consistently from the full EFT. We continue
by describing our analysis setup\footnote{%
The code to run our calculational pipelines is available at \url{https://codeberg.org/taaem/paper-lya-eft-forecast}, 
while the main modelling is split into a reusable Julia package at \url{https://codeberg.org/taaem/LoopsInTheForest.jl}.
}
in section~\ref{sec:forecast}, including a detailed account of the astrophysical 
contaminants that must be taken into account, and a description of how we set up a Fisher analysis to fully include both 
astrophysical and EFT nuisance parameters. Section~\ref{sec:results} contains our results, with particular emphasis on
the non-cold DM models, for which we present both forecasted limits and detection prospects. 
We summarize and conclude in section~\ref{sec:conclusions}. In two technical appendices we compare our full-shape 
analysis to an often adopted, simplified analysis building on a compressed likelihood 
(appendix~\ref{sec:compressed-parameters}),
and we provide further details to the reduced EFT (appendix~\ref{app:eft}), including a full list of all kernels
and one-loop renormalization constants.

\section{Beyond \texorpdfstring{$\mathbf{\Lambda}$}{Λ}CDM models}
\label{sec:models}

\subsection{Running spectral index of the primordial power spectrum}

\label{sec:running}
As a first possibility for generic modifications to the cosmological concordance model,  we consider
primordial power spectra beyond the simple power law assumption of $\Lambda$CDM.
While the simplest inflationary scenarios produce a nearly scale-invariant primordial power spectrum with a slight spectral tilt
$n_\s\lesssim 1$ and an amplitude $A_\s$, there are various inflationary models
that produce a more complicated scale dependence~\cite{Chung:2003iu}.
In many cases, the leading effect on the power spectrum on CMB scales and (just) below those scales
is well captured by phenomenological
parameters that describe the running of the spectral index, $\alpha_\s$, and the
running-of-running, $\beta_\s$. We follow the same convention as the Planck collaboration~\cite{Planck:2018vyg}
and define these parameters at a primordial pivot scale $k_\s \equiv \qty{0.05}{\per\mega\parsec}$,
thus considering a primordial curvature power spectrum of the form
\begin{equation}
  \mathcal{P}_\mathcal{R}(k) = A_\s \left( \frac{k}{k_\s} \right)^{n(k)}\,,
\end{equation}
with
\begin{equation}
\label{eq:running_def}
  n(k) = n_\s - 1 + \frac12 \alpha_\s \ln\!\left(\frac{k}{k_\s}\right) + \frac16 \beta_\s
  \ln^2\!\left(\frac{k}{k_\s}\right)
  + \dots\,.
\end{equation}
The Planck analysis constrains the spectral index to $n_{\rm s}=0.965 \pm 0.004$ at \qty{68}{\percent}~C.L.~in the 
$\Lambda$CDM case,
with almost no noticeable effect when $\alpha_\s$ and $\beta_\s$ are added as
free parameters~\cite{Planck:2018vyg}. Both parameters remain in fact consistent with zero,
with allowed ranges $\alpha_\s=0.002\pm0.010$ and  $\beta_\s=0.010\pm0.013$,
respectively~\cite{Planck:2018jri}. It is however worth remarking that the Atacama Cosmology Telescope
reports weak evidence for a blue-shifting of the primordial power at small scales in their DR6~data
release~\cite{AtacamaCosmologyTelescope:2025nti}.
While a corresponding trend is not confirmed by the South Pole Telescope~\cite{SPT-3G:2025bzu},
it is intriguing to note that the required positive values of $\alpha_\s$ and  $\beta_\s$ could naturally
arise in inflationary models and may help to significantly reduce cosmological tensions in only slightly extended
models~\cite{Garny:2026gcs}.

Here we will remain agnostic about this question, and simply investigate to what degree Lyman-$\alpha$
observations may independently put constraints on a functional form of the primordial power spectrum
as given above.
An extension to more complex models is straightforward with the methods that we will present in later sections.

\subsection{DM-induced suppression in the matter power spectrum}\label{sec:models-suppression}

The next generic possibility that we consider is a modification of the matter power spectrum
\begin{equation}
\langle \delta(z,{\bf k})\delta(z,{\bf k}')\rangle = (2\pi)^3\delta_D^{(3)}({\bf k}+{\bf k}')\,P(z,k)\,,
\end{equation}
relative to $\Lambda$CDM. Here $\delta(z,{\bf k})$ is the
matter density contrast at redshift $z$ in Fourier space, with $\delta(z,{\bf x})\equiv \rho_{\rm m}(z,\mathbf{x})/\bar\rho_{\rm m}(z)-1$ in position space.
For convenience, we express the power spectrum under consideration relative to a reference $\Lambda$CDM case,
\begin{equation}
  T^2(z,k) \equiv \frac{P(z,k)}{P_\text{CDM}(z,k)}\,,
\end{equation}
and refer to $T^2(z,k)$ as {\it transfer function} (in a slight abuse of notation).

A major motivation to consider deviations from $\Lambda$CDM of this form, i.e.~$T(z,k)\neq1$, is the impact of non-standard
DM properties beyond the `vanilla' CDM case. Free-streaming effects for warm DM, e.g., result in a pronounced small-scale
cutoff in the matter power spectrum~\cite{Blumenthal:1982mv, Bode:2000gq}. The late kinetic decoupling of {\it cold} DM generically results
in a cutoff with an almost identical shape~\cite{Vogelsberger:2015gpr,Bringmann:2016ilk}.
If DM consists of ultra-light axions, on the other hand, this leads to an even sharper  suppression of small-scale power
at the linear level~\cite{Hu:2000ke}.
DM interactions with the standard model heat bath or a dark radiation fluid can
also cause dark acoustic oscillations, with a cutoff at small scales arising due to the same physics as Silk damping in the standard
baryon-photon plasma~\cite{Boehm:2001hm,Loeb:2005pm,Bertschinger:2006nq}.
Models for which a fraction of DM behaves as CDM, while the remainder behaves as e.g.~hot, warm or interacting
DM~\cite{Boyarsky:2008xj}  typically lead to a `step-like' suppression,
i.e.~where $T(z,k\to\infty)\to\delta$ approaches a constant $0<\delta<1$ at small scales.

\begin{figure}[t]
  \centering
  \includegraphics[width=\textwidth]{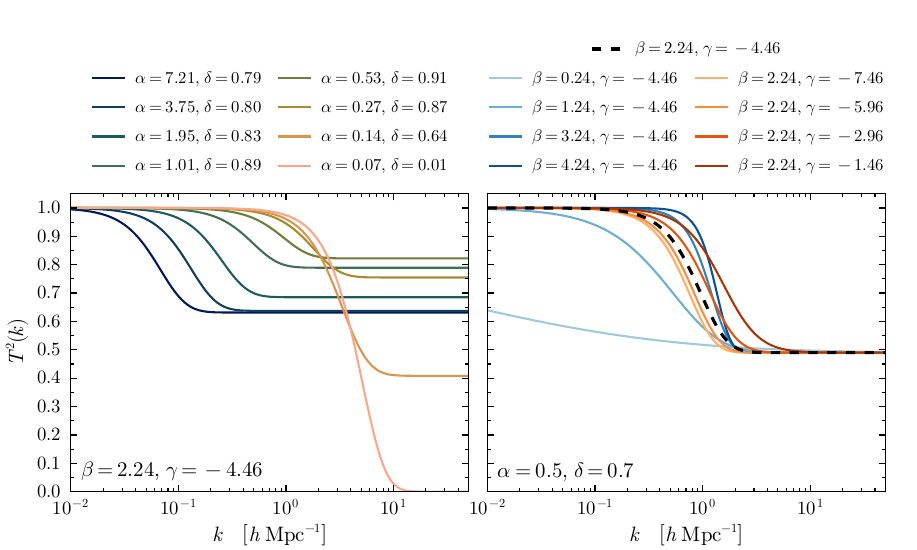}
  \caption{Power spectrum \emph{transfer function} $T^2(k)$ as defined in eq.~\eqref{eq:abcd}, for different values of 
  $\{\alpha,\beta,\gamma,\delta\}$. In the left panel, $\beta$ and $\gamma$ are fixed to values corresponding to typical
  WDM scenarios. For each of the curves, the indicated values of position ($\alpha$) and strength ($\delta$) 
  of the suppression correspond to parameter combinations at the $\qty{95}{\percent}$ exclusion region that we derive in 
  section~\ref{sec:results-suppression-prior} for a scenario  with ``conservative'' prior choices. 
  In the right panel, we fix instead $\alpha$ and $\delta$, and show the impact of varying the shape parameters $\beta$ 
  and $\gamma$. The fiducial WDM-like values for $\beta$ and $\gamma$ are highlighted in a dashed black line style.}
  \label{fig:example-ps-suppression}
\end{figure}

The above list is not exhaustive. Rather than focussing on specific DM candidates, it is therefore beneficial to consider
generic, model-agnostic parametrisations of the transfer function that have the potential to encapsulate a wide variety
of possibilities. In this work we will follow the `$\alpha\beta\gamma\delta$' approach that has been
 introduced in ref.~\cite{Hooper:2022byl},
\begin{equation}
\label{eq:abcd}
  T(z,k) = (1-\delta) \left[ 1 + (\alpha k)^\beta\right]^\gamma + \delta \,.
\end{equation}
Here $\alpha$ is a dimensionful parameter that describes the (inverse) scale of the suppression,
while the
dimensionless parameters $\beta>0$ and $\gamma<0$ describe its shape. We visualize the effect of the
four parameters in figure~\ref{fig:example-ps-suppression} for typical parameter values of interest for our analysis.
The introduction of the additional parameter $\delta$ with respect to the widely used 
`$\alpha\beta\gamma$' parametrisation~\cite{Murgia:2017lwo}
is motivated by the types of models mentioned above. From a practical point of view, considering models for which $\delta>0$ also allows us
to consider variations of the power spectrum
on scales $\alpha^{-1}\sim{\cal O}(\qtyrange{0.1}{1}{\h\per\mega\parsec})$  probed by (e)BOSS~\cite{BOSS:2017fdr, eBOSS:2018qyj,eBOSS:2020tmo} or
DESI~\cite{DESI:2024lzq,Karacayli:2025svi} observations
while at the same time taking into account that a complete suppression of power (i.e. $\delta=0$) at  $\alpha^{-1}\lesssim{\cal O}(\qty{10}{\h\per\mega\parsec})$
is already ruled out by Lyman-$\alpha$ observations with MIKE/HIRES~\cite{Viel:2013fqw}. On the other hand, even small deviations from
CDM are highly constrained by CMB data on even larger scales $\alpha^{-1}\lesssim{\cal O}(\qty{0.1}{\h\per\mega\parsec})$.
This leaves the region $\qty{0.1}{\h\per\mega\parsec} \lesssim  \alpha^{-1}\lesssim \text{few} \times \unit{\h\per\mega\parsec}$ with moderate relative 
suppression $1-\delta$ at the level of ${\cal O}(\qtyrange{1}{10}{\percent})$ as a promising target for DESI Lyman-$\alpha$ measurements.

By design, eq.~(\ref{eq:abcd}) captures the effect of a large range of possible DM models at scales
(and redshifts) relevant for Lyman-$\alpha$ observations.
For $\delta=0$,  in particular, it describes very well the generic WDM case when choosing~\cite{Bode:2000gq}
\begin{equation}
  \beta = 2\nu\,, \quad \gamma = -\frac{5}{\nu} \,, \label{eq:abgd-wdm-values}
\end{equation}
with $\nu = 1.12$~\cite{Viel:2005qj}. In that case there is a one-to-one correspondence between
the suppression scale $\alpha$ and the thermal WDM mass, cf.~eq.~(7)
in ref.~\cite{Viel:2005qj}. We note that, alternatively, such a suppression shape
can in general also directly be mapped to the temperature of
kinetic decoupling, although the corresponding eqs.~(6, 7) in ref.~\cite{Vogelsberger:2015gpr}
have been obtained at much smaller redshifts.
Varying the parameters $\beta$ and $\gamma$ covers, amongst others,
the full range of ETHOS-like models that allow DM
to scatter on an arbitrary
dark or visible plasma component~\cite{Cyr-Racine:2015ihg} (as explicitly verified on Lyman-$\alpha$
scales~\cite{Bose:2018juc,Archidiacono:2019wdp}).
As we will demonstrate, however, large-scale Lyman-$\alpha$ data have presently only very limited power
to distinguish $\beta$ and $\gamma$ from their fiducial WDM values stated in eq.~(\ref{eq:abgd-wdm-values}).
For most of our analysis, we will therefore instead focus on varying the cutoff scale $\alpha$, and
the `step' parameter $\delta$.
In a mixed CDM+WDM interpretation, e.g.,  the WDM fraction is given by $f_{\rm WDM} \propto 1-\delta$;
for a two-body decay of CDM into a slightly lighter WDM component along with one or several massless particle(s),
to give another example,
$\alpha$ is related to the mass splitting and $\delta$ to the decay rate~\cite{FrancoAbellan:2021sxk}.

More generally speaking, from the point of view of large-scale structure probes (including the Lyman-$\alpha$ forest), the DM models
alluded to above can be broadly classified in two categories: {\it i)}  models for which a suppression $T(z,k)<1$ is
generated during the linear regime of structure formation, and {\it ii)} models for which the dynamics associated to non-cold DM behaviour is still
active on the relevant scales once non-linear effects start to become important at low redshift $z\lesssim {\cal O}(10)$. Category {\it i)}
encompasses mixed \unit{\kilo\eV}-scale warm and cold DM or mixed interacting/cold DM models provided the interaction is active only
at high redshift (baryons+CDM are commonly treated as belonging to that category as well). Category {\it ii)} applies, e.g., to mixed
cold and (sub-)\unit{\eV}-scale warm DM (with a prominent example given by massive neutrinos) or two-body decaying DM with
cosmological life-time.

For models of the second category non-cold and non-linear dynamics operate simultaneously during cosmic evolution. The
theoretical description is therefore in general significantly more challenging, and requires information beyond just specifying  the transfer
function  $T(z,k)$ (such as the impact of relative perturbations in the densities for two-component
systems~\cite{Verdiani:2025jcf, Celik:2025wkt}).
Here we focus on models belonging to the first category. In that case, modifications compared to $\Lambda$CDM enter
Lyman-$\alpha$ (and other large-scale structure) observables only via their impact on the {\it linear} matter power spectrum. In the following,
we correspondingly define the transfer function $T(z,k)$ as the ratio of the {\it linear} matter power spectra. Given our assumption, it is then
approximately $z$-independent within the relevant epoch,
\be
T(z,k)\mapsto T(k)\,.
\ee
This scenario is ideally suited for a treatment based on the
effective theory of structure formation, for which the linear matter power spectrum serves as input for computing large-scale structure
observables. In its standard formulation, this assumes that interaction or free-streaming effects of DM are irrelevant when
non-linearities become important. This means
non-linear corrections can be computed using the `standard' perturbative EFT formalism~\cite{Bernardeau:2001qr,Baumann:2010tm}, but
using the modified linear power spectrum $P^\text{lin}(k) \mapsto T^2(k)\,P^\text{lin}(k)$ as input.
We discuss the formulation of this effective theory applicable to the Lyman-$\alpha$
forest in the next section.

\section{Effective theory of structure formation for the 1D Lyman-\texorpdfstring{$\boldsymbol{\alpha}$}{α} forest}\label{sec:eft}

In this work, we consider the 1D  power spectrum derived from the Lyman-$\alpha$ forest, imprinted on quasar spectra due to absorption 
along the line-of-sight while propagating through neutral hydrogen clouds within the intergalactic medium (IGM). To derive cosmological 
constraints, the 1D Lyman-$\alpha$ power spectrum needs to be related to the underlying 3D matter distribution.
Fundamentally, there are two routes an analysis can take for this task, 
either via running an ensemble of hydrodynamical simulations for a set of different 
IGM and cosmological parameters, and interpolating them based on conventional or machine learning methods, or using an effective theory 
description valid in perturbation theory.
The former has recently been used in ref.~\cite{Chaves-Montero:2026hqd} to derive constraints from the 1D power spectra measured by 
DESI~\cite{Karacayli:2025svi, Ravoux:2025uik}, see also ref.~\cite{Walther:2024tcj} for a reanalysis of earlier eBOSS 
data~\cite{eBOSS:2018qyj}.

Here we employ instead a perturbative approach, which allows for a higher degree of flexibility regarding the application to 
beyond-$\Lambda$CDM scenarios, including in particular the non-cold DM models of primary interest in this work. Within this approach, 
astrophysical uncertainties related to the IGM can be systematically included and marginalized over by an EFT treatment, generalizing the 
concept of biased tracers~\cite{Desjacques:2016bnm}, that is well-known from galaxy clustering, to the Lyman-$\alpha$ 
forest~\cite{Garny:2018byk,Desjacques:2018pfv,Garny:2020rom,Chen:2021rnb,Ivanov:2023yla}. Its applicability in this context 
fundamentally requires a scale separation between the range of wavenumbers $k\leq k_\text{max}\sim {\cal O}(\qty{1}{\h\per\mega\parsec})$ for which 
the  Lyman-$\alpha$ flux power spectrum can be modelled on the one hand, and the non-perturbative UV scales
on the other hand. The UV scales encompass both the non-linear scale of matter clustering $k_{\text{nl}}(z)$  as well as hydrodynamical scales of the IGM. The former is of order 
$k_{\text{nl}}(z)\sim {\cal O}(\text{few}\times \unit{\h\per\mega\parsec})$ at the relevant redshifts $z\sim {\cal O}(3)$, while the latter is broadly related to the Jeans 
scale $k_J\sim {\cal O}(\qty{10}{\h\per\mega\parsec})$ of the IGM.
Thus, applicability of the perturbative EFT approach requires choosing a cut $k_\text{max}$ for the range of scales considered in the Lyman-$\alpha$ power spectrum analysis such that
\begin{equation}
k_\text{max} \ll k_J, k_{\text{nl}}(z)\,.
\end{equation}
This requirement is broadly satisfied for high-statistics data sets such as provided by DESI or eBOSS, being the target of this work, when 
applying suitable cuts in scale and redshift range. Notably, Lyman-$\alpha$ data based on smaller samples of high-resolution spectra such 
as MIKE/HIRES, which probe smaller length scales, are to a large extent outside the validity range of EFT methods, and require 
simulation-based methods. In this work, we focus on beyond-$\Lambda$CDM models that can primarily be probed on scales 
covered by DESI.

In the following, we first review the EFT setup for the 3D and 1D Lyman-$\alpha$ power spectra in section~\ref{sec:eft_setup}, and then present a check of closure under renormalization in section~\ref{sec:closure}. Section~\ref{sec:1Dmodel} introduces the reduced EFT model for the 1D power spectrum introduced in refs.~\cite{Garny:2018byk,Garny:2020rom} that is employed in this work, and discusses how it is obtained from the most general case, while section~\ref{sec:sherwood} provides a validation check based on hydrodynamical simulations.

\subsection{General setup}\label{sec:eft_setup}

The EFT setup for the Lyman-$\alpha$ forest can be viewed as an extension of the conventional approach employed for galaxy clustering~\cite{Desjacques:2016bnm} which takes into account that {\it i)} the Lyman-$\alpha$ forest intrinsically depends on the line of sight direction~\cite{Desjacques:2018pfv,Chen:2021rnb,Ivanov:2023yla} and thus features a reduced symmetry, allowing for additional EFT `operators' to contribute, and {\it ii)} requires extra projection `counterterms' for the 1D Lyman-$\alpha$ power spectrum~\cite{Garny:2018byk,Garny:2020rom}.
In this subsection, we review the EFT formalism for biased tracers adapted to this application
following refs.~\cite{Desjacques:2018pfv,Garny:2018byk,Garny:2020rom,Chen:2021rnb,Ivanov:2023yla}.

The starting point is the 3D Lyman-$\alpha$ flux density contrast
\begin{equation}
  \delta_F(z,{\bf x}) \equiv \frac{F(z,{\bf x})}{\bar{F}(z)} - 1 \,,
\end{equation}
where $F = \mathrm{e}^{-\tau}$ is the flux transmission that can be related to the optical depth $\tau$, and $\bar{F}$ is 
the average transmission. Within the EFT approach, a biased tracer is related to the underlying matter density field in terms of an expansion 
in bias operators ${\cal O}_a(z,{\bf x})$ and bias coefficients $b_a(z)$ (we omit arguments in the following for brevity),
\begin{equation}\label{eq:baOa}
  \delta_F = \sum_a b_a {\cal O}_a + \dots\,,
\end{equation}
where the ellipsis denotes stochastic corrections (see below). The bias operators ${\cal O}_a$ can be classified in terms of a perturbative
expansion in powers of the matter density contrast $\delta$ as well as a gradient expansion accounting for spatial non-locality, with 
higher-order terms being suppressed by powers of $k/k_\text{nl}$ or $k/k_J$  for fluctuations with wavenumber $k\ll k_J, k_\text{nl}$ in 
Fourier space. 

In this work, we limit ourselves to models for which the cosmological epoch giving rise to  beyond-$\Lambda$CDM effects 
occurs well before late-time non-linear dynamics sets in on the relevant scales at roughly $z\lesssim {\cal O}(10)$. 
In practice, this amounts to 
using the standard biased tracer formalism for describing non-linear corrections, while deviations from $\Lambda$CDM enter via 
modifications of the linear matter power spectrum only. Under this assumption, the operators ${\cal O}_a$ can be constructed from products 
of the tensors $\Pi^{[1]}_{ij}\equiv\nabla_i\nabla_j\phi$ as well as its convective time derivatives, defined recursively as 
$\Pi^{[n]}_{ij} \equiv \frac{1}{(n-1)!} (D_t-(n-1))  \Pi^{[n-1]}_{ij}$ for $n\geq 2$~\cite{Desjacques:2016bnm}. Here $\phi$ is the rescaled 
gravitational potential, such that $\nabla^2\phi=\delta$.  
The convective time derivative $D_t=\partial_t-{\bf u}\cdot\nabla$ is expressed in terms of the rescaled time variable $t\equiv \ln(D(z))$ 
with linear growth rate $D(z)$, and ${\bf u}$ is the peculiar velocity field, with divergence $\theta\equiv\nabla\cdot{\bf u}$. 
In general, both $\delta$ and $\theta$ can be expanded in powers of the linear matter density field $\delta_0$, with coefficients given by 
non-linear kernels computed by perturbatively solving the underlying continuity and Euler equations~\cite{Bernardeau:2001qr}, 
complemented 
with an effective stress-tensor accounting for UV dynamics~\cite{Baumann:2010tm}. From those, a corresponding perturbative expansion of 
$\Pi^{[n]}_{ij}$ can be derived. By construction, the lowest perturbative order (in powers of $\delta_0$) at which $\Pi^{[n]}_{ij}$ 
contributes is 
$n$. 

Taking into account that, in contrast to galaxies, the Lyman-$\alpha$ forest intrinsically depends on the line-of-sight direction $\hat z$, 
the complete set of non-redundant operators up to second order in perturbation theory and at leading order in gradient expansion is given 
by~\cite{Desjacques:2018pfv} (see appendix~\ref{app:eft-basis} for the mapping to the alternative basis used 
in~\cite{Desjacques:2018pfv,Ivanov:2023yla})
\be\label{eq:Olist}
  {\cal O}_a\in \Bigg\{ {\rm tr}\left[\Pi^{[1]}\right], \ \Pi^{[1]}_\parallel,\
  {\rm tr}\left[\left(\Pi^{[1]}\right)^2\right],\  \left[{\rm tr}\left(\Pi^{[1]}\right)\right]^2,\
  \Pi^{[1]}_\parallel{\rm tr}\big[\Pi^{[1]} \big],\
  \big[ \big( \Pi^{[1]} \big)^2\big]_\parallel , \ \Pi^{[2]}_\parallel, \
  \left(\Pi^{[1]}_\parallel\right)^2\Bigg\}\,,
\ee
where $\Pi^{[1]}_\parallel \equiv \hat z_i\hat z_j \Pi^{[1]}_{ij}$ denotes contraction with $\hat z$, and analogously for the other terms.
The first two terms start at linear order, with ${\rm tr}\left[\Pi^{[1]}\right]=\delta$ being the usual linear bias operator. In addition, 
$\Pi^{[1]}_\parallel$ needs to be included for a line-of-sight dependent tracer such as the Lyman-$\alpha$ 
forest~\cite{Chen:2021rnb,Ivanov:2023yla}. It can equivalently be traded for the velocity gradient along the line of 
sight~\cite{Desjacques:2018pfv}, $\eta \equiv \nabla_\parallel {\bf u}_\parallel=\hat z_i\hat z_j \nabla_i{\bf u}_j$.
The first two second-order operators are well-known from galaxy bias, and often equivalently rephrased in terms of 
${\cal G}_2= {\rm tr}\left[\left(\Pi^{[1]}\right)^2\right]-\left[{\rm tr}\left(\Pi^{[1]}\right)\right]^2$
and $\delta^2=\left[{\rm tr}\left(\Pi^{[1]}\right)\right]^2$. The last four second-order operators in~\eqref{eq:Olist} arise only for a line-of-sight 
dependent tracer.
Computing the power spectrum at one-loop order requires in general to include also the third-order operators~\cite{Desjacques:2018pfv}
\be\label{eq:Olist3rdOrderForPOneLoop}
  {\rm tr}\left[\Pi^{[1]}\Pi^{[2]}\right],\
  \Pi^{[2]}_\parallel {\rm tr}\big[\Pi^{[1]} \big],\
  \big[  \Pi^{[1]} \Pi^{[2]} \big]_\parallel , \
  \Pi^{[1]}_\parallel\Pi^{[2]}_\parallel,
\ee
with the first one being known from galaxy bias (equivalent to the commonly considered operator $\Gamma_3$~\cite{Eggemeier:2018qae}, 
see also appendix~\ref{app:eft-basis}) and the last four specific to line-of-sight dependent tracers.\footnote{%
The most general third-order operator basis includes in addition
\bea\label{eq:Olist3rdOrder}
  && {\rm tr}\left[\left(\Pi^{[1]}\right)^3\right],\  {\rm tr}\left[\left(\Pi^{[1]}\right)^2\right] {\rm tr}\left[\Pi^{[1]}\right],\
  \left[{\rm tr}\left(\Pi^{[1]}\right)\right]^3,\
   \Pi^{[1]}_\parallel{\rm tr}\big[\big( \Pi^{[1]} \big)^2 \big],\
   \Pi^{[1]}_\parallel\Big({\rm tr}\big[ \Pi^{[1]}  \big]\Big)^2,
   \nn \\
   &&
   \big[ \big( \Pi^{[1]} \big)^2\big]_\parallel {\rm tr}\big[\Pi^{[1]} \big], \
    \left(\Pi^{[1]}_\parallel\right)^2  {\rm tr}\big[\Pi^{[1]} \big] ,\
    \big[ \big( \Pi^{[1]} \big)^2\big]_\parallel \Pi^{[1]}_\parallel, \
  \left(\Pi^{[1]}_\parallel\right)^3, \
  \Pi^{[3]}_\parallel \,.
\eea
These yield redundant contributions to the flux power spectrum at one-loop order, but  
contribute at higher loop order or to higher 
$N$-point functions in general~\cite{Desjacques:2018pfv}.
Note that we find this to be the case also for $\Pi^{[3]}_\parallel$.
}
Finally, applying a 
power counting for which powers in the linear density are counted equally to gradient 
suppression (see e.g.~\cite{Pajer:2013jj,Ivanov:2023yla}), next-to leading gradient corrections at linear order in perturbation theory should be included as well, given by
\be\label{eq:NLP}
  \nabla^2{\rm tr}\left[\Pi^{[1]}\right],\ (\hat z\cdot\nabla)^2{\rm tr}\left[\Pi^{[1]}\right],\
  (\hat z\cdot\nabla)^2\Pi^{[1]}_\parallel\,.
\ee

In summary, the 3D Lyman-$\alpha$ flux power spectrum within the EFT approach can therefore be written as
\be\label{eq:PF3D}
  P_F(z,k,\mu)=\sum_{a,b}b_a(z)b_b(z)P_{ab}(z,k,\mu) + P_\text{stoch.}(z,k,\mu)\,,
\ee
where $\mu\equiv{\bf k}\cdot\hat z/k$, and the sum runs over all bias operators given above. 
Their cross power spectra are given by 
$\langle {\cal O}_a(z,{\bf k}){\cal O}_b(z,{\bf k}')\rangle\equiv(2\pi)^3\delta_D^{(3)}({\bf k}+{\bf k}')P_{ab}(z,k,\mu)$, 
and $P_\text{stoch.}$ is a stochastic contribution arising from integrating out small-scale fluctuations that are uncorrelated with those on 
large scales, giving rise to a $k$- and $\mu$-independent constant at leading order in gradient expansion~\cite{Desjacques:2018pfv}.
The projected 1D Lyman-$\alpha$ flux power spectrum is obtained by decomposing ${\bf k}=k_\parallel\hat z+{\bf k}_\perp$ and integrating 
over the components perpendicular to the line-of-sight, using $k_\parallel=\mu k$
and $\mathrm{d}^2{\bf k}_\perp=2\pi k_\perp\,\mathrm{d}k_\perp=2\pi k\,\mathrm{d}k$,
\begin{equation}
  \label{eq:projection-integral_general}
  P_{F,\mathrm{1D}}(z, k_\parallel) =
  \frac{1}{2\pi}\int_{k_\parallel}^\Lambda\!\mathrm{d}k\, k P_F(z, k, \mu = k_\parallel/k) \
  + I_\text{ct}(z,k_\parallel;\Lambda)\,.
\end{equation}
In principle, the integration over $k$ in eq.~\eqref{eq:projection-integral_general} should formally extend to arbitrarily small scales, 
including UV scales beyond the validity 
of the perturbative regime. Within the EFT setup this can be accounted for by introducing a projection counterterm $I_\text{ct}$ which 
absorbs the UV-dependence, such that the 1D flux power spectrum is independent of the UV cutoff $\Lambda$. Modelling the 1D power 
spectrum for 
$k_\parallel\leq k_\text{max}\ll k_J,k_\text{nl}$ requires choosing $\Lambda\geq k_\text{max}$. The contribution from the 
integration range $k_\parallel\leq k\leq k_\text{max}$ then covers the scales on which the EFT model for the 3D spectrum is within its range of 
validity, while the lack of knowledge of the contribution from $k_\text{max}\leq k\leq \Lambda$ is absorbed in the freedom to choose the free 
EFT parameters captured by $I_\text{ct}$~\cite{Garny:2018byk,Garny:2020rom,Fuss:2022zyt}.
The projection counterterm can be expanded in gradients similarly to the stochastic contribution to the 3D flux power spectrum, with 
higher-order terms suppressed by powers of $k_\parallel/k_\text{nl}$ or $k_\parallel/k_J$.
The dominant contribution is given by a redshift-dependent but $k_\parallel$-independent function, that can be treated analogously to the 
bias parameters (we  omit $\Lambda$ in the argument for brevity),
\be
  I_\text{ct} = I_\text{ct}^{(0)}(z)+{\cal O}\left((k_\parallel/k_\text{nl})^2,(k_\parallel/k_J)^2\right)\,.
\ee

The 3D power spectra $P_{ab}(z,k,\mu)$ entering eq.~\eqref{eq:PF3D} can be computed perturbatively.  In the one-loop approximation, one has 
$P_{ab}=P_{ab}^{\text{lin}}+P_{ab}^{\text{1L}}$ with
\bea\label{eq:Pab1L}
  P_{ab}^{\text{lin}} &=& K_a^{(1)}({\bf k},z)K_b^{(1)}({\bf k},z)P^{\text{lin}}(k)\,,\nn\\
  P_{ab}^{\text{1L}} &=& 3\int_q\, K_a^{(1)}({\bf k},z)K_b^{(3)}({\bf k},{\bf q},-{\bf q},z)P^{\text{lin}}(k)P^{\text{lin}}(q)\nn\\
  && {} + 3\int_q\, K_a^{(3)}({\bf k},{\bf q},-{\bf q},z)K_b^{(1)}({\bf k},z)P^{\text{lin}}(k)P^{\text{lin}}(q)\nn\\
  && {} + 2\int_q\, K_a^{(2)}({\bf k}-{\bf q},{\bf q},z)K_b^{(2)}({\bf k}-{\bf q},{\bf q},z)P^{\text{lin}}(|{\bf k}-{\bf q}|)P^{\text{lin}}(q)\,.
\eea
Here $P^{\text{lin}}(k)$ is the linear matter power spectrum, 
$\langle \delta_0({\bf k})\delta_0({\bf k}')\rangle=(2\pi)^3\delta_D^{(3)}\left({\bf k}+{\bf k}'\right)P^\text{lin}(k)$, and 
$K_a^{(n)}({\bf k}_1,\dots,{\bf k}_n,z)$ are defined as the perturbation theory kernels for bias operators ${\cal O}_a$,
\be
 {\cal O}_a({\bf k},z)=\sum_{n\geq 1}\int_{k_1}\cdots\int_{k_n}(2\pi)^3\delta_D^{(3)}({\bf k}-\sum_i {\bf k}_i)K_a^{(n)}({\bf k}_1,\dots,{\bf k}_n,z)\,\delta_0({\bf k}_1)\delta_0({\bf k}_2)\cdots\delta_0({\bf k}_n)\,,
\ee
evaluated at redshift $z$. For the common Einstein-de Sitter (EdS) approximation (being accurate at the sub-percent level for the one-loop power spectrum, see e.g.~ref.~\cite{Garny:2022fsh}), one has 
$K_a^{(n)}({\bf k}_1,\dots,{\bf k}_n,z)=[D(z)]^n K_a^{(n)}({\bf k}_1,\dots,{\bf k}_n)$. The bias kernels can be constructed from the well-known 
$F_n$ and $G_n$ kernels for $\delta$ and $\theta$~\cite{Bernardeau:2001qr}, e.g.~$K_\delta^{(n)}=F_n$ and $K_\eta^{(n)}=\mu^2G_n$. 
We provide explicit expressions for all relevant kernels in appendix~\ref{app_eft-kernels}.

In addition to the explicit dependence of the operators ${\cal O}_a$ and the resulting kernels  $K_a^{(n)}$ on the line-of-sight, redshift-space distortions give rise to further implicit dependence, see 
appendix~\ref{app:eft-rsd}. As discussed there, this amounts to replacing the kernels $K_a^{(n)}$ by correspondingly transformed kernels  
$K_a^{(n,s)}$, in close analogy to the 
case of galaxy bias. However, in contrast to galaxy clustering, all of the ``redshift-space 
counterterm'' operators are anyway already included in the operator basis, including in particular the last two operators in eq.~\eqref{eq:NLP}. 
The operator basis in real and redshift space is thus identical.

\subsection{Closure under renormalization}\label{sec:closure}

The EFT description ensures that UV contributions to the loop integrals for large $q$ can be absorbed into a renormalization of the bias 
parameters $b_a$ as well as the stochastic contribution $P_\text{stoch}$.
For the one-loop power spectrum eq.~\eqref{eq:Pab1L} this amounts to the requirement that the UV limit of the angle-averaged third-order kernels can be expressed as a linear 
combination of first-order kernels,
\be\label{eq:K3hard}
  3K_{a}^{(3)}({\bf k},{\bf q},-{\bf q})\big|^{\text{av}_{\hat q}}_{q\gg k} = s_{ab}^\text{1L}K_b^{(1)}({\bf k})+\frac{1}{q^2}s_{ab_2}^\text{1L}K_{b_2}^{(1)}({\bf k})+{\cal O}(k/q)^4\,,
\ee
with sum over the two leading-gradient ($b=\delta, \eta$) and three next-to leading gradient ($b_2$) operators from~\eqref{eq:NLP} (with 
linear kernels $K_{b_2}^{(1)}({\bf k})\in\{-k^2,-\mu^2k^2,-\mu^4k^2\}$),
and some numerical coefficients $s_{ab}^\text{1L}$ and  $s_{ab_2}^\text{1L}$, respectively. 

We checked that this closure condition is indeed satisfied for all 22 line-of-sight dependent bias operators ${\cal O}_a$ contributing at third order in perturbation theory, being specifically those from eqs.~\eqref{eq:Olist}, ~\eqref{eq:Olist3rdOrderForPOneLoop}, and~\eqref{eq:Olist3rdOrder}. We provide explicit numerical values for the corresponding renormalization coefficients $s_{ab}^\text{1L}$ and  $s_{ab_2}^\text{1L}$  in appendix~\ref{app:eft-sab1L}. 
Notably, we furthermore find that
eq.~\eqref{eq:K3hard} 
holds analogously also for the redshift-space kernels, with identical $s_{ab}^\text{1L}$, and with coefficients $s_{ab_2}^\text{1L}$ 
complemented by additional contributions, see ~\ref{app:eft-rsd} and~\ref{app:eft-sab1L}. Furthermore, we find that the UV limit of 
the loop contribution in the last line of eq.~\eqref{eq:Pab1L} can be renormalized by a stochastic EFT correction of the form
\be
  P_\text{stoch.} = c_0(z) + \sum_{m=0}^2c_{2,m}(z)\mu^{2m}k^2 + {\cal O}(k^4)\,,
\ee
in agreement with ref.~\cite{Desjacques:2018pfv}, except for
requiring terms up to $\mu^4k^2$ at next-to leading gradient order.\footnote{%
This can be understood in analogy to backreaction-induced terms~\cite{Bakx:2026rmd}. See also v3 of ref.~\cite{Ivanov:2023yla} and~\cite{Kurita:2026nts}.
} 

When imposing a UV cutoff $\Lambda\gg k_\text{max}$ for the loop integrals, the requirement that the power spectrum is 
$\Lambda$-independent implies that the `bare' bias coefficients $b_a$ need to compensate for the cutoff-dependence, leading to 
renormalization group equations for which the $s_{ab}^\text{1L}$ and  $s_{ab_2}^\text{1L}$ furnish the anomalous dimension matrices at 
one-loop order~\cite{Bakx:2025cvu,Bakx:2026rmd}.
Alternatively, it is equivalently possible to define renormalized bias operators~\cite{Assassi:2014fva} 
$[{\cal O}_a]={\cal O}_a+Z_{ab}{\cal O}_b$ and corresponding $\Lambda$-independent bias coefficients $b_{[a]}$, with renormalization 
constants $Z_{ab}=-\sigma_\Lambda^2 s_{ab}^\text{1L}$ where $\sigma_\Lambda^2=\int_{q<\Lambda}P^\text{lin}(q)$~\cite{Bakx:2025cvu}. 
This is in practice equivalent to replacing
$K_a^{(3)}({\bf k},{\bf q},-{\bf q})\mapsto K_{[a]}^{(3)}({\bf k},{\bf q},-{\bf q})\equiv K_a^{(3)}({\bf k},{\bf q},-{\bf q})-K_a^{(3)}({\bf k},{\bf q},-{\bf q})|_{q\to\infty}$ 
in eq.~\eqref{eq:Pab1L} and $b_a\mapsto b_{[a]}$ in~\eqref{eq:PF3D}. We adopt this scheme in the following and omit the square brackets 
for brevity. Bias renormalization can equivalently be applied to the bias operators transformed into redshift-space, 
see appendix~\ref{app:eft-rsd}.

\subsection{Reduced EFT model for the 1D power spectrum}\label{sec:1Dmodel}

For the projected 1D power spectrum, the various bias operators are in practice highly degenerate, taking also the additional freedom due to 
$I_\text{ct}$ into account~\cite{Karacayli:2026wtw}. When considering the 1D spectrum as the only Lyman-$\alpha$ observable, it has been 
shown~\cite{Garny:2018byk,Garny:2020rom,Fuss:2022zyt}
that a reduced EFT model can describe the 1D power spectrum adequately on weakly non-linear scales. We adopt it in the following, and 
leave an investigation of the full model to future work; this would require to include additional information beyond the 1D power spectrum for 
breaking parameter degeneracies~\cite{deBelsunce:2025bqc,Karacayli:2026wtw}. The reduced model amounts to including only a subset of 
bias operators, specifically the leading-gradient bias operators that contribute already at linear order. We use the basis $\delta$ and 
$\eta=\nabla_\parallel {\bf u}_\parallel$, with corresponding bias coefficients $b_\delta(z)$ and $b_\eta(z)$. The latter can also absorb the 
leading redshift-space correction from the Kaiser term by redefining $b_\eta+f\mapsto b_\eta$ (cf.~appendix~\ref{app:eft-rsd}).  We 
parametrise $b_\delta(z)$ and $b_\eta(z)$ in terms of a relative bias $\beta(z)\equiv b_\eta(z)/b_\delta(z)$ and an overall amplitude of the 
power spectrum $A(z)\propto b_\delta(z)^2$. These are complemented by the 1D projection counterterm $I_\text{ct}(z)$. 
Following ref.~\cite{Garny:2018byk}, we can thus express the 1D power spectrum in terms of the three integrals
\begin{subequations}\label{eqs:projection-integrals}
  \begin{align}
    I_0(z, k_\parallel) &= \frac{1}{2\pi}\int_{k_\parallel}^\infty\!\mathrm{d}k\, k\,\exp(-(k/k_\mathrm{f})^2)\,  P_{\delta\delta}(z, k)\,, \\
    I_2(z, k_\parallel) &= \frac{1}{2\pi}\int_{k_\parallel}^\infty\!\mathrm{d}k\, k\,\exp(-(k/k_\mathrm{f})^2)\, \frac{k_\parallel^2}{k^2} P_{\delta\theta}(z, k)\,, \\
    I_4(z, k_\parallel) &= \frac{1}{2\pi}\int_{k_\parallel}^\infty\!\mathrm{d}k\, k\,\exp(-(k/k_\mathrm{f})^2)\, \frac{k_\parallel^4}{k^4} P_{\theta\theta}(z, k) \,,
  \end{align}
\end{subequations}
involving the matter, velocity-divergence and cross power spectra (note that we used $P_{\delta\eta}=k_\parallel^2/k^2P_{\delta\theta}$ and 
$P_{\eta\eta}=k_\parallel^4/k^4P_{\theta\theta}$ here).
Here the sharp-$k$ UV cutoff is replaced by an exponential damping function, with suppression scale 
$k_{\rm f}\gg k_\text{max}$. By construction, the 1D projection counterterm $I_\text{ct}$ ensures that the result is insensitive to the precise 
choice of this scale~\cite{Garny:2020rom}; 
we adopt $k_\mathrm{f} = \qty{18}{\h\per\mega\parsec}$ for 
definiteness.\footnote{%
While used as an a priori arbitrary cutoff here, the exponential damping could also be taken as a proxy for pressure-smoothing of the IGM. In 
this case, $k_{\rm f}$ could be associated with a time-averaged Jeans scale~\cite{Gnedin:1997td}. In the spirit of the EFT 
approach, we instead account for the marginalization over the impact of IGM pressure on the scales $k\ll k_J$ of interest via the projection 
counterterm $I_\text{ct}$.
}

In summary, the effective description of the 1D flux power spectrum takes the form
\begin{multline}\label{eq:eftmodel}
  P_{F,\mathrm{1D}}(z, k_\parallel) = A(z)
  \exp\left[ -\left( \frac{k_\parallel}{k_\mathrm{T}} \right)^2 \right] \\
  \times \left[ I_0(z, k_\parallel) + 2 \beta(z) I_2(z, k_\parallel) + \beta(z)^2 I_4(z, k_\parallel) + I_\mathrm{ct}(z) \right]\,,
\end{multline}
where
\be
  A(z)\equiv b_\delta(z)^2, \qquad \beta(z)\equiv \frac{b_\eta(z)}{b_\delta(z)}
\ee
are EFT parameters related to density and velocity bias, and we include the projection counterterm $I_\mathrm{ct}$ in leading-gradient 
approximation.
In addition, we allow for damping along the line-of-sight, as expected from thermal broadening~\cite{Hui:1997dp}. Potentially, also various 
observational effects can lead to a similar damping~\cite{Palanque-Delabrouille:2019iyz}. In practice, on the scales of interest, 
$k_\parallel\leq k_\text{max}$, these have only a minor impact and are highly degenerate with the considered EFT 
parameters~\cite{Garny:2020rom}. We therefore fix $k_\mathrm{T} = \qty{0.11}{\s\per\km}$ (of order \qty{10}{\h\per\mega\parsec}) for definiteness.
Over the restricted redshift range that we consider in our analysis (see section~\ref{sec:desi-covariance}), we model the time-dependence of 
EFT terms by a simple power-law, with pivot redshift $z_\mathrm{p} = 3.0$,
\begin{equation}
\label{eq:bias_PLs}
  A(z) = \alpha_F \left(\frac{1+z}{1+z_\mathrm{p}}\right)^{\gamma_F},\quad \beta(z) = \alpha_\beta \left(\frac{1+z}{1+z_\mathrm{p}}\right)^{\gamma_\beta},\quad I_\mathrm{ct}(z) = \alpha_\mathrm{ct} \left(\frac{1+z}{1+z_\mathrm{p}}\right)^{\gamma_\mathrm{ct}}\,.
\end{equation}
Thereby, at the stage of the EFT expansion, we consider six free parameters
\begin{equation}
\label{eq:EFT_summary}
  \left\{ \alpha_F, \gamma_F, \alpha_\beta, \gamma_\beta, \alpha_\mathrm{ct}, \gamma_\mathrm{ct} \right\}\,,
\end{equation}
which describe the relationship between the IGM and the underlying DM structure as well as controlling the perturbative expansion for 
unknown UV physics.

The 1D power spectrum is naturally measured in velocity units, and the theory prediction is converted into velocity space using the 
redshift-dependent conversion factor
\begin{equation}
  g(z) = \frac{H(z)}{h(1+z)} \frac{\unit{\km\per\s}}{\unit{\mega\parsec\per\h}}\,.
\end{equation}
More specifically, the power spectrum is converted by 
$P_{3\mathrm{D}}^{(\unit{\km\per\s})^3} = g^3\,P_{3\mathrm{D}}^{(\unit{\mega\parsec\per\h})^3}$ and the wave vector by 
$k^{\unit{\s\per\km}} = g^{-1}\, k^{\unit{\h\per\mega\parsec}}$.

In order to efficiently evaluate the EFT model, we developed a highly parallelized code in the \texttt{Julia} language~\cite{Bezanson:2014pyv}.
Taking as an input the linear power spectrum from the Einstein-Boltzmann code \texttt{CLASS}~\cite{Blas:2011rf}, it computes the 1-loop 
SPT integrals in eqs.~\eqref{eq:Pab1L} (using the ``IR-safe integrand''-method from \cite{Blas:2013bpa,Blas:2013aba,Carrasco:2013sva})  for the three different correlations 
$P_{\delta\delta}, P_{\delta\theta}$, and $P_{\theta\theta}$ numerically on a grid of 100 log-spaced $k$-values from 
$\qty{0.1}{\h\per\mega\parsec} \leq k \leq \qty{40}{\h\per\mega\parsec}$ using the \texttt{Integrals.jl}~\cite{Rackauckas:2017} interface to 
\texttt{HCubature.jl}~\cite{Johnson:2017}, which implements multidimensional integration 
and is based on the routines described in ref.~\cite{Genz:1980}.
The IR/UV cutoffs of the loop integrals 
themselves are chosen to be \qty{e-4}{\h\per\mega\parsec} and \qty{e2}{\h\per\mega\parsec} respectively, but 
due to the addition of the bias and counter terms the analysis is insensitive to these specific values.
The loop calculations serve as input to the 1D projections, eqs.~(\ref{eq:projection-integral_general}, \ref{eqs:projection-integrals}), 
needed for the EFT model presented before, which we implemented by using 
the adaptive Gauss-Kronrod quadrature package \texttt{QuadGK.jl}~\cite{Johnson:2013}.

\begin{figure}[t]
  \centering
  \includegraphics{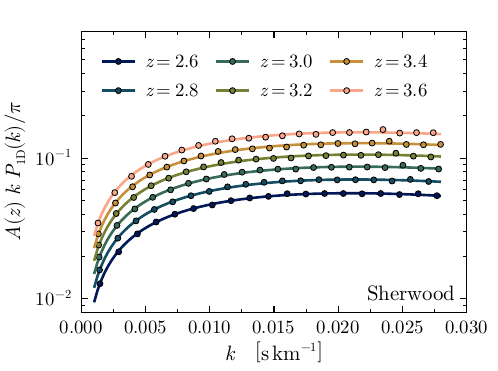}
  \caption{1D Lyman-$\alpha$ flux power spectrum from the Sherwood simulation suite~\cite{Bolton:2016bfs} (points) together with the 
  best-fit EFT model~\eqref{eq:eftmodel}, adopting the redshift range and scale-cut employed for our EFT analysis.
  Note that here both the simulation data and EFT model are shown without including astrophysical contaminants as discussed
  in section~\ref{sec:forecast}, for the purpose of 
  validation. 
  We rescaled the data with a redshift dependent factor \(A(z) = 1.1 \left((1 + z)/4\right)^{2.6}\) for 
  presentation purposes. 
  }\label{fig:ps1d-sherwood}
\end{figure}

\subsection{Comparison to Sherwood simulation}\label{sec:sherwood}

For the sake of model validation, we employed the Sherwood simulation suite~\cite{Bolton:2016bfs}, a set of high-resolution hydrodynamical 
simulations using a modified version of the \texttt{P-GADGET}-3 code, based on \texttt{GADGET}-2~\cite{Springel:2005mi}.
To estimate the Lyman-$\alpha$ spectra, the optical depths along 5000 line-of-sight directions per snapshots of the simulations in the range 
$2 \leq z \leq 7$ with a step size of $\Delta z = 0.2$ is provided as part of the Sherwood simulation output. Fourier transforming and averaging them leads to the 1D flux power spectrum~\cite{Garny:2018byk}. 
In figure~\ref{fig:ps1d-sherwood}, we show this 1D flux power spectrum based on the Sherwood data together with the best-fit result of the model 
introduced above. We include only the redshift- and scale-range used in the EFT analysis below (see section~\ref{sec:desi-covariance}).
The fitting procedure maximizes the log-likelihood, as described in more detail further down in section \ref{sec:data-analysis}, 
with the help of the \texttt{LBFGS} optimizer of the \texttt{Optim.jl} package~\cite{Mogensen:2018}.
Let us stress that the errors on the simulation measurements are only statistical, 
thereby not realistically accounting for all sources of error in comparison to real world applications.
At the best-fit point the $\chi^2$ and reduced $\chi^2$ values are
\begin{equation}
  \chi^2 \approx 105.2\,, \quad \frac{\chi^2}{\#\text{DoF}} \approx 0.92\,.
\end{equation}
We note that the EFT model yields a good fit to the simulation data even when extending the range beyond the scale-cut used throughout 
this work, but limit our analysis to the conservative choice compatible with requirements from EFT validity.

\section{Confronting models with data}
\label{sec:forecast}

Extensions of the cosmological standard model like those discussed in section \ref{sec:models} eventually
have to be confronted with actual data from large-scale structure observations.
Here we discuss the most relevant astrophysical sources of contamination that one needs to take into
account when analysing the Lyman-$\alpha$ forest (in section~\ref{sec:contaminants}),
before presenting the statistical methodology of our analysis in section~\ref{sec:data-analysis}.
In particular, as described in more detail below, we will adopt the Fisher matrix formalism,
mostly using the measured DESI covariance as a benchmark when illustrating our results.

\newpage
\subsection{Astrophysical contaminants}\label{sec:contaminants}
In observations of the Lyman-$\alpha$ forest there are various contaminants that obstruct the measurement
of the 1D power spectrum. The two main classes of these contaminants are metal lines contamination
and so-called high column density systems.
Throughout, we adopt the contaminant model of refs.~\cite{Karacayli:2025svi,Ravoux:2025uik,Chaves-Montero:2026hqd};
see also refs.~\cite{SDSS:2004kjl,McDonald:2004xp,Font-Ribera:2012qgn,BOSS:2013rpr,Rogers:2017bmq,Rogers:2017eji,eBOSS:2018qyj,Karacayli:2023oqv,Tan:2025tmr,Ma:2025vvi}.

\subsubsection{Metal line contaminations}
Since the Lyman-$\alpha$ forest measurements are absorption spectra of the background emission of
quasars, they inherently depend on the constituents of the absorbing medium, the IGM.
Importantly, the IGM does not consist of hydrogen alone.
Heavier elements are also present, even if not nearly as abundant as hydrogen, and if their spectrum contains
a transition line close to the Lyman-$\alpha$ transition, this will contribute to the measured absorption spectrum.
Concretely, the misidentification of such a line as a Lyman-$\alpha$ line would correspond to a slightly wrong
assignment of the redshift of that line, resulting in a (roughly) constant velocity shift $\Delta v$ between
where the suppression actually takes places and where it shows up when interpreted as hydrogen absorption.
In Fourier space, and hence in the 1D power spectrum, these constant offsets thus induce oscillations
(with a characteristic wavelength that is determined by the restframe wavelength difference between the two lines).

\begin{table}[tp]
  \centering
  \begin{tabular}{cS[table-format=4.2]cS[table-format=4.2]S[table-format=4.2]}
    \toprule
    \multicolumn{2}{c}{Line 1} & \multicolumn{2}{c}{Line 2} & \multicolumn{1}{c}{$\Delta v$} \\
                               & {$[\unit{\angstrom}]$}     &       & {$[\unit{\angstrom}]$} & {$[\unit{\km\per\s}]$} \\
    \midrule
    Ly$\alpha$                 & 1215.67                    & SiIII & 1206.52                & 2264.99 \\
    Ly$\alpha$                 & 1215.67                    & SiIIa & 1190.42                & 6292.4 \\
    Ly$\alpha$                 & 1215.67                    & SiIIb & 1193.28                & 5573.01 \\
    SiIII                      & 1215.67                    & SiIIa & 1190.42                & 4027.41 \\
    SiIII                      & 1215.67                    & SiIIb & 1193.28                & 3308.02 \\
    SiIIa                      & 1190.42                    & SiIIb & 1193.28                & 719.39 \\
    \bottomrule
  \end{tabular}
  \caption{Metal lines and their separation in velocity units responsible for the oscillatory imprint on the 1D power spectrum included in our analysis (see also refs.~\cite{Karacayli:2025svi,Chaves-Montero:2026hqd}). }
  \label{tab:metallines}
\end{table}

In order to comply with the precision of the DESI measurements, and following the findings of
ref.~\cite{Karacayli:2025svi}, we consider the
metal line pairs in table~\ref{tab:metallines} to be the dominant sources of contaminations.
Based on the model presented in ref.~\cite{Chaves-Montero:2026hqd}, these are grouped into three multiplicative
($C_{\text{Ly}\alpha\text{-SiIII}}$, $C_{\text{Ly}\alpha\text{-SiII}}$, $C_{\text{SiII-SiIII}}$), and one additive term
($C_{\text{SiII-SiII}}$).

The multiplicative terms act as
\begin{equation}
\label{eq:Cmult}
  P_{1\mathrm{D}}^{\text{w/mult.metals}} = \left(1 + C_{\text{Ly}\alpha\text{-SiIII}} + C_{\text{Ly}\alpha\text{-SiII}} + C_{\text{SiIII-SiII}}\right) P_{1\mathrm{D}}
\end{equation}
in Fourier space. Here $P_{1\mathrm{D}}$ is the spectrum without contaminants, e.g.~from
the  analytic model presented in section~\ref{sec:eft}, and we suppressed the $k$ and $z$-dependences.
Starting with correlations between Ly$\alpha$ and SiIII lines, we adopt
\begin{equation}
  C_{\text{Ly}\alpha\text{-SiIII}} = A_\text{SiIII}^2 + 2 A_\text{SiIII} D_\text{SiIII} \cos\left(k_\parallel \Delta v_{\text{Ly}\alpha\text{-SiIII}}\right)\,.
\end{equation}
Here $A_\text{SiIII} \equiv f_\text{SiIII} / (1 - \bar{F})$ is expressed in terms of the mean flux and a
relative amplitude $f_\text{SiIII}$ that is taken as a free parameter of the model, and
$D_\text{SiIII} \equiv 2 - 2 / (1 + \exp\left(- k_\parallel / k_\text{SiIII}\right))$.
This latter term takes into
account that the distributions of hydrogen and SiIII are only correlated at large scales
(see, e.g.~ref.~\cite{Chaves-Montero:2026hqd}), which introduces
$k_\text{SiIII}$ as another free parameter to describe the decorrelation at small scales.
We describe the Ly$\alpha$-SiII correlations correspondingly,
\begin{equation}
  C_{\text{Ly}\alpha\text{-SiII}} = A_\text{SiII}^2 \left(1 + r^2\right) + 2 A_\text{SiII} D_\text{SiII} \left[\cos\left(k_\parallel \Delta v_{\text{Ly}\alpha\text{-SiIIb}}\right) + r \cos\left(k_\parallel \Delta v_{\text{Ly}\alpha\text{-SiIIa}}\right)\right]\,,
\end{equation}
taking into account that there are two lines (SiIIa and SiIIb) in the range that is relevant for
Lyman-$\alpha$ observations.
The factor $r \equiv r_\text{ab} r_\text{SiIIa}$ is the effective SiIIa-SiIIb ratio in terms of the relative oscillator
strength $r_\text{ab} = (0.277 \cdot 1190.42) / (0.575 \cdot 1193.28)$ between the two transition lines,
set by the atomic line transition strengths times the wavelength (taken from \url{https://physics.nist.gov/asd}).
$r_\text{SiIIa}$ is a
free parameter to characterize potential deviations from an optically thin medium.
As for SiIII, we parametrise the amplitude in terms of the relative strength with respect to the mean flux,
$A_\text{SiII} = r_{\mathrm{b}3} f_\text{SiII} / (1 - \bar{F})$, where
$r_{\mathrm{b}3} = (0.575 \cdot 1193.28) / (1.67 \cdot 1206.51)$ is the relative oscillator strength between the SiIIb
and SiIII line.\footnote{%
\label{fn:shared}
Note that this parametrisation of $r_\text{SiIIa}$ and  $f_\text{SiII}$
matches the implementation in \texttt{cup1d} (\url{https://github.com/igmhub/cup1d}),
slightly differing from the description in ref.~\cite{Chaves-Montero:2026hqd}.
}
The small-scale decorrelation is again modeled as
$D_\text{SiII} = 2 - 2 / (1 + \exp\left(- k_\parallel / k_\text{SiII}\right))$
with a  $k_\text{SiII}$ describing the decorrelation scale.
The third term in eq.~\eqref{eq:Cmult}, finally, describes the correlations between the SiII and SiIII lines:
\begin{equation}
  C_{\text{SiII-SiIII}} = 2 A_\text{SiII} A_\text{SiIII} r_\text{SiII-SiIII} \left[\cos\left(k_\parallel \Delta v_{\text{SiIIb-SiIII}}\right) + r \cos\left(k_\parallel \Delta v_{\text{SiIIa-SiIII}}\right)\right]\,.
\end{equation}
Here no decorrelation term is included, following refs.~\cite{Karacayli:2025svi,Chaves-Montero:2026hqd}, 
but we do add an additional free parameter $r_\text{SiII-SiIII}$ that models the deviation from
an optically thin medium, in analogy to the free parameter $r_\text{SiIIa}$ above.

The additive term $C_{\text{SiII-SiII}}$ in eq.~\eqref{eq:Cmult} corresponds to the autocorrelation of SiII lines,
which unlike the other contributions is independent of the Lyman-$\alpha$ power spectrum
itself~\cite{Karacayli:2023oqv}.
In $v$-space, it is modeled as a pair of Gaussians in the optically thin
limit~\cite{Karacayli:2025svi,Chaves-Montero:2026hqd}, which in Fourier space leads to
the following contribution to the 1D power spectrum:
\begin{equation}
  C_{\text{SiII-SiII}} = f_\text{SiII-SiII}^2 r_\mathrm{bc}^2 \left[1 + r_\mathrm{ab}^2 + 2 r_\mathrm{ab} \cos\left(k_\parallel \Delta v_\text{SiII-SiII}\right)\right] \exp\left(-k_\parallel^2/k_\text{SiII-SiII}^2\right) \,.
\end{equation}
Here the amplitude $f_\text{SiII-SiII}$ is again introduced in terms of the ratios of the oscillator strengths
between SiIIb and SiIIc,
$r_\mathrm{bc} = (0.575 \cdot 1193.28) / (1.22 \cdot 1260.42)$, and
$r_\mathrm{ab} = (0.277 \cdot 1190.42) / (0.575 \cdot 1193.28)$
is the oscillator strength ratio between the SiIIa and SiIIb transition lines.\footref{fn:shared}

\begin{figure}
    \centering
  \includegraphics[width=\textwidth]{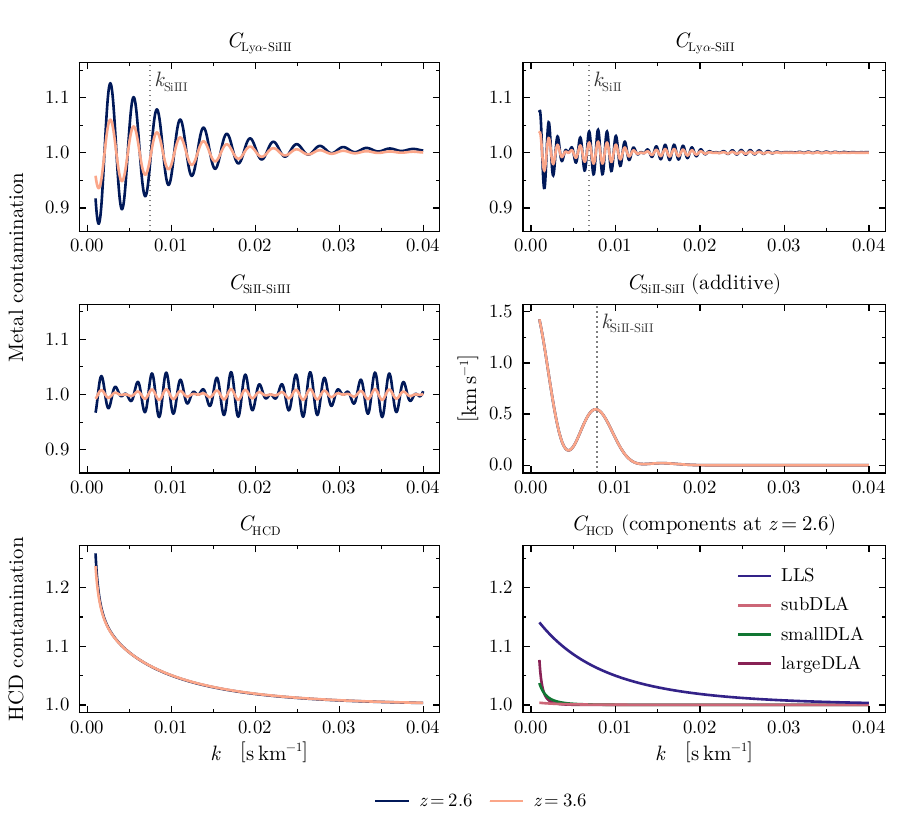}
  \caption{Exemplary contributions of the astrophysical contaminants to the 1D power spectrum,
  for redshifts of $z = 2.6$ and $z = 3.6$.
 For the 12 independent contaminant parameters,  cf.~eq.~\eqref{eq:contsummary},
 we use here the values stated in table~\ref{tab:mock-parameters}, based on the best-fit found by the DESI analysis \cite{Chaves-Montero:2026hqd}.
  The SiII-SiII contribution is additive, while all other contributions are multiplicative,
  cf.~eq.~\eqref{eq:contsummary}.
  Note that the only additive component (SiII-SiII) is redshift-independent, but its {\it relative} importance still decreases with $z$,
  in line with the other metal components, as the 1D power spectrum increases. 
   }
  \label{fig:contaminants}
\end{figure}

In total, we model the metal-corrected 1D power spectrum in our analysis as
\begin{equation}
  P_{1\mathrm{D}}^{\text{w/metals}} = \left(1 + C_{\text{Ly}\alpha\text{-SiIII}} + C_{\text{Ly}\alpha\text{-SiII}} + C_{\text{SiIII-SiII}}\right) P_{1\mathrm{D}} + C_{\text{SiII-SiII}} \,,
  \label{eq:metal}
\end{equation}
based on 8 free parameters
$\{f_\text{SiIII}, f_\text{SiII}, f_\text{SiII-SiII}, r_\text{SiIIa}, r_\text{SiII-SiIII}, k_\text{SiIII}, k_\text{SiII}, k_\text{SiII-SiII}\}$
that in principle must be estimated from data.  As we will demonstrate further down, however, there are
important degeneracies of these phenomenological parameters -- amongst themselves as well as with other
cosmological parameters -- which fundamentally limits the possibility to determine them with high precision.
For illustration, we show the various contributions entering in eq.~\eqref{eq:metal} in the top
four panels of figure~\ref{fig:contaminants}, for two representative redshift choices of $z=2.6$ and $z=3.6$.
We choose the metal line parameter values
derived from the DESI analysis for $\Lambda$CDM~\cite{Chaves-Montero:2026hqd}
(and summarized further down in table~\ref{tab:mock-parameters}).
Notably, the additive component is independent of redshift -- but due to the larger power of higher redshift
observations, cf.~figure~\ref{fig:ps1d-sherwood}, it still becomes relatively speaking
much less important with increasing redshift.

\begin{table}[tp]
  \centering
  \begin{tabular}{l|S[table-format=1.4]S[table-format=1.4]S[table-format=3.3]S[table-format=-1.4]}
    \toprule
    Category  & {$a_0$} & {$a_1$} & {$b_0$}                & {$b_1$} \\
    &         &         & {$[\unit{\km\per\s}]$} & \\
    \midrule
    LLS       & 2.2001  & 0.0134  & 36.449                 & -0.0674 \\
    Sub-DLA   & 1.5083  & 0.0994  & 81.388                 & -0.2287 \\
    Small DLA & 1.1415  & 0.0937  & 162.95                 & 0.0126 \\
    Large DLA & 0.8633  & 0.2943  & 429.58                 & -0.4964 \\
    \bottomrule
  \end{tabular}
  \caption{Values for the parameters entering the HCD templates for the different types of systems~\cite{Rogers:2017bmq}, cf.~eqs.~(\ref{eq:HCD1}, \ref{eq:HCD2}).
  }
  \label{tab:hcd-params}
\end{table}

\subsubsection{High column density systems}
The second source of systematic biases in the analysis of the Lyman-$\alpha$ forest are so-called high column
density systems (HCDs).
These are hydrogen clouds with relatively high densities, mostly near galaxies, that can absorb the
background emission so efficiently that the spectral shape of the absorption line is changed.
A damped Lyman-$\alpha$ system (DLA), for example, has a profile shape that extends further than
an ordinary Lyman-$\alpha$ system, which changes the reconstructed size and position of the object.
Based on their column density, HCDs can be classified into four different groups~\cite{Rogers:2017bmq}:
Lyman limit systems (LLSs; \qtyrange[per-mode=power]{1.6e17}{1e19}{\per\cm\squared}),
sub-DLAs (\qtyrange[per-mode=power]{1e19}{2e20}{\per\cm\squared}),
small-DLAs (\qtyrange[per-mode=power]{2e20}{1e21}{\per\cm\squared}), and large-DLAs
($>\!\qty[per-mode=power]{1e21}{\per\cm\squared}$).
Due to their different profile shape it is in principle possible to find and mask these systems before
estimating the 1D power spectrum, thus effectively removing them as contamination source.
In practice, however, the
DLA finder algorithm employed by DESI is only $\sim\!\qty{80}{\percent}$ complete~\cite{DESI:2025brt},
which is expected to be reduced for lower column densities such as sub-DLAs
(with the impact of the LLSs being unaccounted for).
Based on simulations \cite{Rogers:2017bmq}, template functions have been empirically found and fitted, which
account for scale and redshift dependence of the HCD contamination.
Based on these results, we follow ref.~\cite{Chaves-Montero:2026hqd} in modeling the HCD contamination as
\begin{equation}
\label{eq:HCD1}
  P_{1\mathrm{D}}^\text{w/HCD} = \underbrace{\left( 1 + f_\text{norm}^\mathrm{HCD} + \sum_i f_i^\mathrm{HCD} \left[ a_i(z)\, \mathrm{e}^{b_i(z)\, k_\parallel}) - 1 \right]^{-2} \right)}_{\equiv C_\mathrm{HCD}} P_{1\mathrm{D}}\,,
\end{equation}
where $f_\text{norm}^\mathrm{HCD} \equiv 0$ due to the high level of degeneracy with the other
parameters.
The sum itself accounts for the different types of HCDs,
and for each of them the redshift evolution of the
parameters $a$ and $b$ is given by
\begin{equation}
\label{eq:HCD2}
  a_i(z) = a_{0,i} \left(\frac{1 + z}{3}\right)^{a_{1,i}}\,, \quad b_i(z) = b_{0,i} \left(\frac{1 + z}{3}\right)^{b_{1,i}}\,,
\end{equation}
with values for the fixed coefficients appearing in this expression listed in table~\ref{tab:hcd-params}.
Their combined effect is displayed in the bottom left panel of figure~\ref{fig:contaminants}, for which
we again use values of the individual system abundances $f_i^{\rm HCD}$ derived from the
reported results in ref.~\cite{Chaves-Montero:2026hqd}. For illustration, we also show separately
the individual components for redshift of 2.6 in the bottom right panel.

\subsubsection{Summary}
\label{sec:model_summary}
In summary, we aim at fully capturing the effect of the contaminants by
modifying the underlying 1D power spectrum $P_{1\mathrm{D}}$ as
\begin{equation}
\label{eq:contsummary}
  P_{1\mathrm{D}}^{\text{w/cont.}} = \left(1 + C_{\text{Ly}\alpha\text{-SiIII}} + C_{\text{Ly}\alpha\text{-SiII}} + C_{\text{SiIII-SiII}}\right) C_\mathrm{HCD} P_{1\mathrm{D}} + C_{\text{SiII-SiII}} \,,
\end{equation}
introducing a total of 12 free parameters
\bea
  \{ &f_\text{SiIII}, f_\text{SiII}, f_\text{SiII-SiII}, r_\text{SiIIa}, r_\text{SiII-SiIII}, k_\text{SiIII}, k_\text{SiII}, k_\text{SiII-SiII},&\nn \\
     &f^\mathrm{HCD}_\text{LLS}, f^\mathrm{HCD}_\text{subDLA}, f^\mathrm{HCD}_\text{smallDLA}, f^\mathrm{HCD}_\text{largeDLA} \}\,. \label{eq:contaminants_summary}
\eea
The effect of the different contributions is depicted in figure~\ref{fig:contaminants}. A priori, from a theoretical point of view, these
contaminants are distinct from the EFT corrections, with the former imprinting non-trivial features within the $k$-range of interest while the
latter describe the impact of UV scales. However, in practice, some degeneracies may exist. While oscillatory features due to metal line
contributions are less prone to such degeneracies due to their characteristic scale-dependence, HCD contaminants featuring a rather
smooth $k$-dependence can be hard to distinguish from the impact of variations in EFT parameters, as we will discuss in detail below.

\subsection{Fisher analysis}\label{sec:data-analysis}
When comparing a model and its prediction to observations, a crucial quantity describing not only the accuracy of
the model and the constraints on its parameters, but also its internal degeneracies and its {information
content}, is the Fisher matrix.
It is given in terms of the Hessian of the logarithm of the model likelihood,
\begin{equation}\label{eq:fisher-hessian}
  \mathbf{F} = - \Hessian \ln \mathcal{L}\,,
\end{equation}
at the maximum likelihood point, and can be inverted to find the covariance matrix of the model parameters
\begin{equation}
  \mathbf{C} = \mathbf{F}^{-1}\,.
\end{equation}
Assuming that the data vector $\mathbf{P}$ (length $n$) is accurately described by a multivariate Gaussian
distribution with covariance matrix $\mathbf{\Sigma}$, the likelihood is given by 
\begin{equation}
  \ln\mathcal{L}(\boldsymbol{\theta}) = -\frac12 \left(\mathbf{P} - \mathbf{R}(\boldsymbol{\theta})\right)^\intercal \mathbf{\Sigma}^{-1} \left(\mathbf{P} - \mathbf{R}(\boldsymbol{\theta})\right) - \frac12 \ln \left|\mathbf{\Sigma}\right| - \frac{n}{2} \ln(2\pi)\,,
\end{equation}
where the vector of model parameters is $\boldsymbol{\theta}$ and the model prediction is $\mathbf{R}(\boldsymbol{\theta})$.
Note that the last two terms just reflect the arbitrary (constant) normalization of the likelihood and
do not contribute to the model covariance.
Alternatively, the Fisher matrix can also be defined using derivatives of the model prediction directly
\begin{equation}\label{eq:fisher-gn}
  \mathbf{F} = \frac{\partial \mathbf{R}(\boldsymbol{\theta})}{\partial \boldsymbol\theta}^\intercal \, \boldsymbol{\Sigma}^{-1}\, \frac{\partial \mathbf{R}(\boldsymbol{\theta})}{\partial \boldsymbol\theta} \,,
\end{equation}
which in practice is numerically favourable as it involves only first derivatives instead of second derivatives.
This formulation is adopted throughout the analysis, but it has been checked that both definitions agree within our numerical sensitivity.
If the values of the model parameters are Gaussian distributed, the standard error for each
parameter $\theta_i$ can be obtained as $\sigma_i = C_{ii}$.
The inclusion of priors is also straightforward in this description; if the priors for $\boldsymbol{\theta}$
follow a Gaussian distribution with width
$\boldsymbol{\sigma}^\text{prior}$,  the Fisher matrix receives an additive contribution,
\begin{equation}\label{eq:fisher-with-prior}
  \mathbf{F}^\text{posterior} = \mathbf{F} + \mathbf{F}^\text{prior}\,,
\end{equation}
with $\mathbf{F}^\text{prior} = (\diag \boldsymbol{\sigma}^\text{prior}_i)^{-1}$.
In general, a subset of $\boldsymbol{\theta}$ will be nuisance parameters that should be marginalized
or profiled over in order to obtain consistent constraints on the model parameters of interest.
In the language of the Fisher matrix, marginalization corresponds to taking the block matrix describing the quantities of interest from the covariance matrix $\mathbf{C}$, while profiling corresponds to fixing the respective parameters to their true model values and hence to taking the submatrix directly from the Fisher matrix $\mathbf{F}$ and inverting afterwards.

For a forecast analysis, one generates the (Asimov) dataset self-consistently from the model.
The maximum likelihood point is thus known exactly and the Fisher matrix can be calculated from eq.~\eqref{eq:fisher-hessian} or eq.~\eqref{eq:fisher-gn}.
In this way, a given estimator for the data covariance $\mathbf{\Sigma}$ -- like maximum likelihood (MLE) when profiling,
or maximum a posterior (MAP) in order to take into account the effect of priors -- directly translates to an estimator for
the model parameter covariance $\mathbf{C}$, and thus an estimate of the $1\,\sigma$ errors (with $2\,\sigma$ errors trivially given by
twice this value, as a result of the Gaussian assumption).
Here the model parameters $\boldsymbol{\theta}$ are the 6 bias and 12
contaminant parameters, plus any cosmological parameters of the $\Lambda$CDM model or extensions thereof.
To numerically calculate the Fisher matrix for the forecast, an accurate estimate of derivatives of the pipeline are needed. To do this efficiently, we employ the \texttt{ForwardDiff.jl} package and its Jacobian/Hessian
functions~\cite{Revels:2016}, and implement the complete analysis pipeline in Julia code, making use of the \texttt{Turing.jl} statistical modelling package~\cite{Fjelde:2025}.
The advantage of this approach is that the derivatives can be computed on the fly during numerical
integrations, without resorting to (slower) finite difference methods.

We will typically present our results in terms of the {\it correlation matrix} rather than the covariance matrix,
$\mathcal{C}_{ij}\equiv C_{ij}/(\sigma_i\sigma_j)$, with components that are strictly bounded between -1 and 1.
Values of $|\mathcal{C}_{ij}|>0.7$ are often referred to as strong (anti-)correlations, or parameter degeneracies,
while values between 0.4 and 0.7 describe moderate correlations.

\subsubsection{Covariance and scale cuts}\label{sec:desi-covariance}
For illustration, we adopt a covariance matrix based on DESI DR1~\cite{Karacayli:2025svi-data},
more specifically the 1D power spectrum estimation using the \emph{quadratic maximum likelihood estimator}
(QMLE) analysis of ref.~\cite{Karacayli:2025svi}.
Following their recommendation, we use the high-SNR covariance because it has less contamination.
Rather than using their cut recommendation of
$10^{-3} < k\,[\unit{\s\per\km}] < 0.5 \pi c\, \Delta\lambda_\text{DESI} / ( ( 1 + z ) \lambda_{\text{Ly}\alpha})$
with $\Delta\lambda_\text{DESI} = \qty{0.5}{\angstrom}$, however, we will  use the stronger
(and redshift independent) cut
\begin{equation}\label{eq:kcut}
  10^{-3} < k\,[\unit{\s\per\km}] < 2.8 \times 10^{-2}\,.
\end{equation}
and restrict the redshift range of our analysis to
\begin{equation}\label{eq:zcut}
  z \in [2.6, 3.6]\,.
\end{equation}
The main reason for this somewhat more restrictive choice
is that the perturbative expansion
will not be valid at small scales and low redshifts.
In addition, to mitigate increasing sensitivity to (He-)reionization at high redshift, we only consider $z\leq 3.6$.
An extension to higher redshifts is in principle possible,
but would require to go beyond the parametrisation of redshift-dependence of EFT parameters in terms of simple power-laws as assumed
in eq.~\eqref{eq:bias_PLs}. We refer to appendix~\ref{sec:compressed-parameters} for further discussion on the impact of the scale and
redshift range.

\begin{table}[tp]
  \centering
  \begin{tabular}[t]{lS[table-format=-3.4e-1]}
    \toprule
    Parameter                              & {Value} \\
    \midrule
    $A_\s$                         & 2.105e-9 \\
    $n_\s$                         & 0.9665 \\
    $\omega_\mathrm{CDM}$                  & 0.119 \\
    $\omega_\mathrm{b}$                    & 0.0244 \\
    $h$                                    & 0.6781 \\
    \hline
    $\alpha_F$                             & 0.0578 \\
    $\gamma_F$                             & 6.36 \\
    $\alpha_\beta$                         & -1.6 \\
    $\gamma_\beta$                         & -1.95 \\
    $\alpha_\mathrm{ct}[\unit{\km\per\s}]$ & -4.0 \\
    $\gamma_\mathrm{ct}$                   & -6.0 \\
    \\[0.015cm]
    \bottomrule
  \end{tabular}
  \begin{tabular}[t]{lS[table-format=1.4]}
    \toprule
    Parameter                        & {Value} \\
    \midrule
    $f_\text{SiIII}$                 & 0.017 \\
    $f_\text{SiII}$                  & 0.015 \\
    $f_\text{SiII-SiII}$             & 1.9 \\
    $r_\text{SiIIa}$                 & 2.1 \\
    $r_\text{SiII-SiIII}$            & 6.2 \\
    $k_\text{SiIII}$                 & 0.0075 \\
    $k_\text{SiII}$                  & 0.0069 \\
    $k_\text{SiII-SiII}$             & 0.0078 \\
    $f^\mathrm{HCD}_\text{LLS}$      & 0.23 \\
    $f^\mathrm{HCD}_\text{subDLA}$   & 0.0016 \\
    $f^\mathrm{HCD}_\text{smallDLA}$ & 0.0050 \\
    $f^\mathrm{HCD}_\text{largeDLA}$ & 0.0094 \\
    \bottomrule
  \end{tabular}
  \caption{Parameters used to create the Asimov mock datasets. The cosmological parameters are based on the best-fit values of the
  Planck analysis~\cite{Planck:2018vyg}, while the parameter values for the contaminants
are taken from the DESI analysis for $\Lambda$CDM~\cite{Chaves-Montero:2026hqd}. The EFT parameters are chosen
based on the fit to the Sherwood simulation~\cite{Bolton:2016bfs}.
}
  \label{tab:mock-parameters}
\end{table}

\subsubsection{Mock data}
\label{sec:mock}

\begin{figure}[t]
  \centering
  \includegraphics{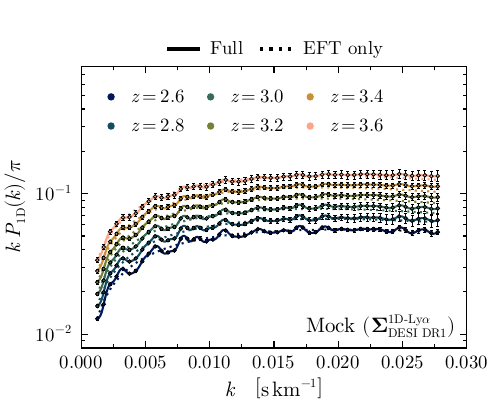}
  \caption{The mock dataset generated using the nuisance parameters in table~\ref{tab:mock-parameters} and the 
  fiducial cosmology. For illustration purposes, a fit without the inclusion of the contaminants is shown as well as the full 
  model from which the mock data points are taken. The error bars correspond to the diagonal elements of the DESI DR1 covariance, which we adopt in the bulk of this work.
  }
  \label{fig:mock-ps1d}
\end{figure}

For our analysis we create self-consistent (Asimov) mock datasets, based on the  model introduced so far,
with parameters as stated in table~\ref{tab:mock-parameters}. The standard $\Lambda$CDM cosmological parameters are chosen
according to
Planck~\cite{Planck:2018vyg}, and the astrophysical contaminants match the ones used in figure~\ref{fig:contaminants}.
These track the findings of~\cite{Chaves-Montero:2026hqd} by linearly interpolating the values of the contaminant parameters in log-space
between their redshift anchors at $z = 2.2$ and $z=4.2$ to the middle of our redshift range, while the EFT parameters
fit the Sherwood simulation~\cite[cf.~our~figure~\ref{fig:ps1d-sherwood}]{Bolton:2016bfs}.
We generate data points at the same $(k,z)$ values as the DESI DR1 data, such that we can directly use their covariance matrix as
described in section~\ref{sec:desi-covariance}.
We illustrate this dataset in figure~\ref{fig:mock-ps1d}, with error bars representing the $1\,\sigma$ errors from the DESI
covariance matrix  and solid lines indicating the full model. For reference,
we also show (with dotted lines) a fit of a model through these data points where all the astrophysical contaminants
(right column of table~\ref{tab:mock-parameters}) are set to zero -- which should be compared to the flux power spectrum
found in simulations that do not track these contaminants, cf.~figure~\ref{fig:ps1d-sherwood}.

\subsubsection{Prior choices}
\label{sec:analysis-benchmarks}

In our forecasts, we will generally refer to three scenarios that we consider, and which we define in terms of the prior distributions
stated in table~\ref{tab:priors}:
\begin{enumerate}
	\item \textbf{Conservative}: This scenario describes a largely uninformed prior. Thus, no prior knowledge on the values of the EFT 
	parameters nor the contaminants is assumed. For numerical stability, a wide Gaussian prior for the weakly constrained HCDs is 
	included.
	\item \textbf{Moderate}: This scenario can be understood as a proxy for simulation-based priors on the EFT parameters, while 
	assuming no prior information on any of the contaminants. Specifically, we consider a \qty{25}{\percent} relative Gaussian prior on the 
	EFT parameters.
  \item \textbf{Aggressive}: This scenario combines the moderate scenario with an optimistic outlook on the potential 
	control of contaminants. In practice, we focus on the HCD contamination, which is most degenerate with the new 
	physics that we are interested in here. For concreteness, we assume a Gaussian prior on the parameters 
	$f_i^\text{HCD}$ with a width that matches the range compatible with the DESI DR1 data analysis of 
	ref.~\cite{Chaves-Montero:2026hqd}. This means that the prior choice is compatible with a realistic level of 
	contamination. Nevertheless, realizing such a theoretical prior motivates dedicated studies towards improving HCD 
	mitigation techniques in Lyman-$\alpha$ data reduction pipelines, and quantifying the strength of residual 
	contamination based on mock data.
 \end{enumerate}

For the $\Lambda$CDM parameters we assume priors according to Planck 2018 CMB data~\cite{Planck:2018vyg}. In practice and for simplicity,
we fix these parameters to the values from Planck 2018, since we are primarily interested in the sensitivity to modifications of the power
spectrum on scales that are smaller than those probed by the CMB.
An exception to this are the parameters $A_\s$ and $n_\s$ when considering the extended model with running spectral index, for
which we apply Planck priors along with the running parameters $\alpha_\s$ and $\beta_\s$, since this set of parameters
jointly determines the relative change of the power spectrum on small versus large scales.
The prior is obtained from the parameter covariance, provided by the Planck collaboration from the full MCMC chains, by selecting the
submatrix that belongs to the 4 parameters of interest.\footnote{%
We use the \texttt{base\_nrun\_nrunrun\_plikHM\_TTTEEE\_lowl\_lowE} covariance~\cite{Planck:2018vyg}.
}
As explained before, this approximately corresponds to marginalizing over the nuisance and other cosmological parameters.
This marginalized covariance is then inverted and added to the Fisher matrix, in line with the procedure detailed in
eq.~\eqref{eq:fisher-with-prior}, to obtain the posterior Fisher matrix for the cosmological parameters.

\begin{table}
  \centering
	\begin{tabular}{@{}l|ccccc@{}}
	  \toprule
		 & $\alpha_i$ & $\gamma_i$ & $\ln f^\mathrm{HCD}_i$ \\
		\midrule
		Conservative & --- & --- & $\mathcal{N}\!\left(\ln \hat{f}^\mathrm{HCD}_i, -0.03 - \ln \hat{f}^\mathrm{HCD}_i\right)$ \\
		Moderate & $\mathcal{N}\!\left(\hat{\alpha}_i, 0.25\, \hat{\alpha}_i\right)$ & $\mathcal{N}\!\left(\hat{\gamma}_i, 0.25\, \hat{\gamma}_i\right)$ & $\mathcal{N}\!\left(\ln \hat{f}^\mathrm{HCD}_i, -0.03 - \ln \hat{f}^\mathrm{HCD}_i\right)$ \\
		Aggressive & $\mathcal{N}\!\left(\hat{\alpha}_i, 0.25\, \hat{\alpha}_i\right)$ & $\mathcal{N}\!\left(\hat{\gamma}_i, 0.25\, \hat{\gamma}_i\right)$ & $\mathcal{N}\!\left(\ln \hat{f}^\mathrm{HCD}_i, \sigma^\mathrm{HCD}_{i,\mathrm{CM26}}\right)$ \\
		\bottomrule
	\end{tabular}
	\caption{Summary of prior benchmark choices used in our analysis, as discussed in section~\ref{sec:analysis-benchmarks}.
	The priors are given as Gaussian distributions $\mathcal{N}(\mu, \sigma)$ with mean $\mu$ and width $\sigma$. A hat corresponds to
	the true value (cf.~table~\ref{tab:mock-parameters}) of a certain parameter. For the HCDs in the aggressive scenario, $\sigma^\mathrm{HCD}_{i,\mathrm{CM26}}$ refers to the standard deviation as reported in ref.~\cite{Chaves-Montero:2026hqd}.}
	\label{tab:priors}
\end{table}

\subsubsection{Full-shape versus compressed analysis methods}
\label{sec:fullvscompressed}

Throughout this work, we employ by default a full-shape analysis, i.e.~we compute the 1D flux power spectrum within the EFT
approach for each set of parameters required in the analysis chain.

For comparison, we also consider an approach based on first compressing the 1D Lyman-$\alpha$ flux power spectrum data into a small set
of effective parameters, and then using the compressed likelihood for deriving constraints on model parameters. Specifically, we consider the
amplitude $\Delta_\star^2$ and slope $n_\star$ of the linear matter power spectrum at a scale $k_\star=\qty{0.009}{\s\per\km}$ and redshift $z_\star=3$,
following refs.~\cite{Pedersen:2022anu, Chaves-Montero:2026hqd} (see appendix~\ref{sec:compressed-parameters} for details). To allow
for a
comparison on equal footing, we employ identical prior choices as well as scale and redshift range for the full-shape versus compressed
analyses, and use the same EFT model in both cases. We caution that the applicability of a compression approach has been validated
in ref.~\cite{Pedersen:2022anu} only for models with rather mild scale-dependence relative to $\Lambda$CDM, and thus do not recommend using
the compressed analysis for the extended DM models considered in this work. Nevertheless, in our forecast, we present the
result that would be obtained when naively using a compressed approach in order to contrast them to the full-shape results, which are the
main focus of this work.

\section{Results}
\label{sec:results}

We now apply the full-shape EFT analysis pipeline to mock 1D Lyman-$\alpha$ flux power spectrum data using the DESI DR1 covariance
within a scale and redshift range adapted to the EFT approach, employing the setup described in detail in the previous sections. In doing so,
we put particular emphasis on how uncertainties related to astrophysical contaminants and
effective structure formation parameters fundamentally limit  how well the underlying model parameters can be reconstructed.
We first study a model with a running primordial power spectrum (section~\ref{sec:results-running}),
also for validation purposes,
and then turn to models with a
DM-induced suppression in the linear input matter power spectrum (section~\ref{sec:results-suppression}),
which is the main focus of this work.

\subsection{Running spectral index of the primordial power spectrum}\label{sec:results-running}

\begin{figure}
  \centering
 	\includegraphics{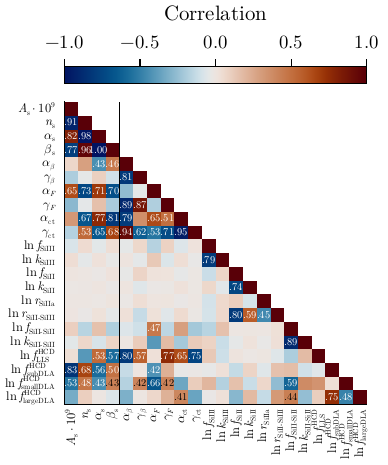}~~
  \includegraphics{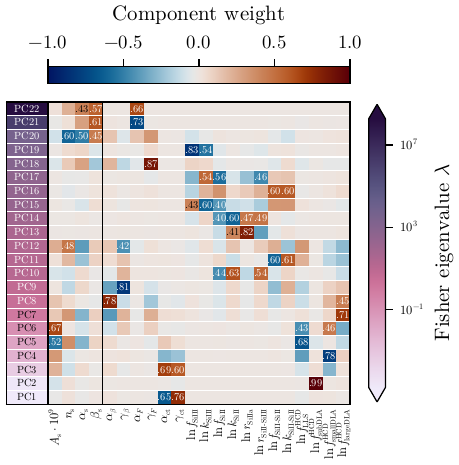}
	\caption{Correlation matrix $\mathcal{C}$ (left) and principal component decomposition of the Fisher matrix (right) for $\Lambda$CDM+$\alpha_\s+\beta_\s$, for the four  
	cosmological parameters $\{A_\s,n_\s,\alpha_\s,\beta_\s\}$ -- shown to the left of the vertical line -- and 18 nuisance parameters.
	Twelve of those describe astrophysical
  contaminants, see section~\ref{sec:model_summary}, and six parameters encode the effective theory of structure formation,
  cf.~eq.~\eqref{eq:EFT_summary}. For better readability only
  \mbox{(anti-)}correlations that are at least moderate, with values above \num{0.4} or below \num{-0.4}, are explicitly stated and the sign can be inferred from the colorscale.
  The correlation- and PCA  matrices are computed based on the full-shape EFT model and mock data set described in section~\ref{sec:mock} and the DESI DR1 covariance of the
  1D Lyman-$\alpha$ flux power spectrum with scale cuts given in section~\ref{sec:desi-covariance}. In the right panel a small $\lambda$ corresponds to a weak constraint,
  and the list is sorted from most to least constrained direction. Note that no Planck prior is included
  here, which would tightly constrain $A_\s$ and $n_\s$. 
  }
	\label{fig:corr-pca-running-of-running}
\end{figure}

We consider a $\Lambda$CDM model supplemented with running ($\alpha_\s$) and running-of-running ($\beta_\s$) of the primordial power
spectrum, cf.~eq.~\eqref{eq:running_def}. As discussed in section~\ref{sec:forecast}, we vary apart from the four cosmological
parameters $\{A_\s,n_\s,\alpha_\s,\beta_\s\}$,
twelve parameters accounting for metal-line and HCD contaminants, as well as six EFT parameters. To obtain a first impression of their
interplay, we show a correlation matrix obtained from the Fisher matrix evaluated for our mock data set in the left panel
figure~\ref{fig:corr-pca-running-of-running}. To expose  parameter correlations within Lyman-$\alpha$ data alone, we momentarily exclude
the Planck prior, noting that the latter has the main effect of tightly constraining $A_\s$ and $n_\s$.  In absence of CMB information, these
two parameters are, as expected, highly correlated with the overall flux bias parameter $\alpha_F$, as well as with the relatively feature-less
HCD contaminants. The parameters $\alpha_\s$ and $\beta_\s$ characterizing the running of the primordial spectrum are also somewhat
correlated with HCD contaminants, as well as with EFT parameters affecting the shape of the 1D flux power spectrum, in particular the
counterterm parameters $\alpha_\text{ct}$ and $\gamma_\text{ct}$ as well as $\alpha_\beta$ capturing the velocity relative to the density
bias.
Metal line parameters are typically rather
uncorrelated with cosmological, EFT and HCD parameters, as expected due to the characteristic oscillation pattern of metal contaminants.
We however observe a strong correlation among EFT and HCD parameters, as may also be expected due to their similar impact on the 1D
flux power spectrum, with typically a rather smooth scale-dependence. This implies that, even when imposing prior information on EFT
parameters from hydrodynamical simulations, HCD contaminants provide a relevant remaining source of uncertainty.
In the right panel of figure~\ref{fig:corr-pca-running-of-running}, we also include a principal component analysis (PCA) of the Fisher matrix.
In this analysis, an Eigen-decomposition is performed, such that
the least constrained direction in the parameter vector space corresponds to the 
smallest Eigenvalue, and the most constrained to the largest.
The Eigenvectors now provide the information of the fractional importance of each parameter for a given direction.
Note that the decomposition is performed for the raw Fisher matrix, and it is hence 
not straightforward to compare directions that mix quantities
that have different units/sizes.
Nevertheless, we can see that the least constrained directions involve the EFT counterterms as well as the HCD contamination amplitudes.
From the perspective of the cosmological parameters, the amplitude of the primordial power spectrum is not well-constrained by 
Lyman-$\alpha$ data alone, which is expected since it is highly degenerate with the overall flux amplitude.
Meanwhile, the running and running-of-running parameters are mostly contributing to directions that can be constrained with this kind of data.

\begin{figure}[t]
  \centering
  \includegraphics{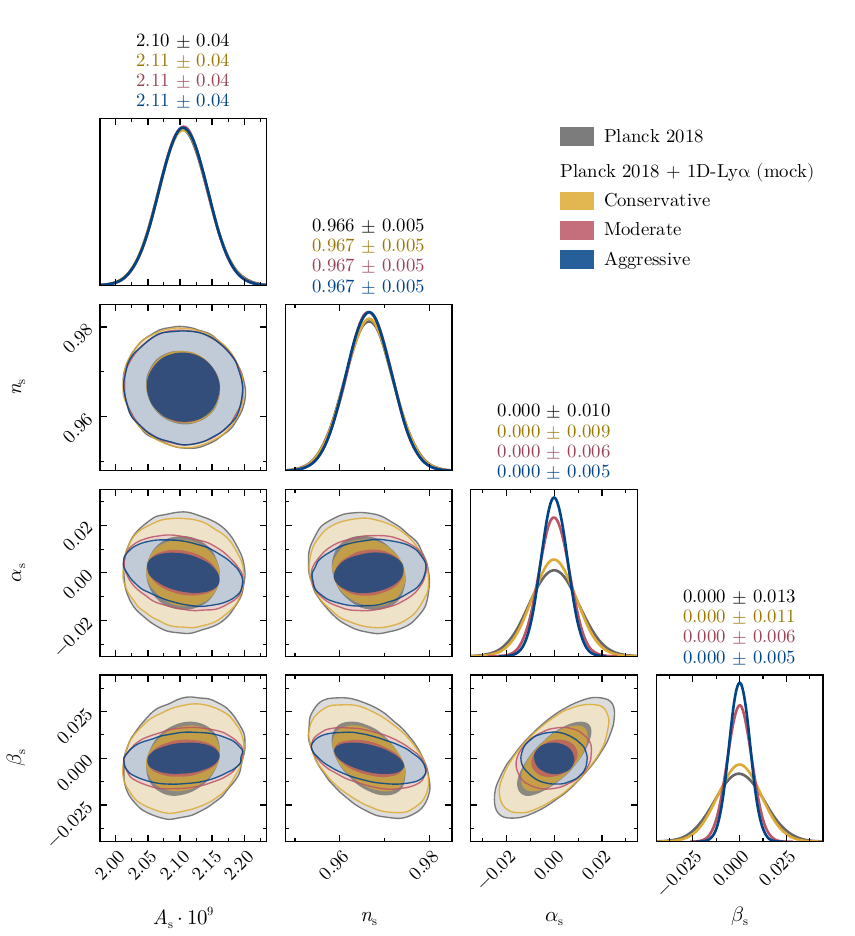}
  \caption{Fisher forecast for $\{A_\s,n_\s,\alpha_\s,\beta_\s\}$ within the $\Lambda$CDM+$\alpha_\s+\beta_\s$ model for a combination of 1D
  Lyman-$\alpha$ flux power spectrum mock data with DESI DR1 covariance and Planck 2018 TT+TE+EE CMB anisotropy measurements.
  We take into account 12+6 nuisance parameters for astrophysical contaminants and EFT parameters, respectively, and show results for the
  three forecast scenarios defined in section~\ref{sec:analysis-benchmarks}. Shown are the $1\,\sigma$ ($\sim\qty{68}{\percent}$; dark shaded) and $2\,\sigma$ ($\sim\qty{95}{\percent}$; light-shaded, outlined) credible regions of the 2D posterior distribution.
  }
  \label{fig:running_prior_dependence}
\end{figure}

This expectation is confirmed in the forecast for cosmological parameters shown in figure~\ref{fig:running_prior_dependence}, where we
compare the three scenarios of prior choices introduced in section~\ref{sec:analysis-benchmarks}.
Unlike in figure~\ref{fig:corr-pca-running-of-running}, we now include the Planck prior, such that $A_\s$
and $n_\s$ are effectively constrained by CMB information only.  On the other hand, our EFT-based forecast clearly shows that
1D Lyman-$\alpha$ data can add additional information on $\alpha_\s$ and $\beta_\s$,
in line with the findings of the emulator analysis of DESI DR1 data in ref.~\cite{Chaves-Montero:2026hqd}.
For the ``conservative'' setup without priors on astrophysical and EFT parameters, the
improvement in the projected error  of $\alpha_\s$ and $\beta_\s$ (relative to Planck 2018) amounts to about 
{\qty{10}{\percent} and \qty{15}{\percent}, respectively}.
Adding prior information on
EFT parameters as in the ``moderate'' scenario further improves the constraint by about \qty{40}{\percent},
while another improvement by about \qty{10}{\percent} would be
obtained with the ``aggressive'' scenario where HCD priors are imposed as well. We note that the projected $1\,\sigma$ uncertainty on
$\alpha_\s$ and $\beta_\s$ of about $0.005$ (for the moderate and aggressive scenario)
agrees well with the result obtained from actual DESI DR1 data in
ref.~\cite{Chaves-Montero:2026hqd}. For less strict prior choices, the EFT analysis yields somewhat looser constraints within our forecast
setup. For the ``moderate'' scenario this may partially be attributed to the more restricted scale and redshift range adopted here (see also
appendix~\ref{sec:compressed-parameters}), while the ``conservative'' setup allows for considerable freedom in the EFT parameters,
corresponding to constraints that are completely agnostic to astrophysical properties of the intergalactic medium.  

We note that a running and running-of-running at the level $\alpha_\s\sim\beta_\s\approx 0.03$ has been found to be 
preferred over $\Lambda$CDM at the $2\text{~--~}3\,\sigma$ level in a combination of ACT DR6 and Planck CMB data 
together with DESI DR2 BAO measurements, within extended models featuring also an extra radiation 
component~\cite{Garny:2026gcs}. The same scenario allows in addition for a significant reduction of the tension with 
SH0ES~\cite{Riess:2021jrx}. 
Notably, our forecast indicates that $\alpha_\s\sim\beta_\s\approx 0.03$ could already be tested with current 
DESI DR1 Lyman-$\alpha$ data. Nevertheless, on the scales probed by the Lyman-$\alpha$ forest, this would likely 
require to go beyond the parametrisation in terms of $\alpha_\s$ and $\beta_\s$ to account for the scale-dependent 
primordial spectrum generated by the multi-stage inflationary setup considered in ref.~\cite{Garny:2026gcs}.

While all our baseline results adopt a full-shape EFT approach, we also evaluated in appendix~\ref{sec:compressed-parameters}
the impact of alternatively using a compressed likelihood
based only on the amplitude and slope of the linear power spectrum. Following the strategy
described in section~\ref{sec:fullvscompressed} to allow for a comparison of full-shape versus compressed approaches on an equal footing,
we find that the use of the compressed likelihood leads to
a \qtyrange{15}{30}{\percent} loss in constraining power on $\alpha_\s$ and $\beta_\s$, when using the ordinary compression method.
Importantly, we show that for our pipeline using the ``moderate'' scenario the 2-parameter compression works well
for a model without a running-of-running, as also shown in ref.~\cite{Pedersen:2022anu},
while for the model with $\beta_\s$ one has to extend the compression method to additionally include the curvature $\alpha_\star$, cf.~eq.~\eqref{eq:compressed_params}.
As we will see, also for the non-cold DM models under consideration in this work the compression has limitations and needs to be applied
carefully.

\subsection{Non-cold DM}\label{sec:results-suppression}

We now turn to the main focus of this work, namely the potential sensitivity of 1D Lyman-$\alpha$ forest flux power spectrum measurements
to the kind of step-like suppression of the linear matter power spectrum that occurs in many non-cold DM scenarios.  We recall that we
consider an idealised setup assuming no change in the cosmological background evolution relative to $\Lambda$CDM and a mechanism
responsible for generating the power suppression that operates before the epoch in which non-linear evolution starts to become relevant.

We follow the `$\alpha\beta\gamma\delta$' parametrisation of power suppression reviewed in section~\ref{sec:models-suppression}, for
which $\alpha$ sets the scale and $1-\delta$ the amount of step-like power suppression.
To begin with, we fix the shape parameters $\beta$ and  $\gamma$ to their approximate WDM-like values stated in
eq.~\eqref{eq:abgd-wdm-values}. 
For some given value of the suppression scale
\begin{equation}
  k_\text{step}\equiv \alpha^{-1}
\end{equation}
we then ask how well DESI DR1-like 1D Lyman-$\alpha$ mock data can  constrain the step-size $1-\delta$, assuming the true model is
given by $\Lambda$CDM.
We consider $k_\text{step}$ between scales of order \qtyrange{0.1}{10}{\h\per\mega\parsec}, corresponding to the $k$-range of the $P_\mathrm{1D}$ mock data
we are using.
We note that a step-like feature at the lower values of this range would start to overlap with scales probed by CMB as well as
galaxy clustering data, eventually requiring a dedicated model-specific combined analysis that is beyond the scope of this work.
Let us emphasise that we only consider the scale cuts discussed in
section~\ref{sec:desi-covariance} to ensure the validity of
the EFT model. For large values of $k_\text{step}$, our analysis is therefore
sensitive to the power suppression only via its onset on perturbative scales. We thus expect the
sensitivity to strongly degrade when increasing $k_\text{step}$ beyond the considered $k$-range of $P_\mathrm{1D}$ data,
roughly $k\gtrsim \qty{3}{\h\per\mega\parsec}$.

We employ a profile likelihood method, minimizing $\chi^2(\delta)=\text{min}_{\theta_i}\chi^2(\theta_i,\delta)$ with respect to the
astrophysical and EFT parameters\footnote{We use either the \texttt{LBFGS} or the \texttt{NewtonTrustRegion} algorithm implemented in the
\texttt{Optim.jl} package~\cite{Mogensen:2018} depending on the performance for a given scenario.}
\bea
\theta_i&\in& \{\alpha_F, \gamma_F, \alpha_\beta, \gamma_\beta, \alpha_\mathrm{ct}, \gamma_\mathrm{ct}, \nn\\
&& f_\text{SiIII}, f_\text{SiII}, f_\text{SiII-SiII}, r_\text{SiIIa}, r_\text{SiII-SiIII}, k_\text{SiIII}, k_\text{SiII}, k_\text{SiII-SiII}, \nn\\
&& f^\mathrm{HCD}_\text{LLS}, f^\mathrm{HCD}_\text{subDLA}, f^\mathrm{HCD}_\text{smallDLA}, f^\mathrm{HCD}_\text{largeDLA}\}\,.
\eea
We then derive a \qty{95}{\percent} confidence limit from the Asimov mock data by requiring $\Delta\chi^2=\chi^2(\delta)-\chi^2(1)<2.71$ in
accordance with the one-sided $\chi^2$ distribution.
The exclusion boundary is found by performing using a root-finding algorithm -- in this case the \texttt{A42} algorithm implemented in \texttt{Roots.jl}~\cite{Verzani:2020} --
on the inequality stated above.
As discussed previously, we assume for simplicity that $\Lambda$CDM parameters are kept fixed. While it would be interesting to relax this 
assumption in the future, we use it as a simple proxy for combining 1D Lyman-$\alpha$ with CMB data, having in mind that 
the latter highly constrain $\Lambda$CDM parameters from scales corresponding to $k\ll k_\text{step}$,
while the former probe the power suppression on scales $k\sim {\cal O}(k_\text{step})$.

\subsubsection{Dependence on prior information}\label{sec:results-suppression-prior}

\begin{figure}[t]
  \centering
  \includegraphics{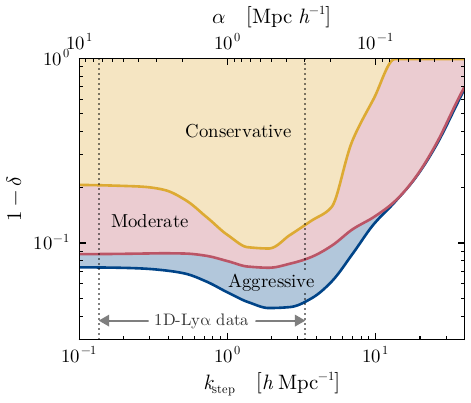}
  \caption{Forecast for \qty{95}{\percent} C.L. constraints on the size $1-\delta$ of a step-like suppression of the linear matter power spectrum at
  scales $k_\text{step}\equiv \alpha^{-1}$  from 1D Lyman-$\alpha$ flux power spectrum data with measurement uncertainties according to
  the DESI DR1 covariance.
  The assumed shape of the power spectrum is given by the `$\alpha\beta\gamma\delta$' parametrisation,
  cf.~eq.~\eqref{eq:abcd}, with $\beta=2.24$ and
  $\gamma=-4.46$ fixed to their WDM values.
  We compare the ``conservative'', ``moderate'' (priors on EFT parameters) and ``aggressive'' (priors on EFT and
  contaminant parameters) settings for the full-shape EFT pipeline described in section~\ref{sec:analysis-benchmarks}.
  The gray arrow indicates the $k$-range of 1D power spectrum
  data included in the EFT analysis. 
  \label{fig:suppression_prior_dependence}
  }
\end{figure}

In figure~\ref{fig:suppression_prior_dependence}, we compare the forecasted sensitivity for the
different 
scenarios defined in section~\ref{sec:analysis-benchmarks}. As expected, the highest sensitivity is achieved for suppression
scales $k_\text{step}$ well within the employed $k$-range of $P_\mathrm{1D}$ data. For example, for
$k_\text{step}=\qty{2}{\h\per\mega\parsec}$, we find a \qty{95}{\percent} C.L. sensitivity of $1-\delta< \qty{9}{\percent}$ for the ``conservative'' setup, improving to \qty7{\percent} for
``moderate'' and to \qtyrange{4}{5}{\percent} for ``aggressive'' prior assumptions.

As also anticipated, the sensitivity strongly degrades when $k_\text{step}$ is chosen beyond the maximal $k$-values included in the data
vector. For the ``conservative'' setting this degradation is significantly more pronounced as compared to the ``moderate'' and ``aggressive''
scenarios. Indeed, when increasing $k_\text{step}$ beyond $\sim \qty5{\h\per\mega\parsec}$ the sought-for power suppression
occurs (partially) on scales that are integrated out within the EFT approach. The impact of the step-size parameter $\delta$ thus becomes
increasingly degenerate with the EFT parameters accounting for astrophysical uncertainties related to pressure smoothing of the
intergalactic medium on UV scales. Therefore, when assuming prior knowledge on the latter, i.e.~adopting priors on EFT parameters such
as within the ``moderate'' setup, the sensitivity to linear power suppression 
can be greatly enhanced for
$k_\text{step}\gtrsim 5\,h/$Mpc. On the other hand, the difference between ``moderate'' and ``aggressive'' priors is only rather mild in that
limit. Thus, HCD and metal line contaminants are not a limiting factor for $k_\text{step}\gtrsim \qty5{\h\per\mega\parsec}$. This may be attributed to their
$k$-dependence that mostly affects larger scales within the $k$-range of the measured flux power spectrum,
as opposed to the small-scale effects on the clustering of the intergalactic medium captured by the EFT parameters.

In the opposite limit of large scales, for $k_\text{step}\lesssim \qty{0.3}{\h\per\mega\parsec}$,
the sensitivity reaches a plateau value within our analysis setup. This occurs
because in this limit the suppression in the linear power spectrum affects all scales probed by the
1D Lyman-$\alpha$ data roughly equally, somewhat similar to the case of massive neutrinos~\cite{Pedersen:2019ieb}.\footnote{%
There are however notable differences: first, we assume no change in background cosmology; second, we assume the power suppression is
imprinted already at high redshift and DM behaves as cold DM once non-linear evolution sets in.
}
The main effect of $\delta$ thus becomes a rescaling of the overall amplitude of the power spectrum, leading to a degeneracy with EFT
parameters, in particular the flux bias parameter $\alpha_F$, even when assuming the primordial amplitude $A_\s$ to be fixed (e.g. by CMB
information). This degeneracy is broken by non-linear corrections, since a rescaling of the linear input power spectrum affects the linear and
one-loop contributions to the flux power spectrum differently, leading to a scale-dependence in the impact on $P_\mathrm{1D}$ when varying
$\delta$, while $\alpha_F$ corresponds to an overall rescaling of the flux power spectrum. This somewhat schematic picture needs to be
refined in practice, since additional EFT parameters can also absorb scale-dependent changes of $P_\mathrm{1D}$.
However, it provides a zeroth-order explanation of the degradation of the sensitivity to power suppression on scales
$k_\text{step}\lesssim \qty{0.3}{\h\per\mega\parsec}$, as well as the large difference between ``conservative'' and ``moderate'' settings.
Prior information on EFT parameters is thus instrumental to disentangle flux bias from beyond-$\Lambda$CDM power suppression also at the largest
scales probed by Lyman-$\alpha$. This finding parallels the interplay of prior knowledge on $\alpha_F$ and sensitivity to neutrino masses
observed in ref.~\cite{Garny:2020rom}.
Interestingly, the difference between ``moderate'' and ``aggressive'' becomes rather mild also for small $k_\text{step}$, as in this limit 
the shape-dependence of the HCD contaminants, cf. eqs.~\eqref{eq:HCD1} and \eqref{eq:HCD2}, can no longer 
match the uniform-in-$k$ suppression of the power spectrum.
We recall that for very low values of $k_\text{step}\lesssim \qty{0.1}{\h\per\mega\parsec}$, we expect other probes to become increasingly sensitive,
such that this regime is not of primary interest here.

Overall, we find that astrophysical uncertainties due to the intergalactic medium, back-reaction from small-scale non-linear
evolution (both of which effects are encapsulated by the EFT parameters)
as well as contaminants from high-column density systems and metal lines affect the sensitivity to a step-like suppression in the linear matter
power spectrum differently, depending on the scale where it occurs:
\begin{itemize}
\item If power suppression occurs either on scales $k_\text{step}\lesssim \qty{0.5}{\h\per\mega\parsec}$ or $k_\text{step}\gtrsim \qty5{\h\per\mega\parsec}$,
somewhat at the margin of the $k$-range probed by the 1D Lyman-$\alpha$ forest, prior information on EFT parameters is instrumental
to improve the sensitivity to a step-like suppression in the linear matter power spectrum  (cf.~``moderate'' vs.~``conservative'' in
figure~\ref{fig:suppression_prior_dependence}).  This provides motivation
to investigate simulation-based priors for beyond-$\Lambda$CDM models
featuring power suppression on those  scales (see, e.g., refs.~\cite{deBelsunce:2025bqc,Karacayli:2026wtw}).
\item For $\qty{0.5}{\h\per\mega\parsec} \lesssim k_\text{step} \lesssim \qty{5}{\h\per\mega\parsec}$, on the other hand, the impact of priors on EFT parameters is less
pronounced. The reason is that the step-like suppression can, to a certain degree, be disentangled  from the impact of
UV effects such as pressure smoothing.
Within this `sweet-spot' regime, the control over HCD contaminants plays a more important role for enhancing the sensitivity
(cf.~``aggressive'' vs.~``moderate''
in figure~\ref{fig:suppression_prior_dependence}), since their impact imprints features within the same scale range as that from step-like
power suppression in that case. The potential to improve sensitivity in this range thus motivates studies of how
to further optimize HCD mitigation strategies.
\end{itemize}

\begin{figure}[t]
  \centering
  \includegraphics{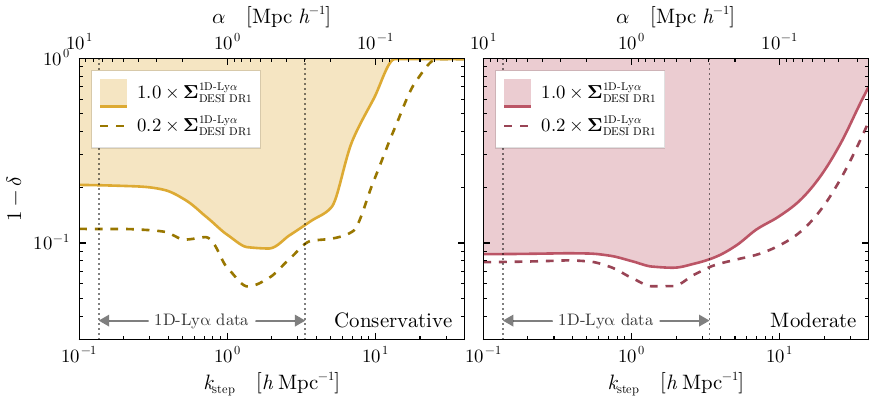}
  \caption{Optimistic forecast for how much the constraint on $1 - \delta$ can be improved
  (for fixed $\beta=2.24$, $\gamma=-4.46$), using a rescaled covariance  as a proxy for the 5-year survey.
  We show the ``conservative'' scenario in the left panel and the ``moderate'' in the right panel, i.e.~the shaded 
  areas are identical to those of the respective colors in figure~\ref{fig:suppression_prior_dependence}.}
  \label{fig:suppression-forecast}
\end{figure}

It is also interesting to ask how much the situation would improve with the full 5-year DESI data set.
To roughly estimate the theoretical constraining power in this case, 
we consider a covariance matrix that is rescaled by a factor of five w.r.t.~our fiducial choice 
matching the DESI DR1 covariance.
We stress that this is an 
optimistic estimate, assuming that statistical and systematic errors both shrink in the same manner.
In figure~\ref{fig:suppression-forecast}, we show the resulting forecasted exclusion bounds of our reference 
(WDM-like) suppression model for the ``conservative'' (left panel) and ``moderate'' (right panel) scenario.
 The left panel indicates that, under these assumptions, the 
constraints in the ``conservative'' scenario can be improved by up to \qty{50}{\percent} in the future. 
Meanwhile, as can be seen in the right panel, the improvement is less pronounced in the ``moderate'' scenario.  
Achieving a similar level of relative improvement as in the ``conservative'' case would 
require a corresponding reduction of the prior knowledge of EFT parameters. 

\subsubsection{Dependence on shape of power suppression}\label{sec:results-suppression-shape}

\begin{figure}[t]
  \centering
  \includegraphics{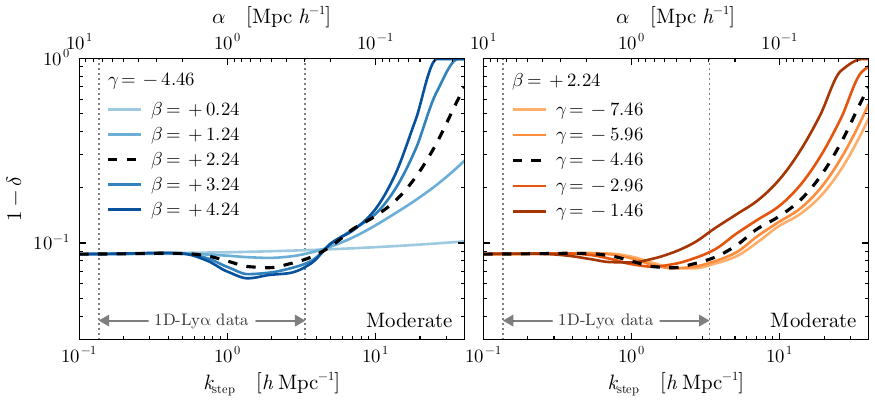}
  \caption{Dependence of the sensitivity of DESI DR1-like 1D Lyman-$\alpha$ data on the `shape' of a step-like feature in the linear matter
  power spectrum, as parametrised by $\{\beta,\gamma\}$ within the `$\alpha\beta\gamma\delta$' model. We show forecasted
  \qty{95}{\percent} C.L. constraints on the step-size $1-\delta$ versus $k_\text{step}=\alpha^{-1}$ for five different choices per $\beta$ and $\gamma$
  centered around their fiducial WDM-like values used in the rest of our analysis. 
  Here we adopt ``moderate'' prior settings in all cases for definiteness. The dashed black line for the middle of the parameter range considered is
  thus identical to the red line in figure~\ref{fig:suppression_prior_dependence}. See figure~\ref{fig:example-ps-suppression} for how the linear power spectrum is affected by varying $\{\beta,\gamma\}$ in the same way.
  }
  \label{fig:suppression_shape_dependence}
\end{figure}

The full-shape EFT approach employed in this work allows us to investigate in how for the sensitivity of the 1D Lyman-$\alpha$ forest power
spectrum to a step-like feature in the linear matter power spectrum depends on the `shape' of the step. Within the
`$\alpha\beta\gamma\delta$' model adopted here (see section~\ref{sec:models-suppression}) this is captured by the parameters $\beta$ and
$\gamma$.

In figure~\ref{fig:suppression_shape_dependence}, we show how the sensitivity to a step-feature depends on those shape parameters.
We specifically consider wide ranges of possible values for the parameters $\{\beta,\gamma\}$, and study the influence of each of them individually 
by repeating the analysis from the previous section, while keeping the other one fixed to their WDM-like reference used previously.
In the left panel, $\beta$ is varied for fixed $\gamma$, while, in the right panel, $\beta$ is fixed and $\gamma$ is varied.
For definiteness, we focus on the ``moderate'' setup, but checked that the results are qualitatively similar for the other scenarios.
We find that the extent to which the shape of the step-like power suppression impacts the sensitivity to the step-size $1-\delta$ 
strongly depends on the scale $k_\text{step}=\alpha^{-1}$ on which the step occurs:
\begin{itemize}
\item For $k_\text{step}\lesssim \qty{0.5}{\h\per\mega\parsec}$ the precise shape of the step plays only a very minor role. This is consistent with the
interpretation that a step on those scales affects the 1D Lyman-$\alpha$ power spectrum mainly via the overall power suppression quantified
exclusively by $\delta$ on scales $k\gg k_\text{step}$.
\item For $\qty{0.5}{\h\per\mega\parsec} \lesssim k_\text{step}\lesssim \qty{5.0}{\h\per\mega\parsec}$ we find a mild shape-dependence, 
with differences in the projected sensitivity on $1-\delta$ of about $\qtyrange15{\percent}$ depending on the choice of $\beta$ and $\gamma$.
Generally speaking, the constraints become stronger the steeper the transition is, which corresponds to larger absolute values of $\{\beta,\gamma\}$ -- 
see also the effect of these parameters on the \emph{transfer function} in figure~\ref{fig:example-ps-suppression}. 
This variation is comparable to uncertainties from prior choices within the EFT and contaminant models for a step within that scale range.
The shape thus only plays a secondary role and would mostly become  relevant when optimizing sensitivity via dedicated simulation-based prior information.
\item For $k_\text{step}\gtrsim \qty{5.0}{\h\per\mega\parsec}$ the shape of the step has a major impact on the sensitivity. This is because it occurs on scales that
are smaller than those directly probed by DESI-like 1D Lyman-$\alpha$ data (with scale-cuts appropriate for an EFT treatment). Thus, the
precise shape at the `onset' of power suppression for $k\ll k_\text{step}$ plays an important role, translating into a sizeable dependence on
the shape parameters $\{\beta,\gamma\}$.
\end{itemize}

\subsubsection{Full-shape versus compressed likelihood analysis}\label{sec:suppression-compressed-analysis}

\begin{figure}[t]
  \centering
  \includegraphics{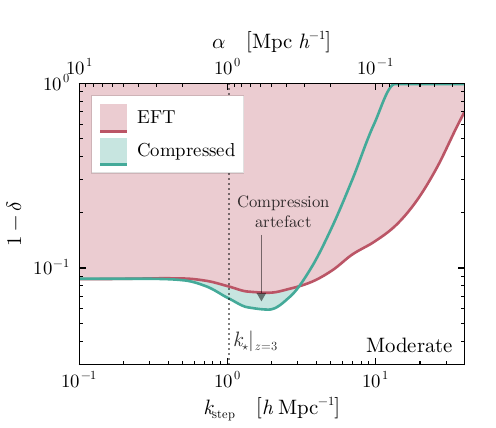}
  \caption{Comparison of the projected sensitivity of 1D Lyman-$\alpha$ power spectrum data on a step-like power 
  suppression of the linear matter power spectrum, obtained via the full-shape EFT pipeline employed in this work 
  (red) versus a compressed analysis (teal) based on the amplitude $\Delta_\star^2$ and slope $n_\star$ of the 
  linear power spectrum at a fiducial scale $k_\star=\qty{1}{\h\per\mega\parsec}$ and redshift $z_\star=3$.
  $\beta$ and $\gamma$ are set to the fiducial WDM-like values, $\beta=2.24$ and $\gamma=-4.46$.
  For direct comparability, we adopt ``moderate'' prior settings in both approaches. 
  The falsely excluded parameter space labeled as `compression artefact' is explained in the text.
  }
  \label{fig:suppression_fullshape_vs_compressed}
\end{figure}

In figure~\ref{fig:suppression_fullshape_vs_compressed}, we compare the sensitivity of 1D Lyman-$\alpha$ data to 
a step-like power suppression obtained with the full-shape EFT pipeline used throughout this work with the compressed 
likelihood approach based on the two parameters $\{\Delta_\star^2,n_\star\}$ described in section~\ref{sec:fullvscompressed}. As already mentioned above, 
we stress that the applicability of the compressed approach to models
featuring a step-like feature in the power spectrum is {\it a priori} questionable. Nevertheless, given the wide-spread use 
and simplicity of the compressed likelihood approach, it is of practical interest to assess quantitatively 
how it compares to the full-shape analysis.\footnote{%
We note that the compressed approach shown in figure~\ref{fig:suppression_fullshape_vs_compressed} employs the 
profile-likelihood for $\{\Delta_\star^2,n_\star\}$. We find that this compressed likelihood features a certain degree of 
non-Gaussianity, see appendix~\ref{sec:compression-non-gaussianity} for details and for a comparison with Gaussian 
approximations.
}

Notably, for models encompassing a sufficiently localized feature in the power spectrum, the compression can lead to 
{\it overconfident} results,  falsely excluding viable parameter space.
This is because all information is compressed in the amplitude and tilt at the pivot scale, but the underlying assumption 
that the power spectrum can be described by smoothly extrapolating with a fixed tilt over the entire range 
of Lyman-$\alpha$ data does not hold for such models. We find that this is the case for a step  
close to the pivot scale, $k_\text{step} \sim k_\star$, where the compressed approach yields overconfident results in 
terms of the constraining power on 
$\delta$. In this teal-shaded region, the result of the compression falsely excludes part of the parameter space that is still 
viable in the baseline full-shape approach.

This is in stark contrast to a step-like feature with $k_\text{step}\gtrsim k_\star$. In this limit we find that the compressed 
approach significantly underestimates the sensitivity, amounting to a difference of the projected \qty{95}{\percent} C.L. 
limit on $1-\delta$ by roughly a factor of two for $k_\text{step} \sim \qty{5}{\h\per\mega\parsec}$. For 
$k_\text{step}\simeq \qty{10}{\h\per\mega\parsec}$ the compressed analysis would indicate 
that even nearly complete power suppression ($\delta\simeq 0$, i.e.~$1-\delta\simeq 1$) is compatible with the 
data at \qty{95}{\percent} C.L., while the full-shape approach still yields a constraint of order 
$1-\delta\leq \qty{15}{\percent}$. This is no surprise, as the compression parameters become insensitive to the step-like 
suppression for $k_\text{step}\gg k_\star$, while the full-shape analysis takes into account the modification of the power 
spectrum also on scales $k\gg k_\star$.

The compressed and full EFT approaches agree for suppression scales $k_\text{step}$ much 
smaller than the pivot scale $k_\star$ of the compressed analysis.
This is expected, since in this limit the effect of the suppression is mainly a uniform suppression of the linear matter 
power spectrum, and should, therefore, be fully  captured by the constraint on $\Delta_\star^2$.

In figure~\ref{fig:suppression_fullshape_vs_compressed}, we have adopted the same assumptions on scale-cuts and 
prior settings to allow for a comparison of compressed versus full-shape
approaches on equal footing. Concerning the priors that we adopt, the ``moderate'' prior setting, 
the result does not change qualitatively in the other 
scenarios. 
Let us stress, however, that figure~\ref{fig:suppression_fullshape_vs_compressed} still 
just provides a very specific example that we choose for illustration.
When using different scales, redshift ranges or theoretical models for the 
1D Lyman-$\alpha$ flux power spectrum, the relative performance of compressed versus full-shape approaches would 
need to be re-assessed.

\subsubsection{Detection prospects}

\begin{figure}[t]
	\centering
	\includegraphics{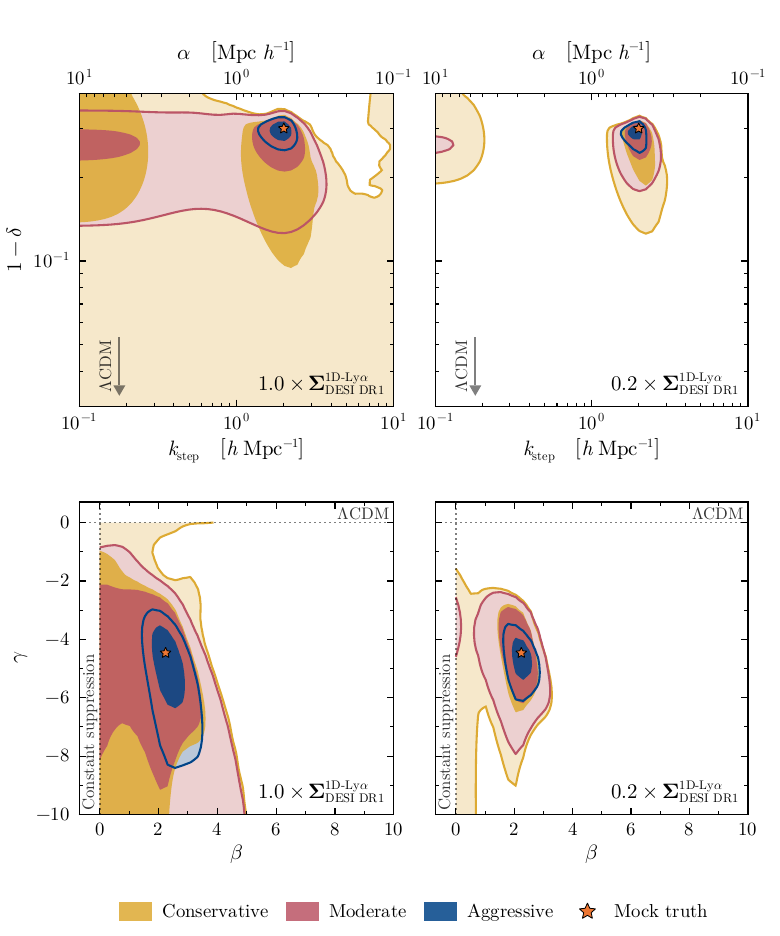}
	\caption{Forecasted discovery sensitivity for a mock dataset featuring power suppression with 
	$\alpha = \qty{0.5}{\mega\parsec\per\h},\,\beta = 2.24,\,\gamma = -4.46,\,\delta = 0.7$. The left column displays the result for the fiducial DESI DR1
	covariance, while the right uses a covariance matrix that is rescaled by a factor of five.
	The top row shows the $\alpha$-$\delta$ plane with $\{\beta,\gamma\}$ fixed to their true values,
	while the bottom row shows the $\beta$-$\gamma$ plane with fixed $\{\alpha,\delta\}$.
	The dark shaded contours correspond to the $1\,\sigma$ sensitivity ($\sim \qty{68}{\percent}$ C.L.) for each of the three prior scenarios, and the light shaded, outlined regions to $2\,\sigma$ ($\sim \qty{95}{\percent}$ C.L.) respectively.
    }
	\label{fig:suppression-discovery}
\end{figure}

So far we have only considered the constraining power of Lyman-$\alpha$ data on non-cold DM models. 
It is at least as interesting to ask about discovery prospects: how well could an actual step-like
suppression be determined in the data, and would one even be able to infer more details about the underlying
DM model than just the existence of a step, i.e.,~the overall suppression scale and amplitude?
In order to assess these questions,
we generate a mock dataset from the `$\alpha\beta\gamma\delta$' model, taking for illustration
\be
  \alpha = \qty{0.5}{\mega\parsec\per\h},\,\beta = 2.24,\,\gamma = -4.46,\,\delta = 0.7\,.
  \label{eq:benchmark}
\ee
For the shape parameters $\{\beta,\gamma\}$, we thus take again WDM-like values; the value of the suppression,
parametrised by $\delta$, is chosen such that it is a bit more pronounced 
than the projected exclusion limit of $\delta\gtrsim 0.91$ 
at large scales, as shown in figure~\ref{fig:suppression_prior_dependence}.
We assume identical parameter choices for the contaminants and EFT parameters as for the $\Lambda$CDM mock, 
as listed in table~\ref{tab:mock-parameters}, except for the flux bias which we rescale to compensate for the overall 
reduction of power. Hence, the overall amplitude on large scales matches the $\Lambda$CDM mock dataset, while on 
small scales it is reduced.

In figure~\ref{fig:suppression-discovery}, we show a discovery forecast for the benchmark point defined
in eq.~\eqref{eq:benchmark}, for all analysis scenarios, in the $\alpha$-$\delta$ plane (top row) -- where $\beta$ and $\gamma$ are fixed to their true values -- 
and in the $\beta$-$\gamma$ plane (bottom row) for truth-fixed $\alpha$ and $\delta$.
In the left column, the results for the fiducial DESI DR1 covariance are shown, while the right panel shows the results for the forecasted \qty{5}{year} DESI covariance,
which we model by rescaling the DR1 covariance by a factor of five.
For each point on a fixed grid, a profile-likelihood fit is performed, profiling over all nuisance parameters.\footnote{
To reduce the effect of numerical noise, the grid is smoothed with a Gaussian kernel and linearly interpolated. We 
checked that this has no impact on the presented contours.
}
We find that for the fiducial (DESI DR1) covariance the model can be discriminated from $\Lambda$CDM (which is 
approached for $1-\delta=0$ or $\gamma=0$, respectively) at the level of $3.3\,\sigma$ ($5.3\,\sigma$) in the ``moderate'' (``aggressive'') scenario,
consistent with the fact that it lies well inside the projected exclusion limits shown in  
figure~\ref{fig:suppression_prior_dependence}. Under ``conservative'' assumptions this reduces to $1.7\,\sigma$ ($\Delta\chi^2 \approx 4.7$). 
We note that in this scenario $\Lambda$CDM is not excluded at \qty{95}{\percent}, seemingly in contrast with figure~\ref{fig:suppression_prior_dependence}.
The reason for this apparent discrepancy is that in figure~\ref{fig:suppression_prior_dependence} we use one-sided one-parameter regions ($\Delta\chi^2 = 2.71$ at \qty{95}{\percent} for each \emph{fixed} $\alpha$), while in figure~\ref{fig:suppression-discovery}
we use two-parameter regions ($\Delta\chi^2 = 6.18$ at \qty{95.45}{\percent}, or $2\,\sigma$).
Since $6.18> 4.7 > 2.71$, the two results are hence compatible and the difference comes from asking different 
questions in each analysis, correctly taking into account that it is harder to determine two parameters than only one. 
Assuming again a covariance rescaled by a factor of five, as an optimistic estimate of what might be possible
to achieve with \qty{5}{year} data, we find that $\Lambda$CDM becomes disfavoured at 
$5.2\,\sigma$ ($4.9\,\sigma$) in the ``moderate'' (``conservative'') scenario. Meanwhile, in the ``aggressive'' case
$\Lambda$CDM gets excluded at $6.8\,\sigma$.
Notably, we find that under these assumptions both the scale of power suppression $\alpha$ as well as the amount of 
suppression $1-\delta$ can be well constrained in both ``moderate'' and ``conservative'' scenarios, with somewhat better 
sensitivity in the former, especially for $1-\delta$. As expected, the shape parameters $\beta$ and $\gamma$ are 
somewhat harder to constrain, but it is still very encouraging to see that Lyman-$\alpha$ data may have {\it some} handle
on discriminating between different suppression shapes, and thus microscopic DM realizations.

\begin{table}[t]
  \centering
  \begin{tabular}{lll 
      S[table-format = +1.3, retain-explicit-plus] S[table-format = +1.3, retain-explicit-plus] 
      S[table-format = +1.4, retain-explicit-plus] S[table-format = +1.4, retain-explicit-plus]}
    \toprule
    & & & \multicolumn{2}{c}{Moderate} & \multicolumn{2}{c}{Aggressive} \\
    \cmidrule(lr){4-5} \cmidrule(lr){6-7}
    & & {Truth} & {$\boldsymbol{\Sigma}$} & {$\tfrac{1}{5}\boldsymbol{\Sigma}$} & {$\boldsymbol{\Sigma}$} & {$\tfrac{1}{5}\boldsymbol{\Sigma}$} \\
    \midrule
    \multirow{4}{*}{$\{\beta,\gamma\}$ fixed}
    & \multirow{2}{*}{$\alpha\;[\unit{\mega\parsec\per\h}]$} & \multirow{2}{*}{$\phantom{-}0.50$} & +0.14  & +0.066 & +0.049 & +0.019  \\
    &                                                        &                                    & -0.095 & -0.062 & -0.031 & -0.015  \\
    \cmidrule(l){2-7}
    & \multirow{2}{*}{$\delta$}                              & \multirow{2}{*}{$\phantom{-}0.70$} & +0.049 & +0.039 & +0.016 & +0.0086 \\
    &                                                        &                                    & -0.028 & -0.021 & -0.013 & -0.010  \\
    \midrule
    \multirow{4}{*}{$\{\alpha,\delta\}$ fixed}
    & \multirow{2}{*}{$\beta$}                               & \multirow{2}{*}{$\phantom{-}2.24$} & +0.72  & +0.35  & +0.38  & +0.20   \\
    &                                                        &                                    & -0.85  & -0.47  & -0.30  & -0.20   \\
    \cmidrule(l){2-7}
    & \multirow{2}{*}{$\gamma$}                              & \multirow{2}{*}{$-4.46$}           & +1.6   & +1.2   & +0.71  & +0.33   \\
    &                                                        &                                    & -2.2   & -1.2   & -0.95  & -0.46   \\
    \bottomrule
  \end{tabular}
  
  \caption{Profiled 1D $1\,\sigma$ intervals ($\Delta\chi^2 = 1$) for the suppression parameters 
  $\{\alpha,\beta,\gamma,\delta\}$ of the discovery forecast, corresponding to the 2D contours shown in 
  figure~\ref{fig:suppression-discovery}. Quoted are the confidence limits for the ``moderate'' and ``aggressive'' scenario 
  for the covariance matrix of the 1D flux power spectrum from the DESI DR1 release and the rescaled covariance matrix. 
  Each pair, $\{\alpha,\delta\}$ and $\{\beta,\gamma\}$, is profiled with the other pair held fixed at its true values.
  We stress that these $1\,\sigma$ intervals strongly depend on the model parameters used to generate
  the mock data.
  }\label{tab:suppression-discovery}
\end{table}

We note that the $2\,\sigma$ confidence region in the ``moderate'' scenario 
extends to arbitrary large scales $k_\mathrm{step}\ll \qty{0.5}{\mega\parsec\per\h}$, 
effectively restricting us to report an upper bound on $k_\mathrm{step}$.
This is a strong hint at a degeneracy between parameters of our model.
In this limit the suppression is outside the data range, such that the model is effectively described by 
an overall rescaling of the linear matter
power spectrum. Qualitatively, this behaviour is similar to the limit $\beta \to 0$, since here 
$T^2(k) = \text{const.}$ (cf.~eq.~\eqref{eq:abcd}), and, hence, a similar feature can be seen in the lower panels 
of figure~\ref{fig:suppression-discovery}.
In both the ``conservative'' and ``moderate'' scenario, this leads to the appearance of a second maximum of the likelihood, whose degeneracy is not 
broken in the forecast. We identify the reason for this to be the HCD contamination,
where a shift in a combination of the HCD parameters would mimic the effect of a suppression at an 
arbitrary scale;
we checked that for fixed $1-\delta \approx 0.75$ along the $k_\mathrm{step}$ axis, the values of the HCD parameters 
shift to compensate for the offset of the suppression scale with respect to the true value.
This is the reason why this feature does not exist in the ``aggressive'' scenario, where the HCD amplitudes are prior constrained, leaving only well-constrained
$1\,\sigma$ and $2\,\sigma$ contours centered around the true values 
$\{\alpha,\delta\}=\{\qty{0.5}{\mega\parsec\per\h},0.7\}$.

The 1D profiled confidence limits for the same benchmark point, eq.~\eqref{eq:benchmark}, are listed in 
table~\ref{tab:suppression-discovery}. We find an improvement by factors 
of \numrange{1.3}{2.3} between the DESI DR1 covariance and the forecast for the full data set. 
Moreover, the confidence intervals are smaller by a factor $3-5$ for the ``aggressive'' setup as compared to the ``moderate'' case. 
We therefore emphasise again the importance of understanding and modelling all possible contaminants of the data 
consistently to arrive at both stringent and robust constraints.
At the same time, we caution that the benchmark point was deliberately chosen to illustrate a very
optimistic scenario close to the forecasted exclusion bounds, and that the values stated in 
table~\ref{tab:suppression-discovery} strongly depend on this choice. 
For smaller suppressions (larger $\delta$), in particular, 
the ability to reconstruct the model parameters quickly
  deteriorates.

\section{Conclusions}
\label{sec:conclusions}

The Lyman-$\alpha$ forest contains a wealth of information at sub-CMB scales that is being mapped
with increasing precision by recent and planned large-scale surveys. In this work we have assessed
the constraining power of these data on new physics that modifies the power spectrum of
matter density perturbations. 
We focused on the larger end of scales and redshifts accessible by the 
DESI survey, with $k\lesssim \qty{3}{\h\per\mega\parsec}$ at redshifts $z>2.6$.

The advantage of this choice is that the corresponding density perturbations in this range have only entered 
the mildly non-linear regime, and therefore can reliably be described by an effective theory of structure formation. 
Exploiting this fact, we have discussed how the  conventional approach used for galaxy clustering 
(at smaller redshifts) can be extended to the Lyman-$\alpha$ forest and applied to the 1D flux power spectrum. 
In addition, we worked out  some relevant technical aspects of this description in more detail, specifically bias operator renormalization in real and redshift space, and performed validation checks. We then demonstrated
how this framework proves to be highly useful in practice, making it possible to perform large parameter scans 
over beyond-$\Lambda$CDM models that would have been computationally
unfeasible with traditional approaches relying on suites of dedicated hydrodynamical simulations.

In our analysis we did not only take into account the full range of nuisance parameters related to the
reduced EFT for the 1D power spectrum, encapsulating the underlying dynamics of the intergalactic medium and density field, but also the impact 
of the most relevant astrophysical contaminants, namely metal lines and high-column density systems.
In practice, these contributions complicate the analysis and significantly 
limit the reach for new physics contributions that can be singled out in real data. 
In order to investigate the interplay of beyond-$\Lambda$CDM, EFT and contaminant effects, we adopted 
a Fisher forecast approach where we 
used the full covariance of the 1D~Lyman-$\alpha$ flux power spectrum of the DESI DR1 release and included
18 nuisance parameters to describe the aforementioned effects. Throughout
our work, we present results in terms of three representative prior sets -- referred to in the text as
``conservative'', ``moderate`` and ``aggressive'', respectively --  in order to capture how additional input from simulations 
or astrophysics may affect exclusion or discovery forecasts.

We stress that the EFT approach makes it possible to perform a full-shape analysis of essentially any type of
initial linear power spectrum. We validated our full-shape EFT
results against the widely adopted method of using instead a compressed 
likelihood in terms of only amplitude and logarithmic slope of the linear power spectrum at a given pivot scale.
We confirmed that there is no loss of constraining power for the simplest beyond-$\Lambda$CDM models, 
like in particular a
primordial power spectrum with a running spectral index. However, we also demonstrated that the compressed 
approach already performs significantly worse when including a running-of-running of the spectral index
(unless when adopting an extended three-parameter compressed 
likelihood, which is not usually used when applying this method to data). For more pronounced deviations from
$\Lambda$CDM, like step-like suppressions of the power spectrum induced by a variety of dark matter models,
the compressed likelihood approach is generally not reliable unless explicitly tested on a model-by-model case.

Such step-like suppressions of the power spectrum are the main new physics application of the Lyman-$\alpha$
analysis that we considered in this work. These features are linked to very interesting and well-motivated non-standard 
dark matter models, but also provide a 
testbed for modifications of the power spectrum specifically at the scales we are considering here (noting that, e.g., 
a complete suppression of power at even smaller scales is ruled out by Lyman-$\alpha$ observations with high-resolution data, such as MIKE/HIRES).
We find that 1D~Lyman-$\alpha$ data with the characteristics of DESI DR1 can robustly constrain the height of such 
a suppression at the level of $\mathcal{O}(\qty{10}{\percent})$, over two orders of magnitude in $k$. This holds even under the most 
conservative assumptions (figure~\ref{fig:suppression_prior_dependence}) and largely independent of the shape of the 
step (figure~\ref{fig:suppression_shape_dependence}). With more aggressive analysis assumptions,
or the full expected  set of five-year 
DESI data, one might even be able to identify more detailed properties of such a step,
if realized in nature (figure~\ref{fig:suppression-discovery}). This would offer exciting prospects in terms 
of narrowing in on the 
microscopic nature of dark matter, in particular for dark matter models that offer limited or no prospects for
complementary probes.

\vfill

\section*{Code availability}
The code used to perform the forecast and produce the figures for this work is available at \url{https://codeberg.org/taaem/paper-lya-eft-forecast}
(\texttt{v1.0-arxiv}), while the main package (including loop calculations and the modelling of the 1D flux power spectrum) 
can be found as a standalone Julia package at \url{https://codeberg.org/taaem/LoopsInTheForest.jl}; the results have been obtained 
using version \texttt{v1.0.0}.

\acknowledgments

We thank Felix Kahlhoefer, Julien Lesgourgues, Azadeh Moradinezhad Dizgah, Markus Mosbech, Nils Schöneberg, and Cathrin Wesener for valuable discussions and feedback. 
TB and TLK gratefully acknowledge support through a FRIPRO grant of the Norwegian Research Council (project ID 353561 `DarkTurns'). 
TB further thanks the University of Canterbury for hospitality and support in the form of a Visiting Erskine Fellowship.
TLK thanks the Karlsruhe Institute of Technology and RWTH Aachen University for their hospitality during the preparation of this manuscript.
MG acknowledges support by the DFG Collaborative Research Institution Neutrinos and Dark
Matter in Astro- and Particle Physics (SFB 1258) and the Excellence Cluster ORIGINS -
EXC-2094 - 390783311, and thanks the Yukawa Institute for Theoretical Physics at Kyoto University, where this work was completed during the YITP-W-26-16 workshop on `PTchat: Cosmological Perturbation Theory in the Era of Stage IV Surveys'.

\appendix

\section{Compressed Parameters}
\label{sec:compressed-parameters}

While the EFT approach can be applied to linear input power spectra of in principle arbitrary shape (``full-shape'' 
approach) with reasonable numerical effort, an often-promoted alternative consists in compressing the information from 
1D Lyman-$\alpha$ flux power spectrum measurements into a few effective parameters that characterize the shape of 
the underlying linear matter power spectrum~\cite{Pedersen:2022anu}. This ``compressed'' approach is particularly 
beneficial when emulating the 1D flux power spectrum from a set of hydrodynamical simulations, being highly 
restricted by constraints on computation time, and has been adopted for the cosmological analysis of DESI DR1 
measurements of the 1D flux power spectrum~\cite{Chaves-Montero:2026hqd}. A compression based on the 
amplitude $\Delta_\star^2$ 
and slope $n_\star$ of the linear matter power spectrum at a fiducial scale $k_\star=\qty{0.009}{\second\per\kilo\meter}$ 
and redshift $z_\star=3$, adapted to the typical scales probed by the measured flux power spectrum, has been shown
to provide unbiased and lossless constraints for $\Lambda$CDM parameters $\{A_\s,n_\s,\Omega_m\}$ as well as for 
extensions involving a smooth modification of the linear matter power spectrum, specifically non-zero neutrino masses 
$\sum m_\nu$ and spectral running $\alpha_\s$~\cite{Pedersen:2022anu}.

In order to compare with the literature, but also for validation purposes of our full-shape approach, we provide in this 
appendix the forecasted constraints on the compressed parameters $\{\Delta_\star^2,n_\star\}$ based on the EFT setup 
and the DESI DR1 covariance employed in this work. Following the typical convention used in the literature, we extract 
the compressed parameters by fitting a second order polynomial (in log-log) to a given linear 
power spectrum,
\begin{equation}\label{eq:compressed_params}
  \ln \left(\frac{k^3}{2\pi^2} P^\mathrm{lin}(k, z_\star) \right) \simeq \ln \Delta_\star^2 + (n_\star + 3) \ln(k/k_\star) + \frac{\alpha_\star}{2} \ln^2(k/k_\star)\,,
\end{equation}
around some fiducial scale $k_\star$ and fiducial redshift $z_\star$.
Here we fit a region from $0.5\, k_\star$ to $2.0\, k_\star$ using 100 log-spaced points at fixed $z_\star=3$.
By default, when referring to compressed parameters in this work,  we do {\it not} vary $\alpha_\star$ (nor include 
it in the likelihood when deriving constraints). Only for the specific case of the analysis performed in 
appendix~\ref{sec:eft-vs-compressed}, we include and vary the curvature coefficient $\alpha_\star$ 
as well.

\begin{figure}[t]
  \centering
  \includegraphics{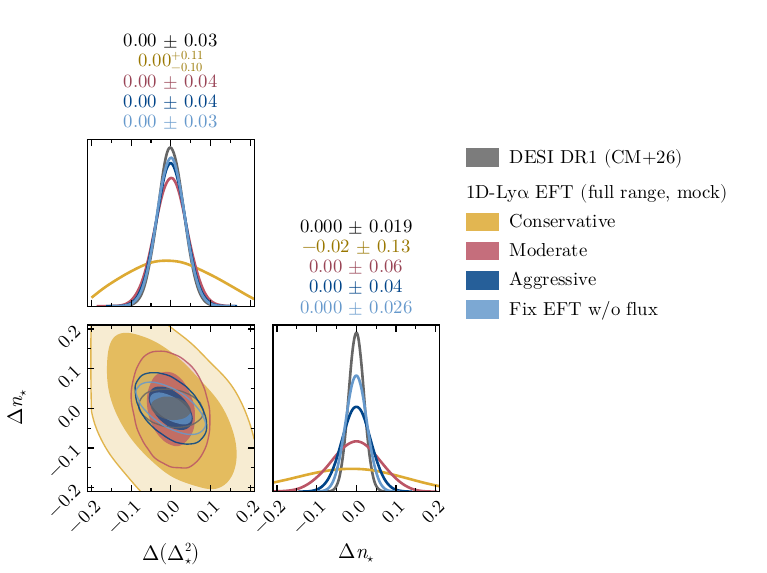}
  \caption{Forecasted constraints on the compressed parameters $\Delta(\Delta_\star^2)=\Delta_\star^2-\Delta_\star^2|_\text{mock}$ and
  $\Delta n_\star=n_\star-n_\star|_\text{mock}$ describing the amplitude and slope, respectively, 
  of the linear matter power spectrum at
  $k_\star = \qty{0.009}{\s\per\km}$ and $z_\star = 3.0$, assuming the covariance of the DESI DR1 
  measurements of the 1D flux power spectrum~\cite{Chaves-Montero:2026hqd}. We compare the result of the full-shape 
  EFT using our three default prior settings described in section~\ref{sec:analysis-benchmarks} 
  (``conservative'', ``moderate'', ``aggressive'') with the result of ref.~\cite{Chaves-Montero:2026hqd} obtained from using 
  DESI DR1 measurements. For illustration, we also display the result that would be obtained when fixing all EFT
  parameters except the overall flux normalization parameters $\alpha_F$ and $\gamma_F$. For this figure only, we 
  employ the full $k$ and $z$ range of $P_{1D}$ measurements from~\cite{Chaves-Montero:2026hqd}, in order to allow 
  for a comparison on equal footing. See figure~\ref{fig:compressed_restrictedkzrange_vs_fullkzrange} for a comparison to 
  the case of restricting the $\{k,z\}$-range to the scales on which the EFT approach is applicable (as used throughout the 
  rest of this work). Dark and light shaded regions show $\sim\qty{68}{\percent}$ and $\sim\qty{95}{\percent}$
  regions, respectively.}
    \label{fig:compressed_EFT_vs_DESI}
\end{figure}

\subsection{Comparison to DESI DR1}

For the purpose of a direct comparison with the emulator-based analysis of DESI DR1 data~\cite{Chaves-Montero:2026hqd},
we present in figure~\ref{fig:compressed_EFT_vs_DESI} forecasted EFT constraints
using the same covariance and -- in contrast to the rest of this work, where we always employ the restricted range in
\eqref{eq:kcut} and \eqref{eq:zcut} adapted to EFT validity -- also the same $k$- and $z$-range as in ref.~\cite{Chaves-Montero:2026hqd}.

We observe that even when employing this larger $\{k,z\}$-range the EFT analysis yields more
conservative constraints than the emulator-based DESI DR1 result~\cite{Chaves-Montero:2026hqd} on the compressed 
parameters, especially for the ``conservative'' prior choice. For ``moderate'' or ``aggressive'' settings, the constraining 
power on the amplitude $\Delta_\star^2$ is comparable to the DESI DR1 result, while for $n_\s$ the EFT yields slightly 
weaker constraints in all settings. This can to a large extent be attributed to the remaining freedom in the EFT 
parameters. To illustrate this, we also include a hypothetical scenario in figure~\ref{fig:compressed_EFT_vs_DESI} for 
which all EFT parameters except for the total flux parameters $\alpha_F,\gamma_F$ are kept fixed. In this case the 
constraint on the shape, i.e.~on $n_\star$, is comparable to that from ref.~\cite{Chaves-Montero:2026hqd}, while the
constraint on $\Delta_\star^2$ would be stronger. Let us stress that a setting with fixed EFT parameters is clearly 
unrealistic, and included here only for illustration.

Overall, the constraining power of the EFT is thus broadly comparable to the emulator-based approach in the 
``aggressive'' setup, and somewhat  more conservative otherwise. We also refer to ref.~\cite{Karacayli:2026wtw} for a 
study of compression within the EFT approach complemented by simulation-based priors.

\begin{figure}[t]
  \centering
  \includegraphics{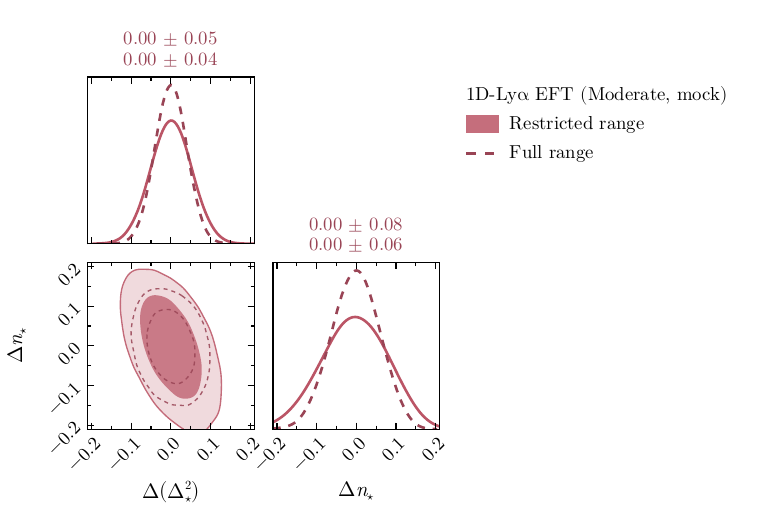}
  \caption{As figure~\ref{fig:compressed_EFT_vs_DESI}, but  comparing the 1D flux power spectrum on the full
  $(k,z)$ range from ref.~\cite{Chaves-Montero:2026hqd} versus the restricted range 
  that we use throughout this work to ensure EFT validity (see section~\ref{sec:desi-covariance}). 
  We employ the ``moderate'' setting for EFT priors in both cases. 
  The mean and marginalized $1\,\sigma$ values shown above the panels are ordered according to the legend entries.}
 \label{fig:compressed_restrictedkzrange_vs_fullkzrange}

\end{figure}

Let us conclude this comparison with the DESI analysis by quantifying the impact of the reduced 
range of $\{k,z\}$ that we adopt throughout in the main text. For that purpose,  
we compare in figure~\ref{fig:compressed_restrictedkzrange_vs_fullkzrange} 
the EFT constraints on $\{\Delta_\star^2,n_\star\}$ for the same prior setting (``moderate'') 
when using either the full or the restricted $\{k,z\}$-range.
As visible in that figure, this weakens the forecasted constraint on $\Delta_\star^2$ by about \qty{30}{\percent} 
and on $n_\star$ by about \qty{15}{\percent} as compared to the full data range.
While this demonstrates that the restricted data range generally results in more conservative constraints,
we caution that there is no simple way of quantifying the impact of this effect on the results for non-cold DM that we 
presented in the main text, without running dedicated simulation suits.

\subsection{Full EFT versus compressed approach for running-of-running}\label{sec:eft-vs-compressed}

\begin{figure}[t]
	\includegraphics[width=\textwidth]{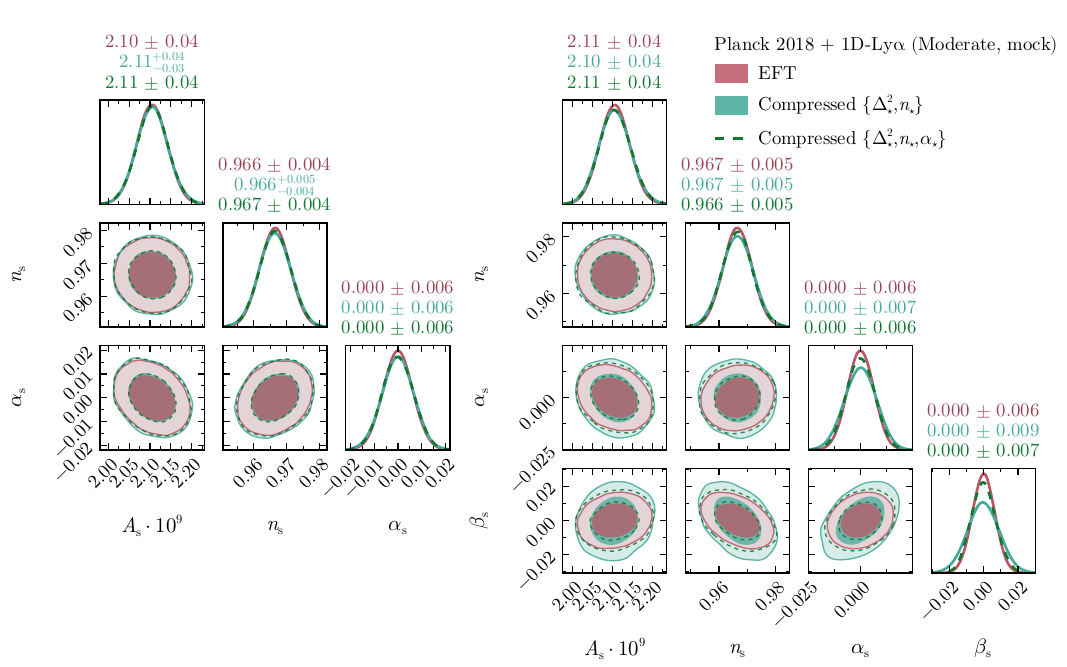}
	\caption{Constraints on a running (left panel) and running-of-running (right panel) of the primordial power 
	spectrum when using the EFT approach, the ordinary two-parameter compressed approach based on 
	$\{\Delta_\star^2,n_\star\}$ and a compressed approach that also includes the curvature at the 
	Lyman-$\alpha$ pivot scale $\alpha_\star$ as defined in eq.~\eqref{eq:compressed_params}.
	In all cases, as in the main text, a Planck prior is included.}
	\label{fig:compression-running}
\end{figure}

The compressed approach has been validated for a running primordial spectral index and massive neutrino 
cosmologies~\cite{Pedersen:2022anu}, and this has subsequently been used 
in, e.g., ref.~\cite{Chaves-Montero:2026hqd}, to derive constraints on these two models as well as an extension of 
$\Lambda$CDM with non-vanishing $\beta_\s$. 
Here we compare the results obtained for a running spectral index when adopting the compressed approach
and the full EFT, respectively,
and discuss the potential applicability of the compressed approach to a primordial power spectrum 
with a non-trivial running-of-running $\beta_\s$.

Adopting the ``moderate'' scenario and our default data cuts, we show in figure~\ref{fig:compression-running} the 
projected sensitivity to an $\alpha_\s\Lambda$CDM (left panel) and an $\alpha_\s\beta_\s\Lambda$CDM (right panel)
 cosmology that result when following three different approaches: 
{\it i)} the EFT pipeline,
{\it ii)} the ordinary compression as used in the rest of this appendix, and
{\it iii)} an extended compression, where the curvature parameter $\alpha_\star$ is retained.
Following our pipeline, we can thus confirm that the compression correctly recovers the constraints on the 
$\alpha_\s\Lambda$CDM model, while adding the third compression
parameter $\alpha_\star$ has no influence on the predictions in that model. For the 
$\alpha_\s\beta_\s\Lambda$CDM model, in contrast,  the usual $\{\Delta^2_\star,n_\star\}$ approach 
{\it ii)} underestimates
the constraints by \qtyrange{15}{30}{\percent}.
In that case (nearly) full constraining power can be recovered when adding the curvature parameter to the compression 
$\{\Delta^2_\star,n_\star,\alpha_\star\}$, as in {\it iii)},
such that the compressed likelihood is now described by a $3\times3$ matrix.
We summarize these findings in table~\ref{tab:compressed-summary}, as a simple schematic overview 
of when the compression provides no loss in constraining power in comparison to the 
full-shape EFT.

\begin{table}[t]
  \centering
  \begin{tabular}{lc|cc}
    \toprule
    & & $\alpha_\s\Lambda\mathrm{CDM}$ & $\alpha_\s\beta_\s\mathrm{CDM}$ \\
    \midrule
    Standard & $\{\Delta_\star^2,n_\star\}$ & \usym{2713} & \usym{2717} \\
    With curvature & $\{\Delta_\star^2,n_\star,\alpha_\star\}$ & \usym{2713} & \usym{2713} \\
    \bottomrule
  \end{tabular}
  \caption{Summary table of whether a compression model provides \emph{lossless} constraints with respect to the EFT pipeline.}
  \label{tab:compressed-summary}
\end{table}

We therefore stress that   
for any given beyond-$\Lambda$CDM model
it remains important to assess both the loss in constraining power due to the 
compression 
{\it and} the applicability of the specific compression scheme for the model in question.
We note that the general importance of the curvature $\alpha_\star$  for extended
models like $\alpha_\s\beta_\s\Lambda$CDM
has been pointed out before~\cite{Chaves-Montero:2026hqd}. We are, however,
not aware of dedicated validations for the $\alpha_\s\beta_\s\Lambda$CDM model 
as indicated here in figure~\ref{tab:compressed-summary}.
Generally speaking, 
the more features in the power spectrum that are introduced by new-physics models 
-- for example step-like suppressions from non-cold DM -- the more we expect that 
simple compression schemes will be less reliable than a full-shape analysis.

\subsection{Non-Gaussianity of the compressed likelihood}\label{sec:compression-non-gaussianity}
\begin{figure}[t]
  \centering
  \includegraphics{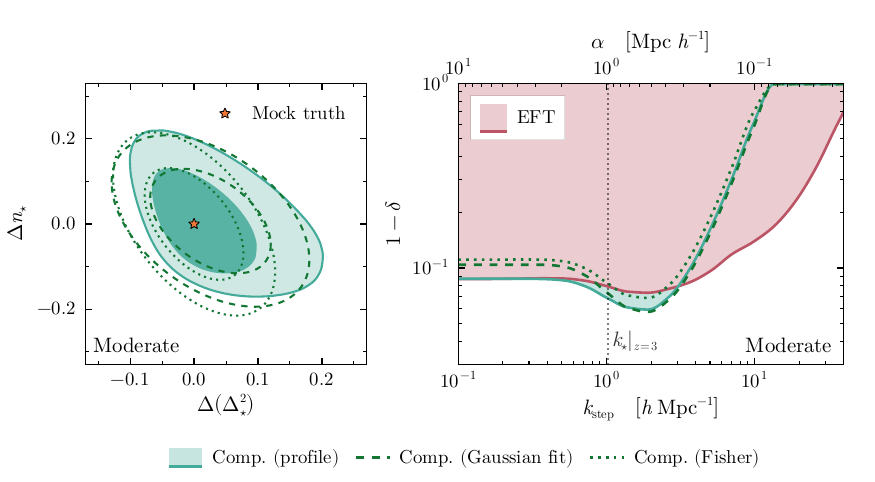}
  \caption{
    Left: Comparison of the $1\,\sigma$ and $2\,\sigma$ contours obtained from the profile likelihood for the compression parameters $\{\Delta_\star^2,n_\star\}$  (shaded regions) with two Gaussian approximations:  {\it i)} a Gaussian fit (dashed, green), and {\it ii)} the Fisher matrix (dotted, green).
    Right: Same as figure~\ref{fig:suppression_fullshape_vs_compressed} but additionally including the Gaussian approximations of the compressed likelihood as specified in the left panel.
  }\label{fig:suppression_compression_gaussian_approx}
\end{figure}

As alluded to in section~\ref{sec:suppression-compressed-analysis}, the results derived using the method of a compressed likelihood 
depend in general on the shape of the likelihood for the compressed 
parameters $\{\Delta_\star^2,n_\star\}$. We have used the profile-likelihood distribution in the main text when applying this method to 
models with power suppression (for the purpose of comparison to the proper EFT-based full-shape analysis, taking the full 
$k$-dependence of the power spectrum into account, which is the main focus of this work).

In this subsection, we discuss various possibilities for further approximating the compressed likelihood, relative to the default
profile-likelihood 
distribution for $\{\Delta_\star^2,n_\star\}$. In the left panel of figure~\ref{fig:suppression_compression_gaussian_approx}, we show the 
profile likelihood together with two different Gaussian approximations for the ``moderate'' scenario.
In the `Gaussian fit' case, we fit a 2D-Gaussian to the profile-likelihood, allowing also for a shift in the mean, which is why this contour is 
slightly off-centre. The `Fisher matrix' case 
on the other hand corresponds to the conventional Gaussian constructed from Taylor expanding the 
profile-likelihood around the ground truth.

In the right panel of figure~\ref{fig:suppression_compression_gaussian_approx}, we show the impact of the various approximations to the 
$\{\Delta_\star^2,n_\star\}$ compressed likelihood on the resulting sensitivity to a step-like power suppression. As usual, these 
exclusion bounds are derived using the exact \qty{95}{\percent} C.L. (and not from the $1\,\sigma$ and 
$2\,\sigma$ contours shown in the left panel).
For small $k_\mathrm{step}\ll k_\star$ both Gaussian approximations underestimate the exclusion bound on the parameter $1-\delta$, 
while for $k_\mathrm{step}\gg k_\star$ the differences are small. 
For $k_\mathrm{step}\sim 2k_\star$ the `Gaussian fit' yields a result close to that of the full profile likelihood, while the `Fisher' 
approximation does not. 
We recall that the region in parameter space that is seemingly excluded in the compressed analysis,  but allowed according to the 
full-shape EFT analysis, indicates a failure of the compression approach when applied to models with step-like power suppression.


\section{Details for Lyman-\texorpdfstring{$\boldsymbol\alpha$}{α} EFT}\label{app:eft}

\subsection{Basis mapping}\label{app:eft-basis}

The line-of-sight dependent bias operators considered in section~\ref{sec:eft} were given in the so-called $\Pi$-basis.
Another basis has been proposed in ref.~\cite{Desjacques:2018pfv}
and used in consecutive works. Here we provide the basis transformation for convenience.

For the standard bias operators (i.e.~without explicit line-of-sight dependence), the mapping to the commonly used basis from 
ref.~\cite{Eggemeier:2018qae} is given by (up to third order in perturbation theory)
\be
 \left(\begin{array}{c}
 \delta \\ \delta^2 \\ {\cal G}_2 \\ \delta^3 \\ {\cal G}_2\delta \\ {\cal G}_3 \\ \Gamma_3
 \end{array}\right) =
 \left(\begin{array}{ccccccc}
  1 & 0 & 0 & 0 & 0 & 0 & 0 \\
  0 & 0 & 1 & 0 & 0 & 0 & 0 \\
  0 & 1 & -1 & 0 & 0 & 0 & 0 \\
  0 & 0 & 0 & 1 & 0 & 0 & 0 \\
  0 & 0 & 0 & -1 & 1 & 0 & 0 \\
  0 & 0 & 0 & -\frac{1}{2} & \frac{3}{2} & -1 & 0 \\
  0 & 0 & 0 & -\frac{4}{7} & \frac{4}{7} & -\frac{4}{5} & \frac{4}{5} \\
\end{array}\right)\cdot
 \left(\begin{array}{c}
 {\rm tr}\left[\Pi^{[1]}\right] \\
 {\rm tr}\left[\left(\Pi^{[1]}\right)^2\right] \\
 \left[{\rm tr}\left(\Pi^{[1]}\right)\right]^2  \\
 \left[{\rm tr}\left(\Pi^{[1]}\right)\right]^3 \\
 {\rm tr}\left[\left(\Pi^{[1]}\right)^2\right] {\rm tr}\left[\Pi^{[1]}\right] \\
 {\rm tr}\left[\left(\Pi^{[1]}\right)^3\right] \\
  {\rm tr}\left[\Pi^{[1]}\Pi^{[2]}\right]
 \end{array}\right) \,.
\ee
For the line-of-sight dependent operators the mapping to the basis introduced in ref.~\cite{Desjacques:2018pfv} reads (omitting the 
redundant $(KKK)_\parallel$ operator, and including also the trivial relations for the basis elements common to both bases for completeness)

\begin{align}
\label{eq:basismaplos_first}
\eta
=~&
\frac{8}{105}\operatorname{tr}\!\left[(\Pi^{[1]})^3\right]
-\frac{4}{35}\operatorname{tr}\!\left[(\Pi^{[1]})^2\right]
 \operatorname{tr}\Pi^{[1]}
+\frac{4}{105}\left(\operatorname{tr}\Pi^{[1]}\right)^3
\\[6pt]
&
+\frac{2}{5}\left((\Pi^{[1]})^2\right)_\parallel
+\frac{8}{35}\left((\Pi^{[1]})^2\right)_\parallel
 \operatorname{tr}\Pi^{[1]}
-\frac{16}{35}\left(\Pi^{[1]}\Pi^{[2]}\right)_\parallel
+\Pi^{[1]}_\parallel
\nonumber
\\[6pt]
&
+\frac{4}{35}\Pi^{[1]}_\parallel
 \operatorname{tr}\!\left[(\Pi^{[1]})^2\right]
-\frac{4}{35}\Pi^{[1]}_\parallel
 \left(\operatorname{tr}\Pi^{[1]}\right)^2
-\frac{2}{5}\Pi^{[2]}_\parallel
+\frac{8}{35}\Pi^{[3]}_\parallel\,,
\nonumber
\\[6pt]
\eta\delta
=~&
\frac{2}{5}\left((\Pi^{[1]})^2\right)_\parallel
 \operatorname{tr}\Pi^{[1]}
+\Pi^{[1]}_\parallel\operatorname{tr}\Pi^{[1]}
-\frac{2}{5}\Pi^{[2]}_\parallel
 \operatorname{tr}\Pi^{[1]}\,,
\\[6pt]
(KK)_\parallel
=~&
\displaystyle
\frac{\left(\operatorname{tr}\Pi^{[1]}\right)^2}{9}
+\left((\Pi^{[1]})^2\right)_\parallel
-\frac{2}{3}\Pi^{[1]}_\parallel
 \operatorname{tr}\Pi^{[1]}\,,
\\[6pt]
\eta^2
=~&
\frac{4}{5}\left((\Pi^{[1]})^2\right)_\parallel
 \Pi^{[1]}_\parallel
+\left(\Pi^{[1]}_\parallel\right)^2
-\frac{4}{5}\Pi^{[1]}_\parallel\Pi^{[2]}_\parallel\,,
\\[6pt]
\Pi^{[2]}_\parallel
=~&
\Pi^{[2]}_\parallel\,,
\\[6pt]
\delta\,\Pi^{[2]}_\parallel
=~&
\Pi^{[2]}_\parallel\operatorname{tr}\Pi^{[1]}\,,
\\[6pt]
(K\Pi^{[2]})_\parallel
=~&
\left(\Pi^{[1]}\Pi^{[2]}\right)_\parallel
-\frac{1}{3}\Pi^{[2]}_\parallel
 \operatorname{tr}\Pi^{[1]}\,,
\\[6pt]
\eta\,\Pi^{[2]}_\parallel
=~&
\Pi^{[1]}_\parallel\Pi^{[2]}_\parallel\,,
\\[6pt]
\Pi^{[3]}_\parallel
=~&
\Pi^{[3]}_\parallel\,,
\\[6pt]
\eta \operatorname{tr}\!\left[ KK\right]
=~&
\displaystyle
\Pi^{[1]}_\parallel
 \operatorname{tr}\!\left[(\Pi^{[1]})^2\right]
-\frac{1}{3}\Pi^{[1]}_\parallel
 \left(\operatorname{tr}\Pi^{[1]}\right)^2\,,
\\[6pt]
\eta\delta^2
=~&
\Pi^{[1]}_\parallel
 \left(\operatorname{tr}\Pi^{[1]}\right)^2\,,
\\[6pt]
\delta(KK)_\parallel
=~&
\displaystyle
\frac{\left(\operatorname{tr}\Pi^{[1]}\right)^3}{9}
+\left((\Pi^{[1]})^2\right)_\parallel
 \operatorname{tr}\Pi^{[1]}
-\frac{2}{3}\Pi^{[1]}_\parallel
 \left(\operatorname{tr}\Pi^{[1]}\right)^2\,,
\\[6pt]
\eta^2\delta
=~&
\left(\Pi^{[1]}_\parallel\right)^2
 \operatorname{tr}\Pi^{[1]}\,,
\\[6pt]
\eta(KK)_\parallel
=~&
\displaystyle
\left((\Pi^{[1]})^2\right)_\parallel
 \Pi^{[1]}_\parallel
+\frac{1}{9}\Pi^{[1]}_\parallel
 \left(\operatorname{tr}\Pi^{[1]}\right)^2
-\frac{2}{3}\left(\Pi^{[1]}_\parallel\right)^2
 \operatorname{tr}\Pi^{[1]}\,,
\\[6pt]
\eta^3
=~&
\left(\Pi^{[1]}_\parallel\right)^3\,.
\label{eq:basismaplos_last}
\end{align}

\subsection{Redshift-space distortions}\label{app:eft-rsd}

The mismatch between the local rest frame of the biased tracer and the observer induces redshift-space distortions (RSDs)
due to peculiar motion.
For a distant observer this can be taken into account in plane-parallel approximation by mapping the true comoving coordinate position ${\bf x}$
to an apparent separation ${\bf s}={\bf x}+v_z/(aH) \hat z$  which is displaced along the line-of-sight $\hat z$ according to the Doppler shift 
from peculiar velocity projected along the line of sight. Using the rescaled velocity ${\bf u} = {\bf v}/(-aHf)$, 
with $f(z)=d\ln D(z)/d\ln a$ being the growth rate, we have ${\bf s}={\bf x}-f u_z \hat z$.

For the Lyman-$\alpha$ forest, which has clustering properties that already depend intrinsically on the line-of-sight, redshift-space distortions 
induce additional dependencies, that are largely (but not completely~\cite{Ivanov:2023yla}) degenerate with those already captured by the 
bias operators. Despite this instrinsic dependence, we can make use of the fact that the total number of photons in a physical volume 
element is independent 
of the coordinate frame, 
requiring (see e.g.~ref.~\cite{Scoccimarro:2004tg})
\be
  (1+\delta_F^{(s)})d^3s=(1+\delta_F)d^3x\,.
\ee
In Fourier space this yields
\be
  \delta_F^{(s)}({\bf k}) = \int d^3x \, e^{-i{\bf k}{\bf x}}\left( e^{ifk_zu_z({\bf x})}\, (1+\delta_F({\bf x}))-1\right).
\ee
It is convenient to use a slight modification of eq.~\eqref{eq:baOa}, namely
\be\label{eq:baOasub}
  \delta_F({\bf x},z) = \sum_a b_a(z) ({\cal O}_a({\bf x},z)-\langle{\cal O}_a\rangle) + \text{stoch.\ terms}\,,
\ee
where we make explicit the subtraction of the operator average in order to ensure $\langle\delta_F\rangle=0$.
This can be seen as the zeroth step of bias renormalization~\cite{Assassi:2014fva,Bakx:2025cvu}, and it is usually implicitly understood that 
this subtraction in performed.
We can then write the bias expansion in redshift space as
\bea
  \delta_F^{(s)}({\bf k}) &=& \int d^3x \, e^{-i{\bf k}{\bf x}}(e^{ifk_zu_z({\bf x})}-1) + \sum_a b_a {\cal O}_a^{(s)}({\bf k})\nn\\
  &=& ifk_zu_z({\bf k})+\frac12 (ifk_z)^2 (u_z^2)_{\bf k} + \frac16 (if k_z)^3 (u_z^3)_{\bf k}+\dots
  + \sum_a b_a {\cal O}_a^{(s)}({\bf k})\,,
\eea
where
\bea
  {\cal O}_a^{(s)}({\bf k}) &\equiv& \int d^3x \, e^{-i{\bf k}{\bf x}}e^{ifk_zu_z({\bf x})}\,({\cal O}_a({\bf x})-\langle{\cal O}_a\rangle)\nn\\
  &=& {\cal O}_a({\bf k}) \!-\! \langle{\cal O}_a\rangle(2\pi)^3\delta_D({\bf k}) + ifk_z \left(u_z({\cal O}_a \!-\! \langle{\cal O}_a\rangle))\right)_{\bf k}\nn\\
  &&+\frac12 (ifk_z)^2 \left(u_z^2({\cal O}_a \!-\! \langle{\cal O}_a\rangle))\right)_{\bf k}+\dots
\eea
or equivalently in position space
\bea\label{eq:dFs}
  \delta_F^{(s)}({\bf x})
  &=& f\nabla_zu_z+\frac12 f^2 \nabla_z^2 (u_z^2)+ \frac16 f^3 \nabla_z^3 (u_z^3) +\dots
  + \sum_a b_a {\cal O}_a^{(s)}({\bf x})\,,\\
  {\cal O}_a^{(s)}({\bf x})
  &=& {\cal O}_a({\bf x})\!-\!\langle{\cal O}_a\rangle +f\nabla_z \left(u_z({\cal O}_a \!-\! \langle{\cal O}_a\rangle))\right)\nn \\
  &&+\frac12 f^2 \nabla_z^2 \left(u_z^2({\cal O}_a \!-\! \langle{\cal O}_a\rangle))\right)+\dots
\eea
Here we kept all RSD mapping terms needed up to third order, i.e.~relevant for the one-loop power spectrum, while the ellipsis denotes
higher order contributions. All terms are evaluated at position ${\bf x}$.

In the context of the Lyman-$\alpha$ flux, the observable itself depends on the line-of-sight, manifested in the
appearance of the extra $\hat z$-dependent bias operators in the operator basis \eqref{eq:Olist}, \eqref{eq:Olist3rdOrderForPOneLoop} 
and \eqref{eq:Olist3rdOrder}. Thus, if the extra RSD terms are linearly dependent
on the already existing bias operators, one may absorb their (known) coefficient into the (unknown) coefficients of the line-of-sight dependent 
biases~\cite{Ivanov:2023yla}.

Using that all operators built from the velocity gradient tensor $\nabla_i{\bf u}_j$ are linearly dependent with the set of operators constructed 
from the $\Pi$-basis (see e.g.~\cite{Assassi:2014fva,Desjacques:2018pfv,Bakx:2025cvu}), we conclude that all contributions involving at 
least one derivative acting on each $u_z$ are degenerate. At linear level this includes $\nabla_z u_z$, which (at this order) is trivially 
degenerate with $\hat z_i\hat z_j\Pi^{[1]}_{ij}$. Beyond linear order $\nabla_z u_z=\eta$ can be expressed as a linear combination of the 
bias operators from eqs.~(\ref{eq:Olist}, \ref{eq:Olist3rdOrderForPOneLoop}, \ref{eq:Olist3rdOrder}), see~eqs.~\eqref{eq:basismaplos_first} -- \eqref{eq:basismaplos_last} for the 
explicit expression.

Since the RSD corrections come with unambiguously fixed coefficients, it is nevertheless alternatively possible to retain all of them, including 
those that are degenerate with line-of-sight dependent biases. We follow this approach for all expressions in this appendix for generality, 
while adopting a simplified treatment in our numerical analysis of the 1D power spectrum (see main text for details).

Overall, including RSD amounts to using the modified bias kernels derived from the last line in~\eqref{eq:dFs}, and adding an additional 
`bias operator' with fixed bias coefficient (being the generalized `Kaiser' term from the first line in~\eqref{eq:dFs}, which needs to be treated 
separately, see below). At first and second order, for each of the bias
operators ${\cal O}_a$ (excluding the `unit-operator', see below) the RSD kernels are obtained from those in real space via
\bea
  K_a^{(1,s)}({\bf k}) &=&   K_a^{(1)}({\bf k}) \\
  K_a^{(2,s)}({\bf k}_1,{\bf k}_2) &=&   K_a^{(2)}({\bf k}_1,{\bf k}_2)+f\,({\bf k}_1+{\bf k}_2)_z\frac12\left(\frac{k_{1z}}{k_1^2}K_a^{(1)}({\bf k}_2)+(1\leftrightarrow 2)\right)\,.
\eea
At first and second order, there is no difference between bare and renormalized kernels.
At third order, the renormalized kernel entering $P^\text{1L}$ according to the `leading-gradient renormalization scheme' 
from~\cite{Assassi:2014fva,Desjacques:2018pfv,Bakx:2025cvu} is in redshift-space given by
\be
  K_{[a]}^{(3,s)}({\bf k},{\bf q},-{\bf q},z) \equiv K_{a}^{(3,s)}({\bf k},{\bf q},-{\bf q},z) - K_{a}^{(3,s)}({\bf k},{\bf q},-{\bf q},z)\big|_{q\to\infty}\,,
\ee
with `bare' kernel
\bea
   K_{a}^{(3,s)}({\bf k}_1,{\bf k}_2,{\bf k}_3) &=&   K_a^{(3)}({\bf k}_1,{\bf k}_2,{\bf k}_3)\nn\\
   && {} +   f\, k_z\, \frac13\left(\frac{k_{1z}}{k_1^2}K_a^{(2)}({\bf k}_2,{\bf k}_3)\big|_\text{sub} + \frac{k_{12z}G_2({\bf k}_1,{\bf k}_2)}{k_{12}^2}K_a^{(1)}({\bf k}_3) + 2\,\text{perm}\right)\nn\\
   && {} + \frac12 f^2\, k_z^2\, \frac13\left(\frac{k_{1z}}{k_1^2}\frac{k_{2z}}{k_2^2}K_a^{(1)}({\bf k}_3) + 2\,\text{perm}\right)\,,
\eea
where ${\bf k}=\sum_i{\bf k}_i$ and ${\bf k}_{12}={\bf k}_1+{\bf k}_2$, etc. Furthermore, the subtraction of the operator expectation value 
in~\eqref{eq:dFs} amounts to setting to zero any contribution from kernels $K_a^{(n)}$ evaluated with wavenumber arguments that sum up 
to zero (`tadpoles', see appendix A in ref.~\cite{Garny:2022kbk}). In the present case, this amounts to
\be
  K_a^{(2)}({\bf k}_2,{\bf k}_3)\big|_\text{sub} =
  \left\{
    \begin{array}{ll}
       K_a^{(2)}({\bf k}_2,{\bf k}_3) & {\bf k}_2+{\bf k}_3\not= 0\,,\\
       0 & {\bf k}_2+{\bf k}_3= 0\,.
    \end{array}
  \right.
\ee
In addition, the contributions from the first line in eq.~\eqref{eq:dFs} need to be added, which contain the Kaiser term at linear order. They can 
be formally seen as the contribution from the unit `operator' in the total flux density $1+\delta_F$ transformed to redshift space,
and have no free coefficients. We can formally account for them by treating them as an additional operator 
${\cal O}_0=\text{unit-operator}\equiv 1$ with fixed `bias' $b_0=1$ in the sum over operators $a,b$ in the one-loop power 
spectrum~\eqref{eq:PF3D}. Its kernels in redshift space are then derived from the expression 
${\cal O}_0^{(s)}=f\nabla_zu_z+\frac12 f^2 \nabla_z^2 (u_z^2)+ \frac16 f^3 \nabla_z^3 (u_z^3)+\dots$, and the velocity kernels entering via 
$u_z=\nabla_z\theta/\nabla^2$. Note that the real-space kernels of the unit-operator all vanish, but it has non-trivial redshift-space kernels 
starting already from linear order.

\subsection{Kernels}\label{app_eft-kernels}

Here we provide all kernels required to compute the one-loop power spectrum of a line-of-sight dependent biased tracer in redshift space in 
EdS approximation. The real-space expressions are recovered when setting the growth-rate $f$ to zero.

At linear order the only non-zero kernels at leading gradient order are $K_a^{(1,s)}({\bf k})=1,\mu^2,f\mu^2$ for 
${\cal O}_a={\rm tr}(\Pi^{[1]}),\Pi^{[1]}_\parallel,1$, respectively, where $1$ is the unit operator.
Its linear kernel corresponds to the Kaiser term, which is degenerate with the $\Pi^{[1]}_\parallel$ operator for line-of-sight dependent biased 
tracers. The linear kernels are identical in the alternative basis ${\cal O}_a=\delta,\eta,1$. Next-to leading gradient operators are required 
only in linear order for the one-loop power spectrum.
Their linear kernels are $K_{a_2}^{(1,s)}({\bf k})=-k^2,-\mu^2k^2,-\mu^4k^2$ for 
${\cal O}_{a_2}=\nabla^2{\rm tr}(\Pi^{[1]}),\nabla^2\Pi^{[1]}_\parallel,\nabla_z^2\Pi^{[1]}_\parallel$, respectively. These kernels are again 
identical to those for the alternative basis ${\cal O}_{a_2}=\nabla^2\delta,\nabla^2\eta,\nabla_z^2\eta$.

\begin{table}[t!]
\centering
\scriptsize
\setlength{\tabcolsep}{5pt}
\renewcommand{\arraystretch}{1.5}
\begin{tabular}{|c|c|}
\hline
Operator & $K_a^{(2,s)}(\mathbf{k}-\mathbf{q},\mathbf{q})$ \\
\hline
$\operatorname{tr}\Pi^{[1]}$ &
$\displaystyle
\frac{k^2\left(
7\mu\mu_qfk+3q-10\cos^2\theta\,q+7\mu^2fq
+7\cos\theta(k-2\mu\mu_qfq)
\right)}
{14q(k^2-2\cos\theta\,kq+q^2)}
$ \\
\hline
$\operatorname{tr}\left[(\Pi^{[1]})^2\right]$ &
$\displaystyle
\frac{(-\cos\theta\,k+q)^2}
{k^2-2\cos\theta\,kq+q^2}
$ \\
\hline
$\left(\operatorname{tr}\Pi^{[1]}\right)^2$ & $1$ \\
\hline
$\Pi^{[1]}_\parallel$ &
$\displaystyle
\frac{\mu^2k^2\left(
7\cos\theta\,k+7\mu\mu_qfk-10\cos^2\theta\,q
+(3-7\mu_q^2f)q
\right)}
{14q(k^2-2\cos\theta\,kq+q^2)}
$ \\
\hline
$\Pi^{[1]}_\parallel\operatorname{tr}\Pi^{[1]}$ &
$\displaystyle
\frac12\left(
\mu_q^2+
\frac{(\mu k-\mu_q q)^2}
{k^2-2\cos\theta\,kq+q^2}
\right)
$ \\
\hline
$\left((\Pi^{[1]})^2\right)_\parallel$ &
$\displaystyle
\frac{\mu_q(-\cos\theta\,k+q)(-\mu k+\mu_q q)}
{k^2-2\cos\theta\,kq+q^2}
$ \\
\hline
$\Pi^{[2]}_\parallel$ &
$\displaystyle
-\frac{
5(-1+\cos^2\theta)\mu^2k^2
+7\mu_q^2(\cos\theta\,k-q)q
+7\mu\mu_qk(-\cos\theta\,k+q)
}
{7(k^2-2\cos\theta\,kq+q^2)}
$ \\
\hline
$\left(\Pi^{[1]}_\parallel\right)^2$ &
$\displaystyle
\frac{\mu_q^2(\mu k-\mu_q q)^2}
{k^2-2\cos\theta\,kq+q^2}
$ \\
\hline
$1$ &
$\displaystyle
\frac{\mu^2fk^2\left(
7\cos\theta\,k+7\mu\mu_qfk-6\cos^2\theta\,q
-(1+7\mu_q^2f)q
\right)}
{14q(k^2-2\cos\theta\,kq+q^2)}
$ \\
\hline
\end{tabular}
\caption{Kernels $K_a^{(2,s)}(\mathbf{k}-\mathbf{q},\mathbf{q})$ in redshift space for all line-of-sight dependent leading-gradient bias operators  contributing at second order in perturbation theory, in the $\Pi$-basis.}
\label{tab:k2-kernel}
\end{table}

\begin{table}[htbp]
\centering
\scriptsize
\setlength{\tabcolsep}{5pt}
\renewcommand{\arraystretch}{1.5}
\begin{tabular}{|c|c|}
\hline
Operator & $K_a^{(2,s)}(\mathbf{k}-\mathbf{q},\mathbf{q})$ \\
\hline
$\delta$ &
$\displaystyle
\frac{k^2\left(7\mu\mu_q f k+3q-10\cos^2\theta\,q+7\mu^2fq
+7\cos\theta(k-2\mu\mu_qfq)\right)}
{14q(k^2-2\cos\theta\,kq+q^2)}
$ \\
\hline
$\delta^2$ & $1$ \\
\hline
$\mathcal{G}_2$ &
$\displaystyle\frac{(-1+\cos^2\theta)k^2}
{k^2-2\cos\theta\,kq+q^2}$ \\
\hline
$\eta$ &
$\displaystyle
\frac{\mu^2 k^2
\left(7\cos\theta\,k+7\mu\mu_qfk-6\cos^2\theta\,q
-(1+7\mu_q^2f)q\right)}
{14q(k^2-2\cos\theta\,kq+q^2)}
$ \\
\hline
$\eta\delta$ &
$\displaystyle\frac12\left(\mu_q^2+
\frac{(\mu k-\mu_q q)^2}
{k^2-2\cos\theta\,kq+q^2}\right)$ \\
\hline
$(KK)_\parallel$ &
$\displaystyle
\frac{
(1-3\mu^2+9\cos\theta\,\mu\mu_q-3\mu_q^2)k^2
-(3\mu\mu_q+\cos\theta(2+3\mu_q^2))kq
+(1+3\mu_q^2)q^2
}
{9(k^2-2\cos\theta\,kq+q^2)}
$ \\
\hline
$\eta^2$ &
$\displaystyle\frac{\mu_q^2(\mu k-\mu_q q)^2}
{k^2-2\cos\theta\,kq+q^2}$ \\
\hline
$\Pi^{[2]}_\parallel$ &
$\displaystyle
-\frac{
5(-1+\cos^2\theta)\mu^2k^2
+7\mu_q^2(\cos\theta\,k-q)q
+7\mu\mu_qk(-\cos\theta\,k+q)
}
{7(k^2-2\cos\theta\,kq+q^2)}
$ \\
\hline
$1$ &
$\displaystyle
\frac{\mu^2fk^2
\left(7\cos\theta\,k+7\mu\mu_qfk-6\cos^2\theta\,q
-(1+7\mu_q^2f)q\right)}
{14q(k^2-2\cos\theta\,kq+q^2)}
$ \\
\hline
\end{tabular}
\caption{As table~\ref{tab:k2-kernel}, but using the alternative bias basis.}
\label{tab:k2-kernel-alt}
\end{table}

\begin{table}[htbp]
\centering
\scriptsize
\setlength{\tabcolsep}{4pt}
\renewcommand{\arraystretch}{1.5}
\begin{tabular}{|c|p{0.78\textwidth}|}
\hline
Operator &
$K_{[a]}^{(3,s)}(\mathbf{k},\mathbf{q},-\mathbf{q})\times ({\bf k}-{\bf q})^2({\bf k}+{\bf q})^2$ \\
\hline

$\operatorname{tr}\Pi^{[1]}$ &
$\displaystyle
-\frac{k^2}{126q^2}
\left[
\begin{aligned}
&-24c^3\mu\mu_q f q^2(7k^2+3q^2)
-4c^4(19k^2q^2+7q^4)\\
&+6c\mu\mu_q f(7k^4+14k^2q^2+19q^4)\\
&+c^2\left(
21k^4+4(11+3\mu^2f(3-7\mu_q^2f))k^2q^2
+(59+36\mu^2f)q^4
\right)\\
&+(k^2+q^2)\left(
-10q^2+3\mu^2f(-12q^2+7\mu_q^2f(k^2+q^2))
\right)
\end{aligned}
\right]
$ \\
\hline

$\operatorname{tr}\left[(\Pi^{[1]})^2\right]$ &
$\displaystyle
-\frac{20}{21}(-1+c^2)^2k^2(k^2+q^2)
$ \\
\hline

$\left(\operatorname{tr}\Pi^{[1]}\right)^2$ & $0$ \\
\hline

$\operatorname{tr}(\Pi^{[1]}\Pi^{[2]})$ &
$\displaystyle
-\frac{10}{21}(-1+c^2)^2k^2(k^2+q^2)
$ \\
\hline

$\Pi^{[1]}_\parallel$ &
$\displaystyle
-\frac{\mu k^2}{126q^2}
\left[
\begin{aligned}
&48c(-1+c^2)\mu_q^3fq^4
-6c\mu^2\mu_q f
\left(-7k^4+2(3+4c^2)k^2q^2-7q^4\right)\\
&+21\mu^3\mu_q^2f^2
\left(k^4+2(1-2c^2)k^2q^2+q^4\right)\\
&+\mu\left(
2(-5+42\mu_q^2f)q^2(k^2+q^2)
-4c^4(19k^2q^2+7q^4)\right.\\
&\qquad\left.
+c^2\left(
21k^4+4(11-21\mu_q^2f)k^2q^2
+(59-84\mu_q^2f)q^4
\right)
\right)
\end{aligned}
\right]
$ \\
\hline

$\Pi^{[1]}_\parallel\operatorname{tr}\Pi^{[1]}$ &
$\displaystyle
-\frac{10}{21}(-1+c^2)k^2
\left[
-4c\mu\mu_q q^2+\mu^2(k^2+q^2)
-\mu_q^2\left(k^2+(1-4c^2)q^2\right)
\right]
$ \\
\hline

$\left((\Pi^{[1]})^2\right)_\parallel$ &
$\displaystyle
-\frac{20}{21}(-1+c^2)\mu_q k^2
\left[
c\mu(k^2-q^2)
-\mu_q\left(k^2+(1-2c^2)q^2\right)
\right]
$ \\
\hline

$\Pi^{[2]}_\parallel$ &
$\displaystyle
\frac{4}{63}(-1+c^2)k^2
\left[
\begin{aligned}
&-15c\mu^3\mu_qfk^2
+12\mu_q^2\left(k^2+(1-2c^2)q^2\right)\\
&-15c\mu\mu_q\left(k^2+(-1+\mu_q^2f)q^2\right)\\
&+\mu^2\left(
(-10+13c^2+15\mu_q^2f)k^2
+(-10+7c^2+15\mu_q^2f)q^2
\right)
\end{aligned}
\right]
$ \\
\hline

$\left(\Pi^{[1]}_\parallel\right)^2$ &
$\displaystyle
-\frac{20}{21}(-1+c^2)\mu_q^2 k^2
\left[
-4c\mu\mu_q q^2+\mu^2(k^2+q^2)
-\mu_q^2\left(k^2+(1-4c^2)q^2\right)
\right]
$ \\
\hline

$\Pi^{[2]}_\parallel\operatorname{tr}\Pi^{[1]}$ &
$\displaystyle
-\frac{10}{21}(-1+c^2)k^2
\left[
-4c\mu\mu_q q^2+\mu^2(k^2+q^2)
-\mu_q^2\left(k^2+(1-4c^2)q^2\right)
\right]
$ \\
\hline

$(\Pi^{[1]}\Pi^{[2]})_\parallel$ &
$\displaystyle
-\frac{10}{21}(-1+c^2)\mu_q k^2
\left[
c\mu(k^2-q^2)
-\mu_q\left(k^2+(1-2c^2)q^2\right)
\right]
$ \\
\hline

$\Pi^{[1]}_\parallel\Pi^{[2]}_\parallel$ &
$\displaystyle
-\frac{10}{21}(-1+c^2)\mu_q^2 k^2
\left[
-4c\mu\mu_q q^2+\mu^2(k^2+q^2)
-\mu_q^2\left(k^2+(1-4c^2)q^2\right)
\right]
$ \\
\hline

$1$ &
$\displaystyle
-\frac{\mu^2fk^2}{42q^2}
\left[
\begin{aligned}
&-32c^3\mu\mu_q f k^2q^2
-4c^4(5k^2q^2+q^4)\\
&+2c\mu\mu_q f(7k^4+2k^2q^2+7q^4)\\
&+c^2\left(
7k^4-4(-1+\mu_q^2f(3+7\mu^2f))k^2q^2
+3(3-4\mu_q^2f)q^4
\right)\\
&+(k^2+q^2)\left(
2(1+6\mu_q^2f)q^2
+7\mu^2\mu_q^2f^2(k^2+q^2)
\right)
\end{aligned}
\right]
$ \\
\hline
\end{tabular}
\caption{Third-order kernels $K_{[a]}^{(3,s)}({\bf k},{\bf q},-{\bf q})$ in redshift space for all line-of-sight dependent bias operators entering $P^\text{1L}$, within the $\Pi$-basis.}
\label{tab:k3-kernel}
\end{table}

\begin{table}[t!]
\centering
\scriptsize
\renewcommand{\arraystretch}{1.5}
\begin{tabular}{|c|p{0.78\textwidth}|}
\hline
\text{Operator} &
\(\displaystyle K_{[a]}^{(3,s)}(\mathbf{k},\mathbf{q},-\mathbf{q})\times ({\bf k}-{\bf q})^2({\bf k}+{\bf q})^2\) \\
\hline
\(\delta\) &
\(\displaystyle
-\frac{k^2}{126q^2}
\left[
\begin{aligned}
&-24c^3\mu\mu_q f q^2(7k^2+3q^2)
-4c^4(19k^2q^2+7q^4)\\
&+6c\mu\mu_q f(7k^4+14k^2q^2+19q^4)\\
&+c^2\left(
21k^4+4(11+3\mu^2f(3-7\mu_q^2f))k^2q^2
+(59+36\mu^2f)q^4
\right)\\
&+(k^2+q^2)\left(
-10q^2+3\mu^2f(-12q^2+7\mu_q^2f(k^2+q^2))
\right)
\end{aligned}
\right]
\) \\
\hline
\(\delta^2\) & \(0\) \\
\hline
\({\cal G}_2\) &
\(\displaystyle
-\frac{20}{21}(c^2-1)^2k^2(k^2+q^2)
\) \\
\hline
\(\Gamma_3\) &
\(\displaystyle
-\frac{8}{21}(c^2-1)^2k^2(k^2+q^2)
\) \\
\hline
\(\eta\) &
\(\displaystyle
-\frac{\mu^2 k^2}{42q^2}
\left[
\begin{aligned}
&-32c^3\mu\mu_q f k^2q^2
-4c^4(5k^2q^2+q^4)\\
&+2c\mu\mu_q f(7k^4+2k^2q^2+7q^4)\\
&+c^2\left(
7k^4-4(-1+\mu_q^2f(3+7\mu^2f))k^2q^2
+3(3-4\mu_q^2f)q^4
\right)\\
&+(k^2+q^2)\left(
2(1+6\mu_q^2f)q^2
+7\mu^2\mu_q^2f^2(k^2+q^2)
\right)
\end{aligned}
\right]
\) \\
\hline
\(\eta\delta\) &
\(\displaystyle
-\frac{2}{7}(c^2-1)k^2
\left[
\begin{aligned}
&-4c\mu\mu_q q^2+\mu^2(k^2+q^2)\\
&-\mu_q^2\left(k^2+(1-4c^2)q^2\right)
\end{aligned}
\right]
\) \\
\hline
\((KK)_\parallel\) &
\(\displaystyle
\frac{20}{63}(c^2-1)k^2
\left[
\begin{aligned}
&\mu^2(k^2+q^2)
-c\mu\mu_q(3k^2+q^2)\\
&+2\mu_q^2\left(k^2+(1-c^2)q^2\right)
\end{aligned}
\right]
\) \\
\hline
\(\eta^2\) &
\(\displaystyle
-\frac{4}{7}(c^2-1)\mu_q^2 k^2
\left[
\begin{aligned}
&-4c\mu\mu_q q^2+\mu^2(k^2+q^2)\\
&-\mu_q^2\left(k^2+(1-4c^2)q^2\right)
\end{aligned}
\right]
\) \\
\hline
\(\Pi^{[2]}_\parallel\) &
\(\displaystyle
\frac{4}{63}(c^2-1)k^2
\left[
\begin{aligned}
&-15c\mu^3\mu_q f k^2
+12\mu_q^2\left(k^2+(1-2c^2)q^2\right)\\
&-15c\mu\mu_q\left(k^2+(-1+\mu_q^2f)q^2\right)\\
&+\mu^2\left(
(-10+13c^2+15\mu_q^2f)k^2
+(-10+7c^2+15\mu_q^2f)q^2
\right)
\end{aligned}
\right]
\) \\
\hline
\(\delta\Pi^{[2]}_\parallel\) &
\(\displaystyle
-\frac{10}{21}(c^2-1)k^2
\left[
\begin{aligned}
&-4c\mu\mu_q q^2+\mu^2(k^2+q^2)\\
&-\mu_q^2\left(k^2+(1-4c^2)q^2\right)
\end{aligned}
\right]
\) \\
\hline
\((K\Pi^{[2]})_\parallel\) &
\(\displaystyle
\frac{10}{63}(c^2-1)k^2
\left[
\begin{aligned}
&\mu^2(k^2+q^2)
-c\mu\mu_q(3k^2+q^2)\\
&+2\mu_q^2\left(k^2+(1-c^2)q^2\right)
\end{aligned}
\right]
\) \\
\hline
\(\eta\Pi^{[2]}_\parallel\) &
\(\displaystyle
-\frac{10}{21}(c^2-1)\mu_q^2 k^2
\left[
\begin{aligned}
&-4c\mu\mu_q q^2+\mu^2(k^2+q^2)\\
&-\mu_q^2\left(k^2+(1-4c^2)q^2\right)
\end{aligned}
\right]
\) \\
\hline
\(1\) &
\(\displaystyle
-\frac{\mu^2 f k^2}{42q^2}
\left[
\begin{aligned}
&-32c^3\mu\mu_q f k^2q^2
-4c^4(5k^2q^2+q^4)\\
&+2c\mu\mu_q f(7k^4+2k^2q^2+7q^4)\\
&+c^2\left(
7k^4-4(-1+\mu_q^2f(3+7\mu^2f))k^2q^2
+3(3-4\mu_q^2f)q^4
\right)\\
&+(k^2+q^2)\left(
2(1+6\mu_q^2f)q^2
+7\mu^2\mu_q^2f^2(k^2+q^2)
\right)
\end{aligned}
\right]
\) \\
\hline
\end{tabular}
\caption{As table~\ref{tab:k3-kernel}, but for the alternative bias basis.}
\label{tab:K3-kernel-alt}
\end{table}

The second-order kernels for all leading-gradient bias operators \eqref{eq:Olist} starting at linear or second order in perturbation theory are 
given in table~\ref{tab:k2-kernel} in the $\Pi$-basis, and in table~\ref{tab:k2-kernel-alt} for the alternative basis.
The corresponding (renormalized) third-order kernels are given in table~\ref{tab:k3-kernel} in the $\Pi$-basis and in 
table~\ref{tab:k2-kernel-alt} for the alternative basis, respectively.
We provide the third-order kernels for all bias operators \eqref{eq:Olist}, \eqref{eq:Olist3rdOrderForPOneLoop} entering the one-loop power 
spectrum. The additional third-order operators \eqref{eq:Olist3rdOrder} yield redundant contributions when inserted in $P^\text{1L}$. We 
note that for all operators in \eqref{eq:Olist3rdOrder} except for the last one (being $\Pi_\parallel^{[3]}$) this can be seen by computing their 
renormalized kernels, which vanish identically. For $\Pi_\parallel^{[3]}$, on the other hand, the third-order kernel evaluated for the 
momentum configuration entering the one-loop power spectrum can be expressed as a linear combination of those of other third-order 
operators (after averging over the angles of the vector ${\bf q}$).

We use the notation $\mu={\bf k}\cdot\hat z/k$, $\mu_q={\bf q}\cdot\hat z/q$ and $c\equiv \cos\theta={\bf k}\cdot{\bf q}/(kq)$.

\subsection{One-loop renormalization constants}\label{app:eft-sab1L}

Here we provide all one-loop renormalization coefficients $s_{ab}^\text{1L}$  and $s_{ab_2}^\text{1L}$ (see table~\ref{tab:sab1L} for the 
$\Pi$-basis and table~\ref{tab:sab1L-alt} for the alternative basis) contributing to line-of-sight dependent bias operators in redshift space, 
accounting for deterministic bias renormalization at one-loop order as defined in~\eqref{eq:K3hard}.
These coefficients also furnish the anomalous dimension matrix elements of the bias renormalization group equations (see, 
e.g.,~ref.~\cite{Bakx:2026rmd}). This analysis serves as a check that the basis of line-of-sight-dependent bias operators is closed under 
renormalization to the order required for the one-loop power spectrum, up to next-to leading gradient order.

We highlight that the leading-gradient contributions ($s_{ab}^\text{1L}$) are identical in real and redshift-space. In contrast, the 
renormalization of bias operators ${\cal O}_a$ by next-to leading gradient operators 
${\cal O}_{b_2}=\nabla^2{\rm tr}(\Pi^{[1]}),\nabla^2\Pi^{[1]}_\parallel,\nabla_z^2\Pi^{[1]}_\parallel$ (commonly referred to as ``counterterms'' 
in this context) is distinct in real and redshift space. This can be seen by observing a dependence of the coefficients $s_{ab_2}^\text{1L}$ on 
the growth rate $f$. The real-space result is recovered for $f\to 0$. The additional $f$-dependent contributions correspond to redshift-space 
counterterms. For line-of-sight dependent bias operators ${\cal O}_a$, the coefficients $s_{ab_2}^\text{1L}$ can be non-zero for line-of-sight 
dependent counterterms ${\cal O}_{b_2}=\nabla^2\Pi^{[1]}_\parallel,\nabla_z^2\Pi^{[1]}_\parallel$ even in real space. In contrast, for the 
commonly used bias operators ${\cal O}_a$ that do not depend explicitly on $\hat z$, the corresponding $s_{ab_2}^\text{1L}$ can be non-
zero only in redshift space.

Note that (in contrast to galaxy bias) transforming to redshift space does not require introducing any additional counterterm operators 
${\cal O}_{b_2}$ beyond those that are included anyways for line-of-sight dependent biased tracers.

\begin{table}[htbp]
\centering
\scriptsize
\renewcommand{\arraystretch}{1.3}
\begin{tabular}{|c|cc|ccc|}
\hline
\multicolumn{1}{|c|}{}
& \multicolumn{2}{c|}{\(s_{ab}^\text{1L}\)}
& \multicolumn{3}{c|}{\(s_{ab_2}^\text{1L}\)}
\\
\hline
\text{Operator}
& \(\operatorname{tr}\Pi^{[1]}\)
& \(\Pi^{[1]}_\parallel\)
& \(\nabla^2\operatorname{tr}\Pi^{[1]}\)
& \(\nabla^2\Pi^{[1]}_\parallel\)
& \(\nabla_z^2\Pi^{[1]}_\parallel\)
\\
\hline
\(\operatorname{tr}\Pi^{[1]}\)
& \(0\) & \(0\) & \(\frac{61}{630}\) & \(\frac{1}{630}\left(-6 f+105 f^2\right)\) & \(0\)
\\
\(\operatorname{tr}\!\left[(\Pi^{[1]})^2\right]\)
& \(\frac{68}{21}\) & \(0\) & \(\frac{32}{21}\) & \(0\) & \(0\)
\\
\(\left(\operatorname{tr}\Pi^{[1]}\right)^2\)
& \(\frac{68}{21}\) & \(0\) & \(0\) & \(0\) & \(0\)
\\
\(\left(\operatorname{tr}\Pi^{[1]}\right)^3\)
& \(3\) & \(0\) & \(0\) & \(0\) & \(0\)
\\
\(\operatorname{tr}\!\left[(\Pi^{[1]})^2\right]\operatorname{tr}\Pi^{[1]}\)
& \(\frac{5}{3}\) & \(0\) & \(0\) & \(0\) & \(0\)
\\
\(\operatorname{tr}\!\left[(\Pi^{[1]})^3\right]\)
& \(1\) & \(0\) & \(0\) & \(0\) & \(0\)
\\
\(\operatorname{tr}\!\left(\Pi^{[1]}\Pi^{[2]}\right)\)
& \(\frac{41}{21}\) & \(0\) & \(\frac{16}{21}\) & \(0\) & \(0\)
\\
\(\Pi^{[1]}_\parallel\)
& \(0\) & \(0\) & \(0\) & \(\frac{427+1776 f}{4410}\) & \(\frac{582 f+735 f^2}{4410}\)
\\
\(\Pi^{[1]}_\parallel\operatorname{tr}\Pi^{[1]}\)
& \(\frac{94}{105}\) & \(\frac{58}{105}\) & \(\frac{8}{49}\) & \(-\frac{24}{49}\) & \(0\)
\\
\(\left((\Pi^{[1]})^2\right)_\parallel\)
& \(\frac{94}{105}\) & \(\frac{58}{105}\) & \(\frac{80}{147}\) & \(-\frac{16}{147}\) & \(0\)
\\
\(\Pi^{[2]}_\parallel\)
& \(\frac{26}{35}\) & \(\frac{22}{35}\) & \(\frac{64}{147}\) & \(-\frac{32 (76-30 f)}{2205}\) & \(-\frac{32 f}{147}\)
\\
\(\left(\Pi^{[1]}_\parallel\right)^2\)
& \(\frac{24}{49}\) & \(\frac{116}{245}\) & \(\frac{40}{147}\) & \(-\frac{32}{147}\) & \(\frac{8}{441}\)
\\
\(\Pi^{[1]}_\parallel\operatorname{tr}\!\left[(\Pi^{[1]})^2\right]\)
& \(\frac{2}{15}\) & \(\frac{19}{15}\) & \(0\) & \(0\) & \(0\)
\\
\(\Pi^{[1]}_\parallel\left(\operatorname{tr}\Pi^{[1]}\right)^2\)
& \(\frac{2}{3}\) & \(1\) & \(0\) & \(0\) & \(0\)
\\
\(\left((\Pi^{[1]})^2\right)_\parallel\operatorname{tr}\Pi^{[1]}\)
& \(\frac{1}{3}\) & \(\frac{2}{3}\) & \(0\) & \(0\) & \(0\)
\\
\(\Pi^{[2]}_\parallel\operatorname{tr}\Pi^{[1]}\)
& \(\frac{5}{7}\) & \(\frac{10}{21}\) & \(\frac{8}{49}\) & \(-\frac{24}{49}\) & \(0\)
\\
\(\left(\Pi^{[1]}\Pi^{[2]}\right)_\parallel\)
& \(\frac{47}{105}\) & \(\frac{64}{105}\) & \(\frac{40}{147}\) & \(-\frac{8}{147}\) & \(0\)
\\
\(\Pi^{[3]}_\parallel\)
& \(\frac{59}{105}\) & \(\frac{58}{105}\) & \(\frac{52}{147}\) & \(-\frac{2116}{2205}\) & \(0\)
\\
\(\left(\Pi^{[1]}_\parallel\right)^3\)
& \(0\) & \(\frac{11}{15}\) & \(0\) & \(0\) & \(0\)
\\
\(\left(\Pi^{[1]}_\parallel\right)^2\operatorname{tr}\Pi^{[1]}\)
& \(\frac{1}{5}\) & \(\frac{2}{3}\) & \(0\) & \(0\) & \(0\)
\\
\(\Pi^{[1]}_\parallel\Pi^{[2]}_\parallel\)
& \(\frac{12}{49}\) & \(\frac{419}{735}\) & \(\frac{20}{147}\) & \(-\frac{16}{147}\) & \(\frac{4}{441}\)
\\
\(\left(\Pi^{[1]}_\parallel\right)^3\)
& \(0\) & \(\frac{3}{5}\) & \(0\) & \(0\) & \(0\)
\\
\(1\)
& \(0\) & \(0\) & \(0\) & \(\frac{1}{210} f (63+48 f)\) & \(\frac{1}{210} f \left(46 f+35 f^2\right)\)
\\
\hline
\end{tabular}
\caption{One-loop renormalization constants for all leading-gradient line-of-sight dependent bias operators ${\cal O}_a$ up to third order in 
perturbation theory, including renormalization by leading-gradient (\(s_{ab}^\text{1L}\)) and next-to-leading gradient (\(s_{ab_2}^\text{1L}\)) 
operators ${\cal O}_b={\rm tr}(\Pi^{[1]}),\Pi^{[1]}_\parallel$ and 
${\cal O}_{b_2}=\nabla^2{\rm tr}(\Pi^{[1]}),\nabla^2\Pi^{[1]}_\parallel,\nabla_z^2\Pi^{[1]}_\parallel$, respectively.}
\label{tab:sab1L}
\end{table}

\begin{table}[htbp]
\centering
\scriptsize
\renewcommand{\arraystretch}{1.3}
\begin{tabular}{|c|cc|ccc|}
\hline
\multicolumn{1}{|c|}{}
& \multicolumn{2}{c|}{\(s_{ab}^\text{1L}\)}
& \multicolumn{3}{c|}{\(s_{ab_2}^\text{1L}\)}
\\
\hline
\text{Operator}
& \(\delta\)
& \(\eta\)
& \(\nabla^2\delta\)
& \(\nabla^2\eta\)
& \(\nabla_z^2\eta\)
\\
\hline
\(\delta\)
& \(0\) & \(0\) & \(\frac{61}{630}\) & \(\frac{1}{630}(-6f+105f^2)\) & \(0\)
\\
\(\delta^2\)
& \(\frac{68}{21}\) & \(0\) & \(0\) & \(0\) & \(0\)
\\
\({\cal G}_2\)
& \(0\) & \(0\) & \(\frac{32}{21}\) & \(0\) & \(0\)
\\
\(\delta^3\)
& \(3\) & \(0\) & \(0\) & \(0\) & \(0\)
\\
\({\cal G}_2\delta\)
& \(-\frac{4}{3}\) & \(0\) & \(0\) & \(0\) & \(0\)
\\
\({\cal G}_3\)
& \(0\) & \(0\) & \(0\) & \(0\) & \(0\)
\\
\(\Gamma_3\)
& \(0\) & \(0\) & \(\frac{64}{105}\) & \(0\) & \(0\)
\\
\(\eta\)
& \(0\) & \(0\) & \(0\) & \(\frac{1}{210}(63+48f)\) & \(\frac{1}{210}(46f+35f^2)\)
\\
\(\eta\delta\)
& \(\frac{26}{35}\) & \(\frac{22}{35}\) & \(\frac{24}{245}\) & \(-\frac{72}{245}\) & \(0\)
\\
\((KK)_\parallel\)
& \(\frac{622}{945}\) & \(\frac{58}{315}\) & \(\frac{64}{147}\) & \(\frac{32}{147}\) & \(0\)
\\
\(\eta^2\)
& \(\frac{72}{245}\) & \(\frac{148}{245}\) & \(\frac{8}{49}\) & \(-\frac{32}{245}\) & \(\frac{8}{735}\)
\\
\(\Pi^{[2]}_\parallel\)
& \(\frac{26}{35}\) & \(\frac{22}{35}\) & \(\frac{64}{147}\) & \(-\frac{32(76-30f)}{2205}\) & \(-\frac{32f}{147}\)
\\
\(\delta\Pi^{[2]}_\parallel\)
& \(\frac{5}{7}\) & \(\frac{10}{21}\) & \(\frac{8}{49}\) & \(-\frac{24}{49}\) & \(0\)
\\
\((K\Pi^{[2]})_\parallel\)
& \(\frac{22}{105}\) & \(\frac{142}{315}\) & \(\frac{32}{147}\) & \(\frac{16}{147}\) & \(0\)
\\
\(\eta\Pi^{[2]}_\parallel\)
& \(\frac{12}{49}\) & \(\frac{419}{735}\) & \(\frac{20}{147}\) & \(-\frac{16}{147}\) & \(\frac{4}{441}\)
\\
\(\Pi^{[3]}_\parallel\)
& \(\frac{59}{105}\) & \(\frac{58}{105}\) & \(\frac{52}{147}\) & \(-\frac{2116}{2205}\) & \(0\)
\\
\(\eta\,\operatorname{tr}[KK]\)
& \(-\frac{4}{45}\) & \(\frac{14}{15}\) & \(0\) & \(0\) & \(0\)
\\
\(\eta\delta^2\)
& \(\frac{2}{3}\) & \(1\) & \(0\) & \(0\) & \(0\)
\\
\(\delta(KK)_\parallel\)
& \(\frac{2}{9}\) & \(0\) & \(0\) & \(0\) & \(0\)
\\
\(\eta^2\delta\)
& \(\frac{1}{5}\) & \(\frac{2}{3}\) & \(0\) & \(0\) & \(0\)
\\
\(\eta(KK)_\parallel\)
& \(-\frac{8}{135}\) & \(\frac{2}{5}\) & \(0\) & \(0\) & \(0\)
\\
\(\eta^3\)
& \(0\) & \(\frac{3}{5}\) & \(0\) & \(0\) & \(0\)
\\
\(1\)
& \(0\) & \(0\) & \(0\) & \(\frac{1}{210}f(63+48f)\) & \(\frac{1}{210}f(46f+35f^2)\)
\\
\hline
\end{tabular}
\caption{As table~\ref{tab:sab1L}, but for the alternative basis.}
\label{tab:sab1L-alt}
\end{table}

\bibliographystyle{jsty3-author}
\bibliography{literature}

\end{document}